\documentclass{aa}

\usepackage{graphicx, array, xcolor}
\usepackage{placeins}
\usepackage[varg]{txfonts}
\usepackage[breaklinks=true,hidelinks]{hyperref}
\hypersetup{
  pdftitle={Gaia Data Release 4. Microlensing events from all over the sky with photometry, astrometry, and lens masses},
  pdfauthor={\L. Wyrzykowski et al.},
  pdfsubject={Accepted for publication in Astronomy and Astrophysics (aa63049-26)}
}

\newcommand{\orcit}[1]{\protect\href{https://orcid.org/#1}{\protect\includegraphics[width=8pt]{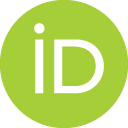}}}
\providecommand{\gaia}{{Gaia}}

\providecommand{\gdr}[1]{DR#1}

\providecommand{\secref}[1]{Sect.~\ref{#1}}

\newcommand{\drfour}{\gdr{4}}
\newcommand{\thetaE}{\theta_{\rm E}}
\newcommand{\pirel}{\pi_{\rm rel}}

\begin{document}

\title{{\gaia} Data Release 4}

\subtitle{Microlensing events from all over the sky with photometry, astrometry, and lens masses}

\author{{\L}.~Wyrzykowski\inst{\ref{instOAUW},\ref{instNCBJ},\ref{aff:NOA}}\orcit{0000-0002-9658-6151}\fnmsep\thanks{email: lw@astrouw.edu.pl, pron. {Woo-cash Vi-zhi-kov-ski}}
\and
        Z.~Kaczmarek\inst{\ref{ARI}}\orcit{0009-0007-4089-5012}
\and
        K.~Kruszy{\'n}ska\inst{\ref{instOAUW},\ref{LCO},\ref{Carnegie}}\orcit{0000-0002-2729-5369}
\and
        C.~Chaudet\inst{\ref{Ecogia}}\orcit{0000-0003-2535-0202}
\and
        L.~Mauviard\inst{\ref{ESAC},\ref{UniToulouse}}\orcit{0000-0002-3408-2759}
\and
        M.~Jab{\l}o{\'n}ska\inst{\ref{ANU}}\orcit{0000-0001-6962-4979}
\and
        J.~Sahlmann\inst{\ref{ESAC}}\orcit{0000-0001-9525-3673}
\and
        A.~Bombrun\inst{\ref{hespace},\ref{Bombrun}}
\and    B.~Holl\inst{\ref{Ecogia},\ref{Sauverny}}\orcit{0000-0001-6220-3266}
\and    M.~Wicker\inst{\ref{instOAUW}}\orcit{0009-0006-7642-0943}
\and    K.~A.~Rybicki\inst{\ref{instOAUW},\ref{Weiz}}\orcit{0000-0002-9326-9329}
\and    M.~Ratajczak\inst{\ref{instOAUW}}\orcit{0000-0002-3218-2684}
\and    S.~T.~Hodgkin\inst{\ref{Cambridge}}\orcit{0000-0002-5470-3962}
\and       M.~Audard\inst{\ref{Sauverny}}\orcit{0000-0003-4721-034X}
\and        D.~W.~Evans\inst{\ref{Cambridge}}
\and    P.~Garcia-Lario\inst{\ref{ESAC}}\orcit{0000-0003-4039-8212}
\and    P.~Gavras\inst{\ref{rhea}}
\and G.~Jevardat de Fombelle\inst{\ref{Sauverny}}\orcit{0000-0001-6166-8221}
\and        N.~Mowlavi\inst{\ref{Sauverny}}\orcit{0000-0003-1578-6993}
\and    K.~Nienartowicz\inst{\ref{Ecogia},\ref{Sednai}}\orcit{0000-0001-5415-0547}
\and    M.~Riello\inst{\ref{Cambridge}}
\and    L.~Rimoldini\inst{\ref{Ecogia}}\orcit{0000-0002-0306-585X}
\and    L.~Eyer\inst{\ref{Sauverny}}\orcit{0000-0002-0182-8040}
}

 \institute{
    Astronomical Observatory, University of Warsaw, Al. Ujazdowskie 4, 00-478 Warszawa, Poland, 
    \email{lw@astrouw.edu.pl}\label{instOAUW}
\and
    Astrophysics Division, National Centre for Nuclear Research, Pasteura 7, 02-093, Warsaw, Poland\label{instNCBJ}
 \and
 \label{aff:NOA}National Observatory of Athens, IAASARS, 
Ioannou Metaxa and Vasileos Pavlou GR-15236 Athens, Greece
\and
    Zentrum für Astronomie der Universität Heidelberg, Astronomisches Rechen-Institut, Mönchhofstr. 12-14, 69120 Heidelberg, Germany \label{ARI}
\and
    Las Cumbres Observatory, 6740 Cortona Drive Suite 102, 93117 Goleta, California, United States\label{LCO}
\and
The McWilliams Center for Cosmology \& Astrophysics, Department of Physics, Carnegie Mellon University, Pittsburgh, PA 15213, USA\label{Carnegie}
\and Department of Astronomy, University of Geneva, Chemin d'Ecogia 16, 1290 Versoix, Switzerland \label{Ecogia}
\and European Space Agency (ESA), European Space Astronomy Centre (ESAC), Camino Bajo del Castillo s/n, 28692 Villanueva de la Ca\~nada, Madrid, Spain\label{ESAC}
\and
Universit{\'e} de Toulouse, CNES, CNRS, IRAP, Toulouse, France\label{UniToulouse}
\and
    Research School of Astronomy and Astrophysics, Australian National University, Canberra, ACT 2611, Australia\label{ANU}
\and
HE Space Operations B.V. for the European Space Agency (ESA), European Space Astronomy Centre (ESAC), Camino Bajo del Castillo s/n, 28692 Villanueva de la Ca{\~n}ada, Madrid, Spain\label{hespace}
\and
bombrunbecker GmbH Bergstr. 6 69120 Heidelberg, Germany\label{Bombrun}
\and     Department of Astronomy, University of Geneva, Chemin Pegasi 51, 1290 Versoix, Switzerland \label{Sauverny}
\and
    Department of Particle Physics and Astrophysics, Weizmann Institute of Science, Rehovot 76100, Israel\label{Weiz}
\and         Institute of Astronomy, University of Cambridge, Madingley Road, CB3 0HA, Cambridge, UK \label{Cambridge}
\and
    Starion for European Space Agency (ESA), European Space Astronomy Centre (ESAC), Camino Bajo del Castillo s/n, 28692 Villanueva de la Ca\~nada, Madrid, Spain\label{rhea}
\and     Sednai Sarl, 1204 Geneva, Switzerland \label{Sednai}
}

\date{Accepted 27 November 2026}

\abstract
{During 5.5 years of regular all-sky monitoring, ESA's \gaia\ space mission collected photometric and astrometric data for more than two billion sources. The fourth \gaia\ data release provides the first large-scale all-sky sample of microlensing events with combined photometric and astrometric information.}
{We present a catalogue and analysis of microlensing candidates in \gaia\ \drfour, with emphasis on astrometric microlensing signals and lens-mass constraints.}
{We describe the input data, the microlensing model fits, validation against external surveys, and reliability cuts for selecting robust lens-mass measurements.}
{We identify 1360 microlensing candidates, of which 482 are new. The catalogue includes 336 events with reliable angular Einstein-radius measurements and 192 with lens-mass posterior estimates, including candidates for eight brown dwarfs, 17 neutron stars, and 11 black holes.  We also identify candidates potentially associated with sources in the Sagittarius dwarf spheroidal galaxy and the Large Magellanic Cloud.  The best black-hole candidate, GaiaDR4-ULENS-0826, has an inferred lens mass of $M_{\rm L}=5.81^{+11.18}_{-2.71}\,M_\odot$ at a distance of $D_{\rm L}=1.33^{+0.93}_{-0.47}\,\mathrm{kpc}$.  The inferred lens distribution traces not only the Galactic bulge direction, but also the nearby {Carina--Sagittarius Arm} and the local {Orion Arm (Local Arm)} towards the Galactic anticentre.}
{The catalogue, accessible through the ESA \gaia\ Archive, provides the microlensing parameters derived from the joint photometric and astrometric data, photometric and astrometric time series for all events, and low-resolution spectra with their time series.}


\titlerunning{{\gaia} Data Release 4: Microlensing events}
\authorrunning{Wyrzykowski et al.}

\maketitle
\nolinenumbers

\section{Introduction}
\label{sec:introduction}

Most astronomical observations reveal objects through the radiation they emit, absorb, or scatter. Gravitational microlensing is fundamentally different: it probes mass through the deflection of light by the curvature of space-time. When a foreground object (i.e. lens) passes close to the line of sight to a background star, it changes the apparent images of that star. The effect therefore does not require the lens to be luminous and provides a unique means of detecting and weighing faint or dark objects, from planets and brown dwarfs to white dwarfs (WD), neutron stars (NS), and black holes (BH) \citep{Paczynski1996,Gould2000}.

Gravitational lensing produces multiple images of the source. In Galactic microlensing their angular separations are far too small for conventional telescopes to resolve, so the images appear as a single point of light. The event can nevertheless be detected in two complementary ways. Classical photometric microlensing measures the transient brightening caused by the changing total flux of the unresolved images, described in the simplest case by the Paczy\'nski light curve \citep{paczynski1986,Paczynski1996}. Astrometric microlensing measures the simultaneous motion of their unresolved centre of light, or centroid, across the sky \citep{Dominik2000}. The characteristic angular scale of both signals is the Einstein radius \citep{Gould2000},
\begin{equation}
    \thetaE = \sqrt{\kappa M \pirel},
    \label{equ:introduction_einstein_radius}
\end{equation}
where $M$ is the lens mass, $\pirel = \pi_{\rm L}-\pi_{\rm S}$ is the lens--source relative parallax, $\pi_{\rm L}={\rm au}/D_{\rm L}$ and $\pi_{\rm S}={\rm au}/D_{\rm S}$ are the lens and source parallaxes, respectively, and $\kappa = 4G/(c^2{\rm au}) \simeq 8.144\,{\rm mas}\,M_\odot^{-1}$. The relative angular position of the lens and source changes at a rate $\mu_{\rm rel}$ (the lens--source relative proper motion), and a photometric light curve measures the event timescale, $t_{\rm E}=\thetaE/\mu_{\rm rel}$. The same duration can be produced by vastly different combinations of masses and lens--source geometries, as $t_{\rm E}$ is a function of several physical parameters: $M$, $D_L$, $D_S$, and $\mu_{\rm rel}$. Except in events with special features that provide additional constraints, a light curve alone therefore does not determine the lens mass or distance. This degeneracy can be reduced with additional observables: microlensing parallax ($\pi_{\rm E}=\pi_\mathrm{rel}/\theta_E$) defines the strength of the effect of the observer's changing position, finite-source effects reveal the angular scale of the source relative to the lensing geometry, and light from the lens or high-resolution imaging can constrain the nature of the lens. However, most directly, it is astrometric microlensing that constrains $\thetaE$ and, when combined with microlensing parallax $\pi_{\rm E}$, enables measurements of both the lens mass and distance \citep{Gould2000,Dominik2000}.

Mass and distance are fundamental observables for testing stellar structure and evolution and for calibrating relations between the properties of stellar progenitors and their remnants. For WD, accurate masses test the mass--radius relation and help establish their mass distribution {\citep{2017Sahu}}, while their kinematics can additionally reveal small recoil velocities imparted during formation \citep{2018MNRAS.480.4884E,2019ApJ...876...67B,2021MNRAS.508.3877G,2023MNRAS.520..259M}. NS mass measurements constrain the equation of state and the composition of matter at densities beyond those accessible in terrestrial experiments \citep{Lattimer2004,2016ARA&A..54..401O,2018RPPh...81e6902B,2021ARNPS..71..433L}, while their velocities provide constraints on the natal kicks they receive during supernova explosions (\citealp{Gunn1970,Hobbs2005}; {\citealp{DisbergMandel2025}}). Together with BH, their mass functions, abundances, spatial and kinematic distributions encode the physics of core collapse, supernova explosions, and binary evolution \citep{2020A&A...638A..94O,2013MNRAS.434.1355J,2024PhRvL.132s1403V}. The uncertain boundary between the most massive NS and the least massive BH is now being probed independently by gravitational-wave observations and pulsar timing \citep{2024ApJ...970L..34A,2024Sci...383..275B}. More broadly, the masses and spatial distributions of compact remnants are essential for connecting the local remnant population to the formation channels and population properties of merging binaries detected through gravitational waves \citep{2016PhRvD..93h4029R,2023PhRvX..13a1048A,2025arXiv250818083T}.

Microlensing is one of the few methods capable of measuring the masses of isolated WD, NS, and BH. It can also constrain transverse velocities of dark isolated remnants, providing a direct route to probing both remnant masses and natal kicks and, consequently, the physics of supernova explosions \citep{Rose2022,Koshimoto2024,Kaczmarek2026}. The microlensing discovery channel is uniquely able to uncover populations missed by luminosity-selected samples and connect stellar evolution predictions to compact remnant demographics and gravitational-wave sources ({\citealp{Lu2016}}; \citealp{2016Wyrzykowski,Wyrzykowski2020b,2025ApJ...981..183K}).

Microlensing also provides a direct test of whether dark matter in the Milky Way halo is composed of massive compact halo objects (MACHOs), because such objects would produce events towards the Large and Small Magellanic Clouds {\citep{paczynski1986,Alcock2000}}. The small number of events observed by OGLE has progressively restricted the allowed compact-object contribution to dark matter \citep{2009Wyrzykowski,2010Wyrzykowski,2011aWyrzykowski,2011bWyrzykowski}. Twenty-year OGLE analyses of the Magellanic Clouds have now extended these constraints from planetary masses to intermediate-mass BH, finding the detected events consistent with known stellar populations and excluding compact objects across a broad mass range as the dominant component of the Galactic dark-matter halo \citep{2024ApJ...976L..19M,2024ApJS..273....4M,2024Natur.632..749M,2025ApJS..280...49M}.

Photometric monitoring has made microlensing a mature technique. The first large experiments demonstrated its feasibility in the early 1990s \citep{1993NYASA.688..612B,1993Msngr..72...20A,Udalski1993BinaryOGLE}; subsequent surveys including OGLE \citep{2015Udalski}, MOA \citep{2001Bond}, KMTNet \citep{KMTNet} and PRIME \citep{Sumi2025}  built large, high-cadence samples concentrated mainly towards the Galactic bulge. Wide-field transient surveys have extended these searches beyond the traditional microlensing fields \citep{2023ApJ...947...24M,Wyrzykowski2023}. These data have enabled studies of the Galactic mass distribution and lens population, as well as discoveries of stellar binaries, planets, and free-floating planetary-mass candidates \citep{2017Mroz,2023AJ....166..108S}. Nevertheless, physical mass measurements usually require additional observations, and the small number of astrometric mass measurements obtained so far has depended on targets being recognised early enough for dedicated, high-precision follow-up.

Several observing programmes have demonstrated the power of the microlensing method. Predicted close approaches of nearby luminous lenses have yielded precise lens mass measurements, including those of white dwarfs Stein~2051~B and LAWD~37 with {Hubble Space Telescope} (HST) astrometry \citep{2014Sahu,2017Sahu,2023MNRAS.520..259M}. Long-duration events discovered photometrically by ground-based surveys have also been followed astrometrically in searches for isolated compact objects. In particular, independent analyses of MOA-2011-BLG-191/OGLE-2011-BLG-0462 provided the first compelling mass constraints on an isolated BH \citep{Sahu2022,Lam2022,2022MrozBH}. Gaia Science Alerts \citep{Hodgkin2021}\footnote{\url{https://gsaweb.ast.cam.ac.uk/alerts}} have likewise identified long-timescale dark-lens candidates, including Gaia18ajz, whose photometric solutions permit a massive BH lens \citep{2025A&A...694A..94H}. Such discoveries are scientifically important but remain exceptional: they rely on a favourable event occurring in a monitored field, timely recognition, and scarce follow-up observations at the epochs when the astrometric deflection is measurable.

\gaia\ changes this mode of operation. The mission repeatedly monitored the entire sky, obtaining homogeneous photometry and astrometry for about two billion sources \citep{2016GaiaMission,Gilmore2018}. Long before launch, \citet{2002Belokurov} showed that this combination would make \gaia\ an all-sky microlensing experiment, sensitive to both photometric magnification and astrometric centroid motion. Simulations based on the realised mission performance subsequently demonstrated that joint \gaia\ astrometry and ground-based photometry could provide precise mass measurements for sufficiently bright, long-timescale events produced by massive BH \citep{2018Rybicki}. The first indication of this capability in published \gaia\ data came from GaiaDR3-ULENS-001: its anomalous catalogue astrometry could be reproduced by an astrometric microlensing model and was consistent with a nearby isolated WD lens \citep{Jablonska2022}. Gaia astrometry has also revealed three dormant BH in wide binaries: Gaia BH1, Gaia BH2, and the $33\,M_\odot$, metal-poor Gaia BH3 \citep{2022MNRAS.518.1057E,2023MNRAS.521.4323E,2024A&A...686L...2G}. Unlike targeted bulge surveys, \gaia\ samples the Galactic disc, anticentre, and high-latitude sky as part of the same survey. The Gaia Science Alerts system further enabled the recognition and ground-based follow-up of ongoing photometric events \citep{Wyrzykowski2020}, while the third \gaia\ data release (DR3; \citealt{2023A&A...674A...1G}) delivered the first all-sky catalogue of microlensing candidates selected from mission photometry \citep{Wyrzykowski2023}.

The fourth \gaia\ data release (\drfour) realises the central prediction of \citet{2002Belokurov} for the first time on a systematic, all-sky scale: the same survey provides epoch photometry and epoch astrometry with which microlensing can be discovered and its astrometric signature measured. The combination of the two signals can break the mass--distance--velocity degeneracy of photometric microlensing and turn the catalogue into a census of lenses with physical parameters. This is particularly transformative for stellar remnants, as their samples are very incomplete and selected for highly specific evolutionary stages or binary orbital configurations. It also enables studies and measurements of ordinary stars, binaries, and planetary systems without requiring targeted astrometric observations selected in advance.

In this work, we present the \gaia\ \drfour\ microlensing catalogue and its photometric and astrometric characterisation. We describe the event search and modelling, validate the candidates against external surveys and published events, and identify the subset for which the combined \gaia\ measurements provide reliable constraints on lens mass and distance. The paper is organised as follows. \secref{sec:data} describes the \gaia\ and external data. \secref{sec:methods} presents the detection, modelling, and selection methods. \secref{sec:results} gives the catalogue-level results. \secref{sec:lens-masses} presents the lens-mass measurements, \secref{sec:discussion} validates the sample and compares it with external surveys and catalogues, and \secref{sec:summary} summarises the work.

\section{Data}
\label{sec:data}

\subsection{\gaia\ \drfour\ photometry}
\label{ssec:data-photometry}

The photometric search and modelling were part of the \gaia\ \drfour\,\citep{DR4-DPACP-297} variability processing \citep{DR4-DPACP-255} and used the recomputed field-of-view
(FoV) transit time series in the broad $G$ band and in the integrated
$G_{\rm BP}$ and $G_{\rm RP}$ bands. The variability pipeline converted the
calibrated fluxes to Vega-system magnitudes before the microlensing processing
\citep{DR4-DPACP-281}.  Observation times are expressed as
$\mathrm{BJD}_{\mathrm{TCB}}-2\,455\,197.5$~d.  A FoV epoch combines the CCD
measurements obtained during a transit and therefore represents a sampling
interval of approximately 44~s rather than an individual CCD observation.
We used these mean-transit $G$-band magnitudes because microlensing variations are not expected on such timescales.
The individual per-CCD photometric measurements from each transit are also
available in \gaia\ \drfour\ for all sources.

{
Before candidate selection, the $G$, $G_{\rm BP}$, and $G_{\rm RP}$ time
series were filtered using an operator that rejects measurements with excessively large uncertainties and
identifies extremely bright or faint measurements using deviations from the
median magnitude relative to the interquartile range of the time series.
Extreme measurements are rejected unless supported by similar outlying
measurements nearby in time or magnitude. }

A source was processed only when its cleaned $G$ light
curve contained at least ten FoV measurements.  The $G_{\rm BP}$ or
$G_{\rm RP}$ light curve was included only when the corresponding band
contained at least 30 measurements; otherwise that band was omitted, and its
model parameters were set to null. Residual outliers were more frequent in
the BP/RP bands, so their reported magnitude uncertainties were multiplied
by ten for the microlensing fits. Consequently, $G$ provides the principal
constraint on the event shape.

\subsection{\gaia\ \drfour\ astrometry}
\label{ssec:data-astrometry}

The astrometric analysis used the epoch along-scan (AL) time series associated
with each photometrically selected source.  The elementary CCD measurements
were filtered for valid processing flags, finite coordinates and positive
uncertainties. 
{Discrepant AL positions were robustly clipped within each
field-of-view transit using a $3\sigma$ threshold,
with the within-transit scatter estimated from the median absolute deviation
(MAD).}  
Transits with fewer than five accepted CCD measurements
were discarded, and the remaining measurements were combined into
inverse-variance-weighted FoV normal points.  These provide the AL centroid and
uncertainty, scan angle, parallax factors, barycentrically corrected time, and
transit-scatter diagnostics used by the astrometric modelling.  A detailed
description of the filtering and time-series preparation is given in the
\gaia\ \drfour\ microlensing documentation \citep{GaiaDR4DocumentationVariability}.

\subsection{BP/RP spectra and colour information}
\label{ssec:data-bprp}

The Blue (BP) and Red (RP) Photometers provide slitless, low-resolution
spectrophotometry.  BP covers approximately 330--680~nm and RP approximately
640--1050~nm, with an overlap between the two instruments.  Their dispersion,
and hence their resolving power, varies strongly with wavelength; the combined
XP spectra have an effective resolving power of approximately $R\sim20$--100.
For sources with a sufficient number of valid observations, the transit spectra are
combined into a mean BP/RP spectrum, conventionally referred to as the XP
spectrum.  The mean XP spectrum is externally calibrated in wavelength and
absolute flux and is available from the \gaia\ Archive through the
\texttt{xp\_continuous\_mean\_spectrum} product
\citep{DR4-DPACP-282,DR4-DPACP-287}.

\gaia\ \drfour\ also provides the BP and RP spectra from the individual FoV
transits in the \texttt{xp\_epoch\_spectrum} product
\citep{DR4-DPACP-285}.  These epoch spectra are internally calibrated onto a
common instrumental pseudo-wavelength and pseudo-flux system, but are not
externally calibrated spectral energy distributions.  They can nevertheless
be compared between transits to identify strong spectral features and changes
in the spectral-energy distribution during an event.  
We use them as a diagnostic of chromatic evolution, blending, emission-line objects such as cataclysmic variables, and other contaminants of the microlensing sample.

The broad-band $G_{\rm BP}$ and $G_{\rm RP}$ photometry described in
\secref{ssec:data-photometry} is obtained from the flux integrated over the BP
and RP spectra, respectively.  The resulting $G_{\rm BP}-G_{\rm RP}$ colour
therefore provides a compact time-dependent measure of the same spectral
information.  

\subsection{External catalogues and known-event cross-match}
\label{ssec:data-external}

To mitigate the
incompleteness caused by the sparse \gaia\ sampling, we additionally compiled
a list of previously known microlensing events occurring within the \drfour\
 observing interval.  This compilation included the OGLE-IV Galactic bulge and
disc catalogues \citep{Mroz1,Mroz2}, the OGLE Early Warning System
\citep{2015Udalski}, the MOA and KMTNet alert catalogues \citep{MOA,KMTNet},
ASAS-SN \citep{ASASSN}, ZTF \citep{ZTF}, \gaia\ Science Alerts
\citep{Hodgkin2021}, as well as the \gaia\ \gdr{3} microlensing catalogue
\citep{Wyrzykowski2023}.

The literature positions were cross-matched to the \gaia\ source catalogue,
typically using a search radius of $1\arcsec$. 
The matched sources were first visually inspected for significant signals in the DR4 data set. 
This yielded a list of 868 sources. 
They were then processed with the same photometric microlensing models and subjected to the same visual
inspection procedure (\secref{sec:methods_visual_inspection}) as the events found solely with \gaia\ data (Set~A); not every external event was recovered. 
Some \gaia\ DR3 events were not recovered because of different data-quality cuts and the longer \drfour\ time span, which revealed some events to be unrelated to microlensing. We compare the DR3 and DR4 microlensing samples in \secref{ssec:results-dr3-comparison}.
Literature events that were not already recovered in Set~A form
Set~B; the two sets are therefore disjoint in the final catalogue.

\section{Methods}
\label{sec:methods}

\subsection{Candidate selection}
\label{ssec:methods-selection}

The \drfour\ candidate selection follows the two-stage concept developed for
the \gaia\ \gdr{3} microlensing search \citep{Wyrzykowski2023}.  A broad
pre-selection is first made by the Microlensing Extractor, after which the
retained candidates are modelled and evaluated by the Specific Object Study
(SOS) pipeline \citep{DR4-DPACP-255}. In \drfour, candidates entered this two-stage processing
through two independent \gaia-only input channels.  The Microlensing Extractor
searched light curves drawn from
approximately $2\times10^9$ \gaia\ sources.  It first searched each $G$-band
light curve for a sequence of at least three FoV measurements brighter than
the median by more than three times their individual uncertainties.  It then
tested the candidate brightening for approximate achromaticity in
$G_{\rm BP}-G_{\rm RP}$, a single rise and fall, microlensing-like skewness and
Abbe statistics, a median colour in the interval
$1<G_{\rm BP}-G_{\rm RP}<4$, and a constant out-of-event baseline.  Failure of
these tests reduced, rather than necessarily set to zero, an Extractor
membership score.  Sources with an Extractor score greater than 0.41 were
passed to the SOS fitting pipeline.  The Extractor
supplied 225\,390 sources in this way.  A second input channel supplied an
additional 161\,142 sources assigned a high microlensing probability by the
Gaia Variability Detection (GVD) and Source Classification pipeline \citep{DR4-DPACP-244,DR4-DPACP-258}.  In
total, 386\,532 sources were submitted to SOS, of which 385\,887 were processed
successfully.

{Candidates were selected through photometric channels and the
complementary literature-selected sample, with astrometric modelling applied
subsequently. No astrometry-only candidates were passed to SOS for this
catalogue.}

\subsection{Microlensing model}
\label{ssec:methods-model}

We use a point-source point-lens model as the baseline description of each
event.  The magnification is \citep{Paczynski1996}
\begin{equation}
    A(u) = \frac{u^2 + 2}{u\sqrt{u^2 + 4}},
    \label{equ:methods_magnification}
\end{equation}
where, for rectilinear relative motion,
\begin{equation}
    \tau(t)=\frac{t-t_{\rm max}}{t_{\rm E}}, \qquad
    u(t)^2=u_0^2+\tau(t)^2.
    \label{equ:methods_rectilinear_separation}
\end{equation}
Here $t_{\rm max}$ is the time of maximum magnification, $u_0$ is the impact
parameter in units of the angular Einstein radius, and $t_{\rm E}$ is the
Einstein-radius crossing time.  In a passband $k$, the model magnitude is
\begin{equation}
    m_k(t)=m_{0,k}-2.5\log_{10}
    \left[f_{{\rm S},k}\{A(t)-1\}+1\right],
    \label{equ:methods_photometric_model}
\end{equation}
where $m_{0,k}$ is the baseline magnitude and
$f_{{\rm S},k}=F_{{\rm S},k}/(F_{{\rm S},k}+F_{{\rm B},k})$ is the fraction
of the baseline flux contributed by the lensed source.

The extension to this model includes annual microlensing parallax in the geocentric
formalism.  The rectilinear coordinates are replaced by
\begin{align}
    \tau'(t) &= \tau(t)+\pi_{{\rm E},N}q_N(t)
                         +\pi_{{\rm E},E}q_E(t), \\
    \beta'(t) &= u_0+\pi_{{\rm E},N}q_E(t)
                     -\pi_{{\rm E},E}q_N(t),
    \label{equ:methods_parallax_trajectory}
\end{align}
where $q_N$ and $q_E$ are the north and east components of the projected Earth
orbit relative to the parallax reference epoch, defined by the peak of the standard zero-order non-blended model. 
Equation \eqref{equ:methods_magnification} is then evaluated at
$u_\pi=(\tau'^2+\beta'^2)^{1/2}$.  The displacement of \gaia\ from the Earth
is neglected in the photometric parallax calculation.  Binary lenses, binary
sources, finite-source effects, and other higher-order photometric effects are
not included.

\subsection{Photometric fitting}
\label{ssec:methods-photometry}

The SOS pipeline fits the cleaned $G$, $G_{\rm BP}$, and $G_{\rm RP}$
magnitude time series by minimising $\chi^2$.
Level~0 fits the rectilinear model without
blending, fixing $f_{{\rm S},k}=1$.  Level~1 fits the same trajectory with the source-flux fraction in each band as a free parameter.  Level~2
fits the annual-parallax model without blending and solves for
$\pi_{{\rm E},N}$ and $\pi_{{\rm E},E}$ in addition to the Level~0 event
parameters.

For Level~0, $t_{\rm{max}}$ is initialised at the time of the brightest $G$ measurement, $u_0$ from
the observed amplitude, $t_{\rm E}$ at 60~d, and the baseline magnitudes from
the 90th percentiles of the light curves.  A Nelder--Mead simplex optimisation
is then run with at most 15\,000 function evaluations.  Level~1 starts from the
Level~0 solution with $f_{{\rm S},k}=1$ and uses at most 5\,000 evaluations.
{For Level~2, the optimisation is repeated from 40 random initial
conditions drawn from broad distributions in the vicinity of the
Level~0 solution.}  In order to explore the most common degeneracy in parallax microlensing \citep{1994ApJ...421L..75G}, separate Level~2 fits are made
for the positive- and negative-$u_0$ branches, with the absolute value of $u_0$ initialised from the Level~0 value and the parallax parameters initialised at zero. 
The fitted parallax parameters were then transformed to the heliocentric reference frame. 
We did not consider the fourfold parallax degeneracy, as it is not relevant for most events in our sample given the sparse sampling of the \gaia\ light curves (\citealt{2003MNRAS.339..925S,2004Gould}).

Photometric parameter uncertainties are estimated from the local curvature of
the $\chi^2$ surface.  Around the minimum, the parameter space is approximated
as parabolic,
\begin{equation}
    \chi^2(\boldsymbol{p})\simeq\chi^2_{\min}
    +(\boldsymbol{p}-\hat{\boldsymbol{p}})^{\rm T}
    \boldsymbol{C}_{\rm phot}^{-1}
    (\boldsymbol{p}-\hat{\boldsymbol{p}}),
    \label{equ:methods_photometric_covariance}
\end{equation}
and the reported one-standard-deviation errors are the square roots of the
diagonal elements of $\boldsymbol{C}_{\rm phot}$.  Equivalently, they
correspond to $\Delta\chi^2=1$ in a one-parameter profile of this quadratic
approximation, with the remaining parameters re-optimised.  These errors
describe the local solution and do not capture distant degeneracies or
non-parabolic parameter distributions. In some cases, the formal uncertainties are severely underestimated and can even be zero.

\begin{figure*}[!ht]
    \centering
    \includegraphics[width=0.81\textwidth]{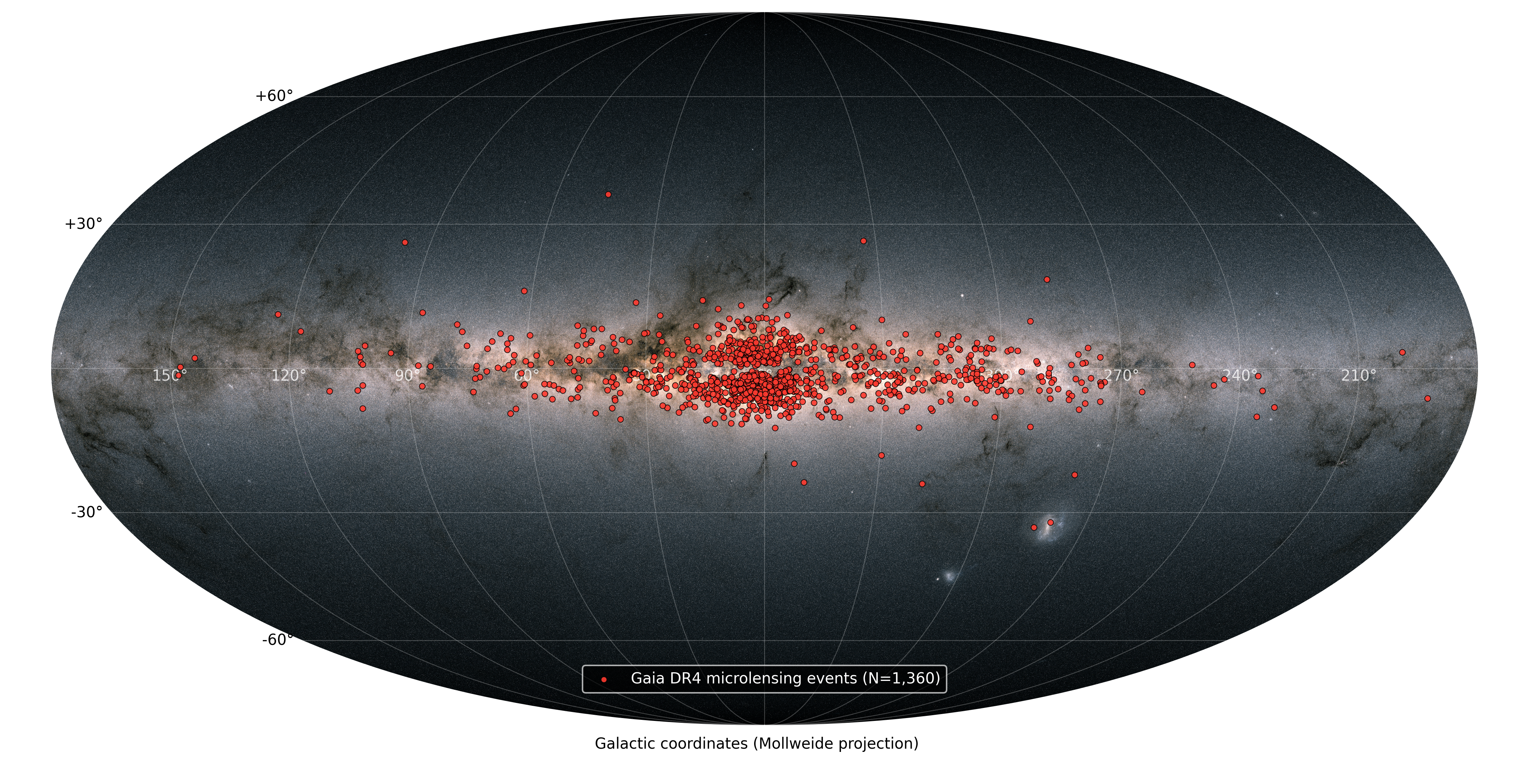}
    \caption[All-sky map of microlensing events]{Map of all microlensing events in this catalogue, shown in a Mollweide projection in Galactic coordinates. The background is the \gaia\ DR3 map.}
    \label{fig:results_candidate_map}
\end{figure*}

\subsection{Astrometric fitting}
\label{ssec:methods-astrometry}

Sources without a usable epoch astrometric time series could still pass
through the photometric processing,
but no astrometric solution was produced for them.  
For sources with
usable epoch data, the AL measurements constrain the standard five-parameter
source motion---position, parallax, and two components of proper motion
\citep{DR4-DPACP-208}---simultaneously with the microlensing displacement.  In
the Level~3 output, the two position parameters are offsets from the reported
position rather than absolute coordinates.  The reported parameter errors are
the formal uncertainties of the weighted least-squares solution.  They do not
propagate uncertainty in the photometric parameters passed to the astrometric
stage and should therefore be regarded as lower limits when assessing the
significance of the astrometric microlensing signal.

Level~3 fits the epoch AL astrometry after the Level~2 photometric fit.  For
each of the positive- and negative-$u_0$ Level~2 solutions, the {heliocentric} photometric
parameters $(t_{\rm max},u_0,t_{\rm E},\boldsymbol{\pi}_{\rm E})$ are held fixed.  The
dimensionless astrometric shift of the unresolved lensed images is
\citep{Hog1995,Miyamoto1995,Walker1995}
\begin{equation}
    \Delta\boldsymbol{u}(t)=
    \frac{\boldsymbol{u}(t)}{u(t)^2+2},
    \label{equ:methods_astrometric_shift}
\end{equation}
including the epoch-dependent parallax factors and scan geometry in
$\boldsymbol{u}(t)$.  Its projection onto the AL direction,
$\Delta u_{{\rm AL},i}$, is multiplied by the angular Einstein radius
$\theta_{\rm E}$.

The standard five-parameter astrometric model \citep{DR4-DPACP-208} is extended by this microlensing
term.  For epoch $i$, the design-matrix row is
\begin{equation}
    \boldsymbol{\Lambda}_i=
    \left[s_i,\ c_i,\ p_{{\rm AL},i},\
    (t_i-t_{\rm ref})s_i,\ (t_i-t_{\rm ref})c_i,\
    \Delta u_{{\rm AL},i}\right],
    \label{equ:methods_astrometric_design}
\end{equation}
where $s_i=\sin\psi_i$ and $c_i=\cos\psi_i$, and $\psi_i$ is the scan
position angle.  The fitted parameter vector is
\begin{equation}
    \boldsymbol{a}=(\Delta\alpha^\ast,\Delta\delta,\varpi,
    \mu_{\alpha^\ast},\mu_\delta,\theta_{\rm E}).
\end{equation}
With $\boldsymbol{W}=\operatorname{diag}(\sigma_{w,i}^{-2})$, the weighted
linear solution is
\begin{equation}
    \hat{\boldsymbol{a}}=
    (\boldsymbol{\Lambda}^{\rm T}\boldsymbol{W}\boldsymbol{\Lambda})^{-1}
    \boldsymbol{\Lambda}^{\rm T}\boldsymbol{W}\boldsymbol{w}^{\rm obs}.
    \label{equ:methods_astrometric_solution}
\end{equation}
No astrometric blending or separate luminous-lens term is included; hence the measurements of $\thetaE$ are lower limits to the true angular Einstein radius.

The formal astrometric covariance matrix is obtained from the normal matrix in
the same way as for the standard five-parameter solution,
\begin{equation}
    \boldsymbol{C}_{\rm ast}=
    (\boldsymbol{\Lambda}^{\rm T}\boldsymbol{W}\boldsymbol{\Lambda})^{-1},
    \label{equ:methods_astrometric_covariance}
\end{equation}
and the parameter uncertainties are the square roots of its diagonal
elements.  Because the Level~2 parameters are fixed, their photometric
uncertainties are not propagated into $\boldsymbol{C}_{\rm ast}$.
The photometric and astrometric modelling levels and their limitations are
discussed further by \citet{Pucek2026}.

The astrometric fit is performed independently for both signs of
$u_0$ in Level~2.  If the two Level~3 solutions have angular Einstein radii of the same
sign, the branch with the lower astrometric $\chi^2$ is selected.  If exactly
one branch gives $\theta_{\rm E}>0$, that physical, positive-$\theta_{\rm E}$
solution is preferred irrespective of the relative $\chi^2$ values.  The
catalogue field \texttt{FlagNegative} records the sign of $u_0$ in the adopted
branch: it is set to \texttt{True} when the preferred solution originates from the negative-$u_0$ Level~2 fit. The selected Level~3 branch also determines which of the
two Level~2 solutions is reported as preferred, as the astrometric signal can break the $u_0$ degeneracy.

\subsection{Visual inspection}
\label{sec:methods_visual_inspection}

After the SOS fits at all levels, the events were pre-selected for visual
inspection by requiring a final membership score greater than 0.8, a Level~0
baseline magnitude $G_0<19$~mag, Level~2
$\chi^2/\mathrm{dof}<0.5$, a Level~2 timescale $t_{\rm E}>20$~d, and
$1<G_{\rm BP}-G_{\rm RP}<4$.  This yielded 4,497 candidates for visual inspection. 
The photometric and astrometric data and all
available model levels were then inspected by the authors.  Of the 757 accepted events, two sources (2544702908096881280, 3483927387179106560) also belonged to the active galactic nucleus (AGN) SOS class and were removed as ambiguous.
The remaining 755 events form Set~A.  

The construction and filtering of the complementary literature-selected Set~B are described in
\secref{ssec:data-external}. The Set~B processing results were visually inspected using the same procedure, and 605 events were accepted. The final sample consists of 1360 microlensing candidates from \gaia\ \drfour.

\section{Results}
\label{sec:results}

The microlensing catalogue is available through the ESA \gaia\ Archive for
\drfour\ in the \texttt{vari\_microlensing} table. Products related to different processing levels are denoted as \texttt{paczynskiN}, where N ranges from 0 to 3, inclusive.

Figure~\ref{fig:results_candidate_map} shows the distribution of the
microlensing events across the sky. Most events lie in the main concentration
towards the Galactic plane and bulge, while a small number lie well
outside the Milky Way's plane. In total, we report here a catalogue of 1360 microlensing event candidates, of which 246 were previously reported in \gaia\ DR3 \citep{Wyrzykowski2023}, 632 were found by other microlensing surveys (including the \gaia\ Science Alerts system), and 482 are previously unreported candidates.
The first 30 events are listed in Appendix~\ref{app:event-catalogue}.
The events have their original source IDs from \gaia\ and a unique event number following the convention GaiaDR4-ULENS-NNNN, where NNNN is the event number after sorting by baseline $G$ magnitude. We refer to events by their short event number and \gaia\ \drfour\ \texttt{source\_id}, which can be used to retrieve them from the \gaia\ Archive, e.g. \#0001 (6059400613544951552) for GaiaDR4-ULENS-0001, \#0002 (4135677580466393216) for GaiaDR4-ULENS-0002, etc. The event name encompasses the microlensed source, the lensing object, and any unrelated blended light. In order to refer to the lens itself, one should either suffix the event name with "L" (e.g. GaiaDR4-ULENS-0826L) or use the unique names proposed for dark-lens candidates, drawn from underworld mythologies around the world (e.g. {Izanamisia} for the lens in \#0826). 
The full table of dark-lens candidate names is presented in the documentation \citep{GaiaDR4DocumentationVariability}.

\subsection{Comparison with \gaia\ DR3}
\label{ssec:results-dr3-comparison}

Of the 363 microlensing events reported in \gaia\ DR3
\citep{Wyrzykowski2023}, 246 were recovered in the DR4 sample: 112 in Set~A
and 134 in Set~B.  The DR3 and DR4 Paczy\'nski parameters generally agree,
while the remaining differences mainly reflect the longer DR4 time span and
changes in data processing, outlier rejection, and event selection.  A
detailed comparison of the DR3 and DR4 samples and their Level~0 and Level~1
parameter values is provided in the \gaia\ DR4 Documentation, Microlensing
section.

Table~\ref{tab:results-model-parameters} in Appendix~\ref{app:event-catalogue} illustrates the parameters
reported at each model level for the first six events in the catalogue.

The fitted parameters follow expectations for a Galactic microlensing population. For example, log-timescales follow a normal distribution within the ranges typically covered by microlensing surveys (slightly shifted towards higher values because of \gaia's temporal sampling; see \secref{ssec:discussion-detection-rate}), while the blending parameters $f_{\rm S}$ populate the (0, 1) range with a strong peak at 1. Scatter and fractions of extreme solutions increase towards fainter $G_0$ due to the strong dependence of precision on magnitude.
This behaviour is particularly apparent for the
microlensing-parallax components and the astrometrically determined angular
Einstein radii, for which sparse temporal coverage and degeneracies between
parallax and blending can produce poorly constrained or non-physical
solutions.  The full parameter distributions, including their dependence on
baseline magnitude and comparisons between the different model levels, are
presented in the \gaia\ DR4 online documentation.

\begingroup

Figure~\ref{fig:results-parameter-spaces} presents the distributions
and pairwise projections of the fitted event timescale,
microlensing parallax, and angular Einstein radius.
The full catalogue includes poorly constrained and non-physical
formal solutions; the high signal-to-noise (S/N) $\thetaE$ subset occupies a
more restricted region of parameter space. Selection into this
subset does not, however, guarantee a reliable parallax measurement.
\par

\begin{figure*}[t]
    \centering
    
    \includegraphics[width=0.9\textwidth]{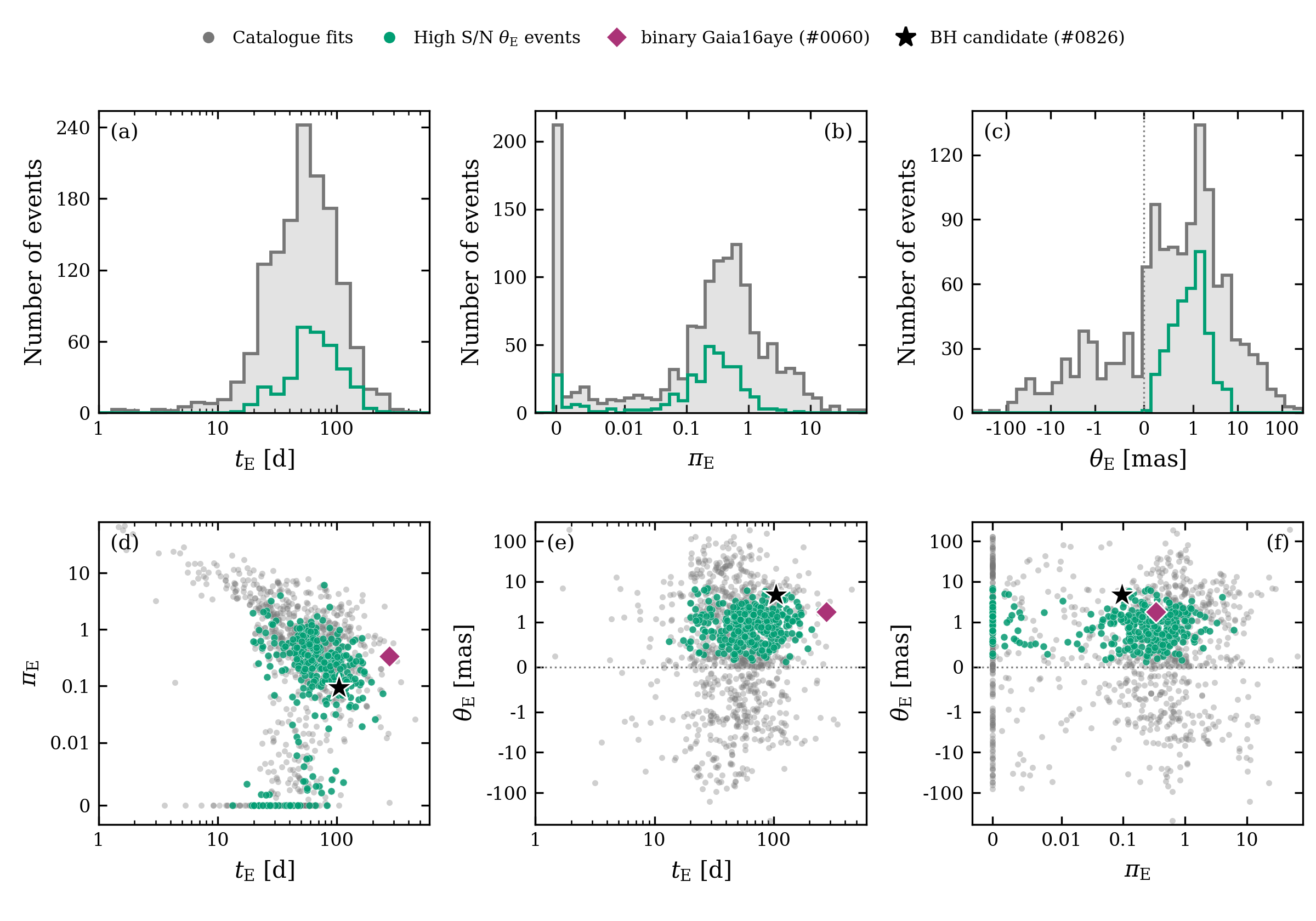}
    \caption[Microlensing parameter distributions and projections]{Distributions
    and pairwise projections of $t_{\rm E}$ and
    $\pi_{\rm E}=(\pi_{{\rm E},E}^{2}+
    \pi_{{\rm E},N}^{2})^{1/2}$ from Level~2, and
    $\thetaE$ from Level~3.
    Catalogue fits are shown in grey and the 336 high-S/N
    $\thetaE$ events in green. Purple diamonds identify
    Gaia16aye (\#0060), a known binary event, while the black star is the black-hole candidate (\#0826).
    Panels involving only photometric parameters contain
    1360 events; panels involving $\thetaE$ contain the
    1276 valid astrometric fits, excluding 84 failed fits.
    {Unphysical negative $\thetaE$ solutions were found for 298 events.}
    }
    \label{fig:results-parameter-spaces}
\end{figure*}
\endgroup

\subsection{Einstein radius}

The angular Einstein radius is a key parameter of this work as it
sets the angular scale of the microlensing event and enters directly into the lens-mass inference. 
Angular Einstein radii have been measured so far through HST astrometric microlensing---in particular, $\theta_{\rm E}=5.18\pm0.51\,{\rm mas}$ for OGLE-2011-BLG-0462 \citep{Sahu2022}, with alternative HST reductions yielding $\theta_{\rm E}\simeq3.9$--$4.1\,{\rm mas}$ \citep{Lam2022}---through Very Large Telescope Interferometer (VLTI) interferometry, with $\theta_{\rm E}=1.87\pm0.03\,{\rm mas}$ for TCP~J05074264+2447555 using GRAVITY \citep{Dong2019} and $\theta_{\rm E}=0.7650\pm0.0038\,{\rm mas}$ for Gaia19bld using PIONIER \citep{Cassan2022}, and through photometric finite-source effects, including $\theta_{\rm E}=1.38\pm0.12\,{\rm mas}$ for the caustic-crossing binary EROS~BLG-2000-5 \citep{An2002} and $\theta_{\rm E}=3.04\pm0.24\,{\rm mas}$ for Gaia16aye \citep{Wyrzykowski2020}.

\begin{figure}
    \centering
    \includegraphics[width=0.9\columnwidth]{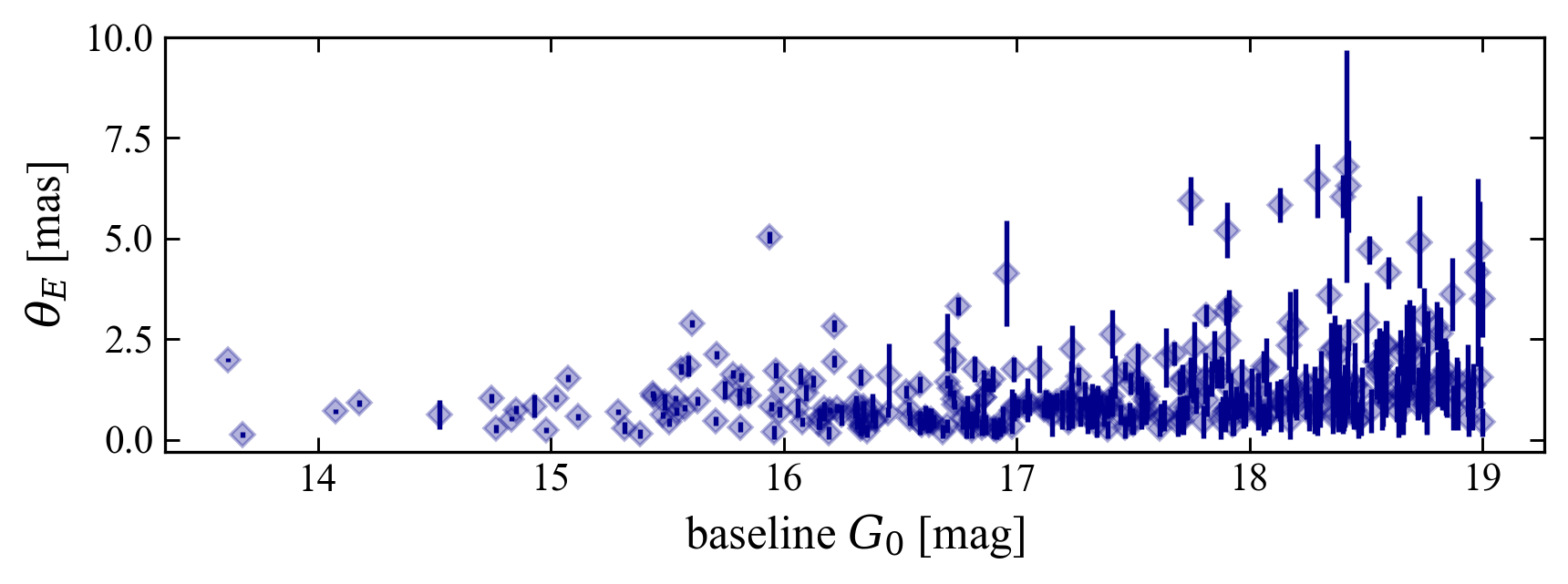}
    \caption[Angular Einstein radius versus baseline magnitude]{Angular Einstein
    radius, $\thetaE$, as a function of the Level~0 baseline magnitude, $G_0$, distinguishing
    the 336 visually inspected events with high-signal-to-noise Einstein-radius measurements
    from the remaining candidates.}
    \label{fig:results-thetae-vs-g0}
\end{figure}

Level~3 returned $\thetaE$ (\texttt{paczynski3\_einstein\_radius}) measurements for
1276 events.  For 84 of the remaining events, both $\thetaE$ and the Level~3
$\chi^2$ are exactly zero, indicating that the astrometric model fit failed;
most of these failed events are fainter than $G=19$~mag and belong to Set~B.
{
Unphysical negative $\thetaE$ solutions were also found for 298 events
(Fig.~\ref{fig:results-parameter-spaces}).
}
We applied the criteria $G_0<19$~mag and $\thetaE/\sigma_{\thetaE}>1$, requiring only the strongest astrometric signal, which reduced the sample to 625 events.  After visually inspecting these events, we
classified 336 as having high-signal-to-noise Einstein-radius measurements. At this stage,
we also filtered out events with negative measurements of $\thetaE$.
Figure~\ref{fig:results-thetae-vs-g0} shows the resulting $\thetaE$
measurements and their uncertainties as a function of the baseline magnitude,
$G_0$  (Level~0). The $\thetaE$ distribution peaks at approximately $0.7$--$0.9$~mas and
has a long, sparsely populated tail extending to about $7$~mas.

The largest angular Einstein radius in the high-signal-to-noise sample of $\thetaE=6.79\pm2.88\,\mathrm{mas}$ 
is measured for \#0768 (1987189837821654272), located at Galactic coordinates of \((102.0740^\circ,\,-8.2001^\circ)\). 
The next two largest measurements are $\thetaE=6.43\pm0.91\,\mathrm{mas}$ for
\#0710 (4075991966152529024), located in the bulge, and $\thetaE=6.30\pm1.14\,\mathrm{mas}$ for
\#0773 (4315683950501440000), located almost 50 degrees from the bulge. 
All of these events have baseline magnitudes of about 18.2--18.4~mag, so the uncertainties in $\thetaE$ are large. Nevertheless, these results show that \gaia\ can precisely measure large Einstein radii even at faint magnitudes (18--19~mag) \citep{Kaczmarek2026INREVIEW}. 

\begin{figure*}
    \centering
    \includegraphics[width=\textwidth]{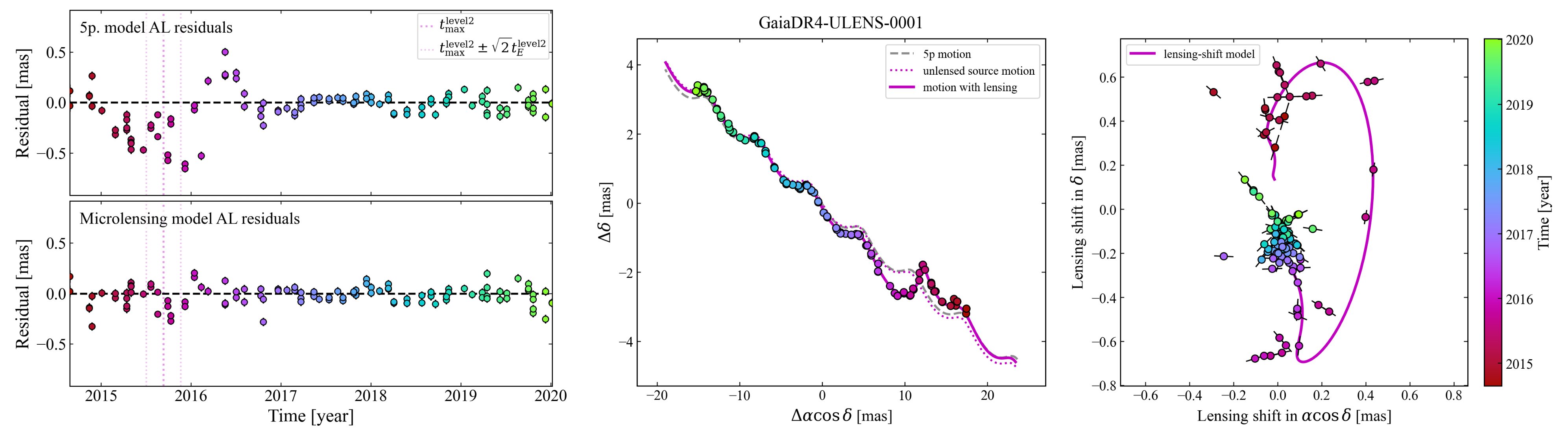}
    \caption[Astrometric microlensing signal of GaiaDR4-ULENS-0001]{Astrometric
    solution for GaiaDR4-ULENS-0001 (=GaiaDR3-ULENS-001), with
    $\thetaE=1.990\pm0.042\,\mathrm{mas}$. Left: along-scan residuals as a
    function of time for the five-parameter model (top) and the astrometric
    microlensing model (bottom). Centre: the two-dimensional inferred astrometric
    trajectory plotted against the microlensing model residuals. Right: the inferred lensing shift after removal of the source parallax and motion. The points are colour-coded by epoch. The vertical
    lines mark the fitted time of closest approach in linear relative motion, $t_{\max}$, and the interval
    $t_{\max}\pm\sqrt{2}t_{\rm E}$, within which the highest astrometric signal is expected to fall \citep{Dominik2000}. For visual clarity, the one-dimensional astrometric residuals shown include only finite measurements with positive AL uncertainties after a robust $5\sigma$ clip on the microlensing-model residuals.}
    \label{fig:results-0001-astrometry}
\end{figure*}

We obtain the highest $\thetaE$ measurement precision for the event with the brightest light source, \#0001 (6059400613544951552): $\thetaE=1.990\pm0.042\,\mathrm{mas}$. 
This value is consistent with an estimate of $2.47^{+0.28}_{-0.24}\,\mathrm{mas}$ for the negative-$u_0$ solution of \citet{Jablonska2022}.
The astrometric model also broke the degeneracy between the positive- and negative-$u_0$ photometric solutions.
Its 1D and 2D astrometric microlensing signals are shown in Fig.~\ref{fig:results-0001-astrometry}.

\begin{figure}
    \centering
    \includegraphics[width=0.85\columnwidth]{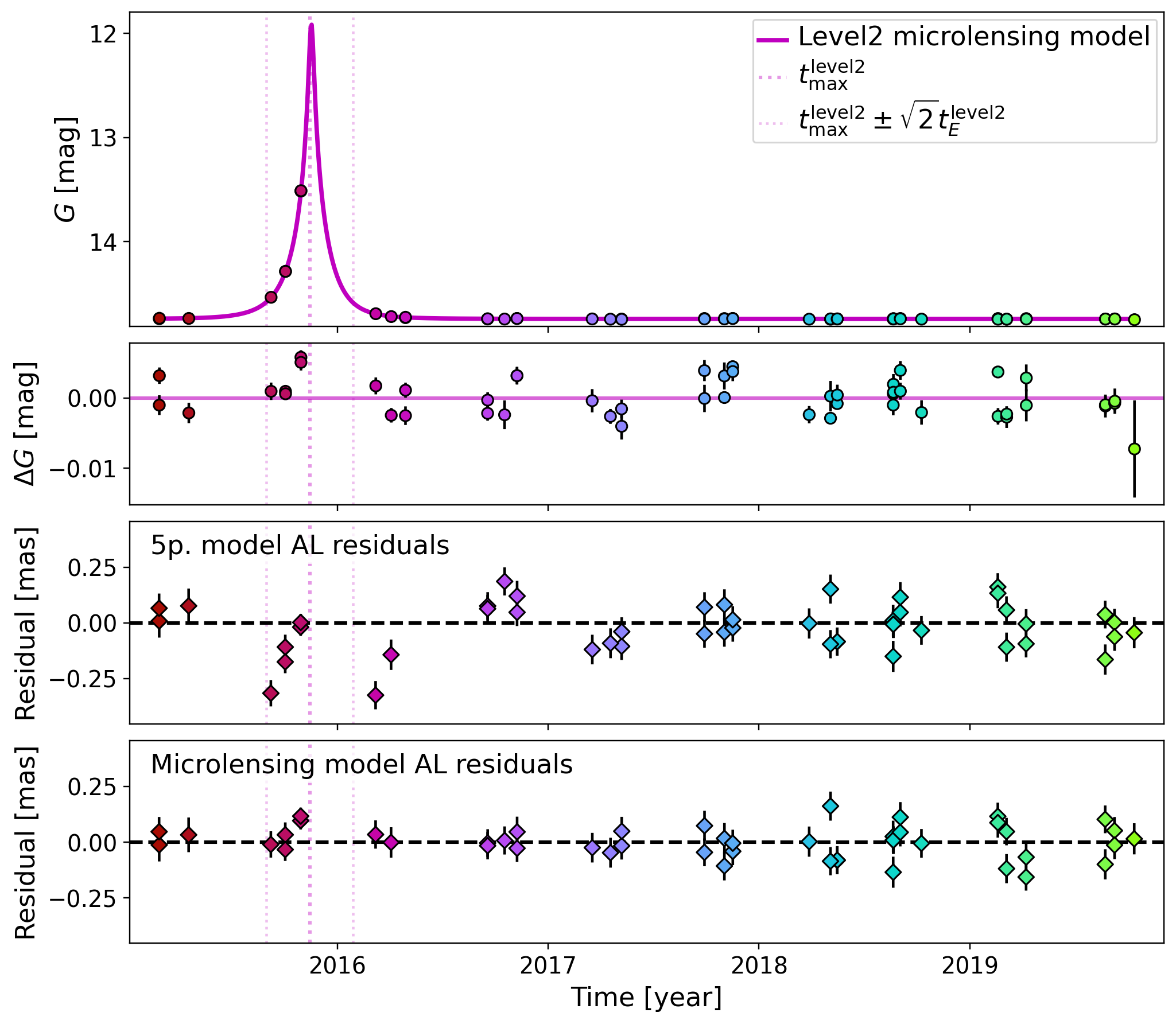}
    \caption[Photometry and astrometry of GaiaDR4-ULENS-0015]{Event \#0015 (4101936454863286528),
    for which $\thetaE=1.033\pm0.105\,\mathrm{mas}$. From top to bottom: the
    $G$-band light curve, photometric residuals, and along-scan residuals for
    the five-parameter and astrometric microlensing models.}
    \label{fig:results-example-0015}
\end{figure}

\begin{figure}
    \centering
    \includegraphics[width=0.85\columnwidth]{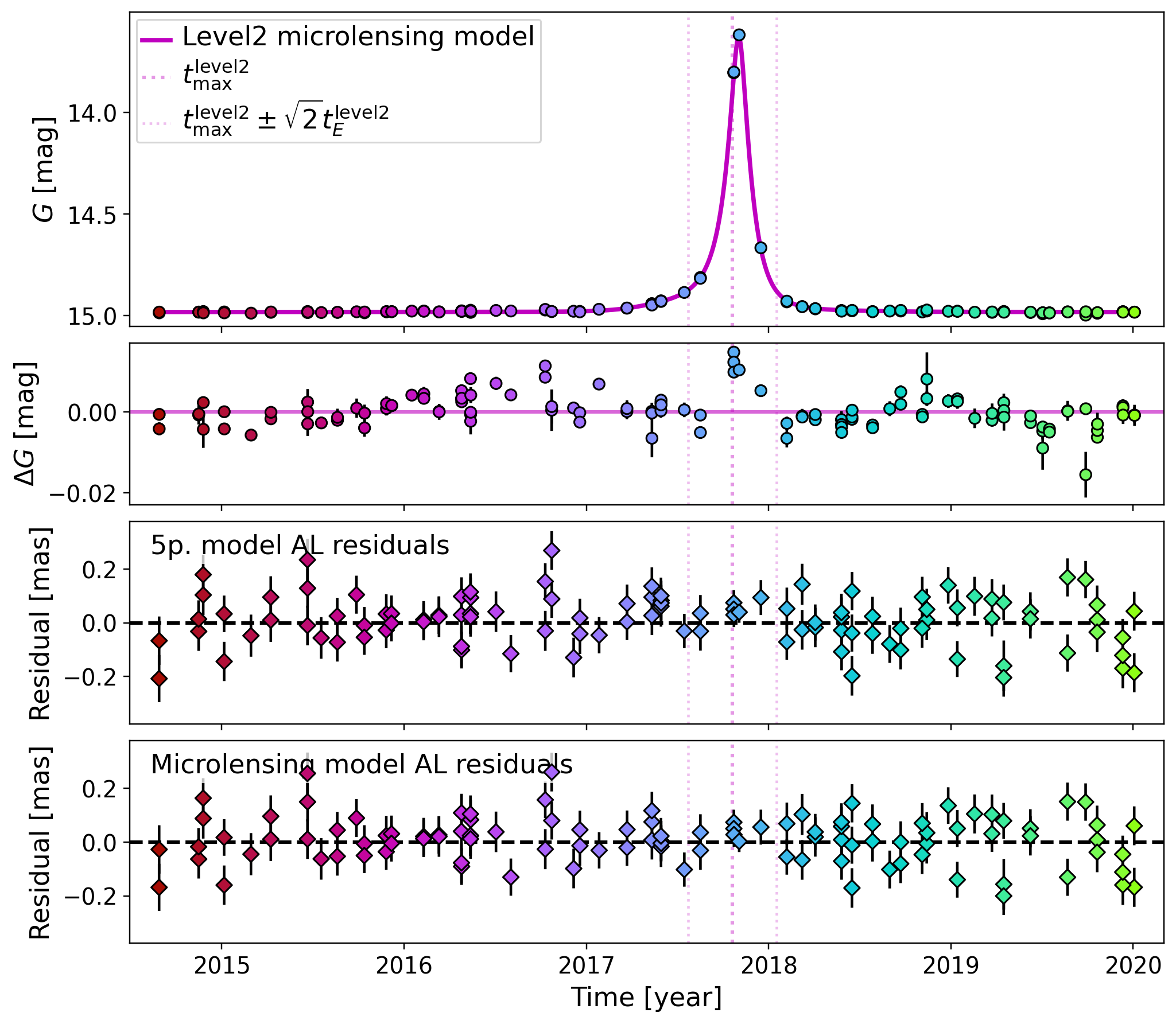}
    \caption[Photometry and astrometry of GaiaDR4-ULENS-0021]{Event \#0021 (5864043300204348416),
    for which $\thetaE=0.239\pm0.067\,\mathrm{mas}$, one of the smallest Einstein radii measured in our sample. It is a brown-dwarf lens candidate with a mass of {$0.0664^{+0.0227}_{-0.0199}\,M_\odot$} at a distance of {$5.418^{+1.261}_{-0.915}\,\mathrm{kpc}$}. From top to bottom: the
    $G$-band light curve, photometric residuals, and along-scan residuals for
    the five-parameter and astrometric microlensing models. Photometric residuals near the peak suggest finite-source effects, which are not included in the model but are consistent with the small Einstein radius.}
    \label{fig:results-example-0021}
\end{figure}

Figures~\ref{fig:results-example-0015} and~\ref{fig:results-example-0021}
present the photometric and one-dimensional astrometric data for two further
events with high-signal-to-noise angular Einstein-radius measurements. Event \#0015 (4101936454863286528) has a textbook value of $\thetaE=1.033\pm0.105\,\mathrm{mas}$, and the astrometric signal is visible as
an improvement in the residuals. It shows an astrometric microlensing signal that lasts much longer than the photometric signal and is particularly strong within $t_{\max}\pm\sqrt{2}t_{\rm E}$ \citep{Dominik2000}. Event \#0021 (5864043300204348416) has well-sampled photometry and astrometry and the
smallest reliable measurement in our sample,
$\thetaE=0.239\pm0.067\,\mathrm{mas}$. This is comparable to one of the
smallest Einstein radii in the literature, $\thetaE=205\,\mu\mathrm{as}$ for
the planetary event OGLE-2005-BLG-390 \citep{2008A&A...483..317K}.

\begingroup

\subsection{Fit quality}
\label{ssec:results-fit-quality}

Figure~\ref{fig:results-fit-chi2} shows the reduced chi-squared
distributions for the Level~2 photometric and Level~3 astrometric
fits. The median photometric $\chi^2_{\mathrm{dof}}$ is 0.106.
These low values reflect, in part, the tenfold increase in the
BP/RP magnitude uncertainties adopted during fitting and the
explicit $\chi^2_{\mathrm{dof}}<0.5$ selection applied to Set~A.
They therefore cannot be interpreted directly as evidence that
the original \gaia\ photometric uncertainties are overestimated.
For the 1276 valid astrometric fits, the median
$\chi^2_{\mathrm{dof}}$ is 1.79, decreasing to 1.53 for the
336 events with reliable angular Einstein-radius measurements.
\par

\begin{figure}[t]
    \centering
    
    \includegraphics[width=0.8\columnwidth]{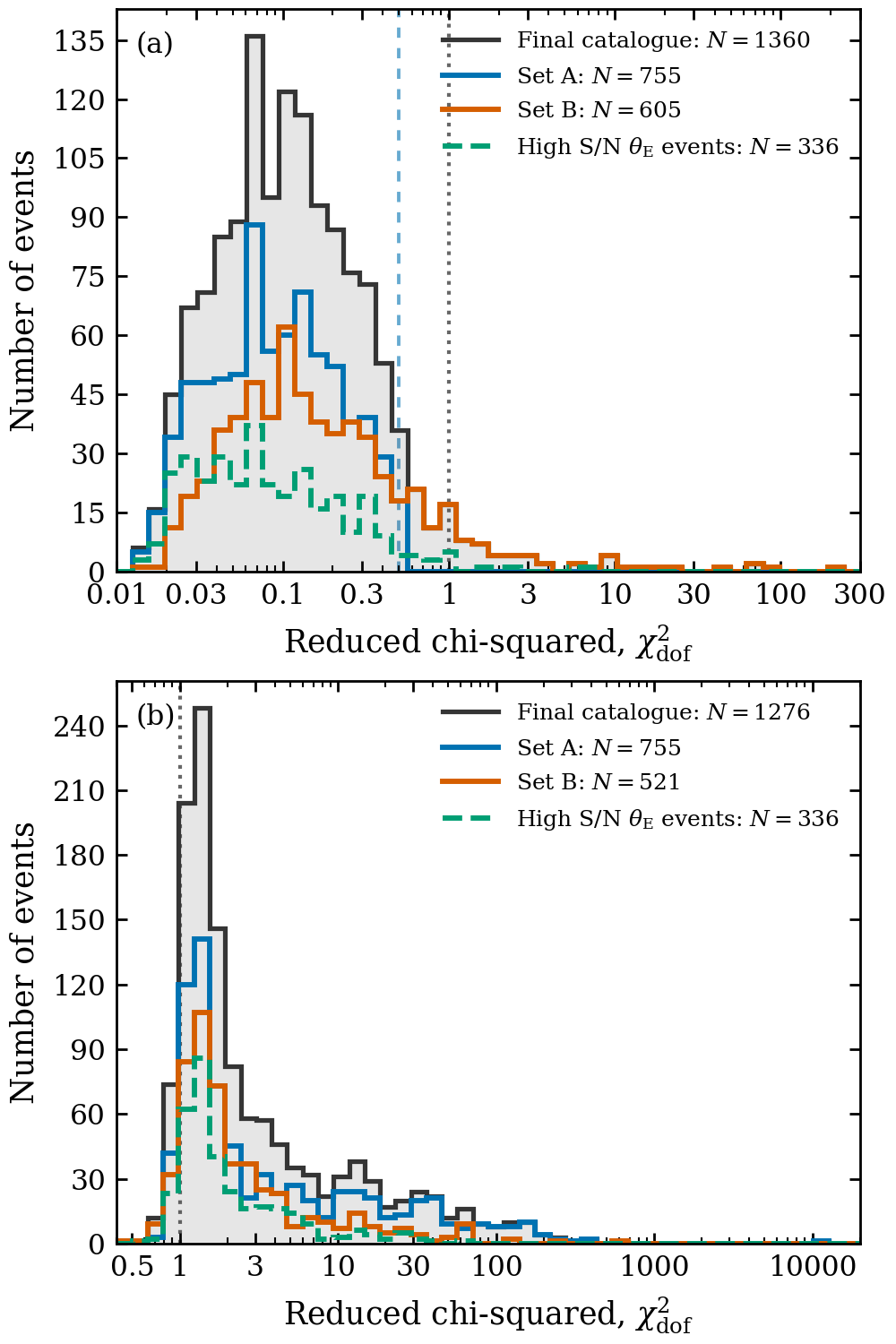}
    \caption[Reduced chi-squared distributions]{Reduced chi-squared
    distributions for (a) Level~2 photometric fits and
    (b) Level~3 astrometric fits.
    The final catalogue is shown in grey, Set~A in blue,
    Set~B in orange, and the 336 high-S/N $\thetaE$ events
    in dashed green.
    Histograms show event counts in logarithmically spaced bins;
    legends give sample sizes.
    Dotted vertical lines mark $\chi^2_{\mathrm{dof}}=1$.
    The blue dashed line marks the photometric selection
    threshold for Set~A.
    The 84 failed astrometric fits, recorded with zero
    $\chi^2$, are excluded from panel~(b).}
    \label{fig:results-fit-chi2}
\end{figure}
\endgroup

\subsection{Mean BP/RP spectra}
\label{ssec:results-mean-xp}

\begin{figure}
    \centering
    \includegraphics[width=0.8\columnwidth]{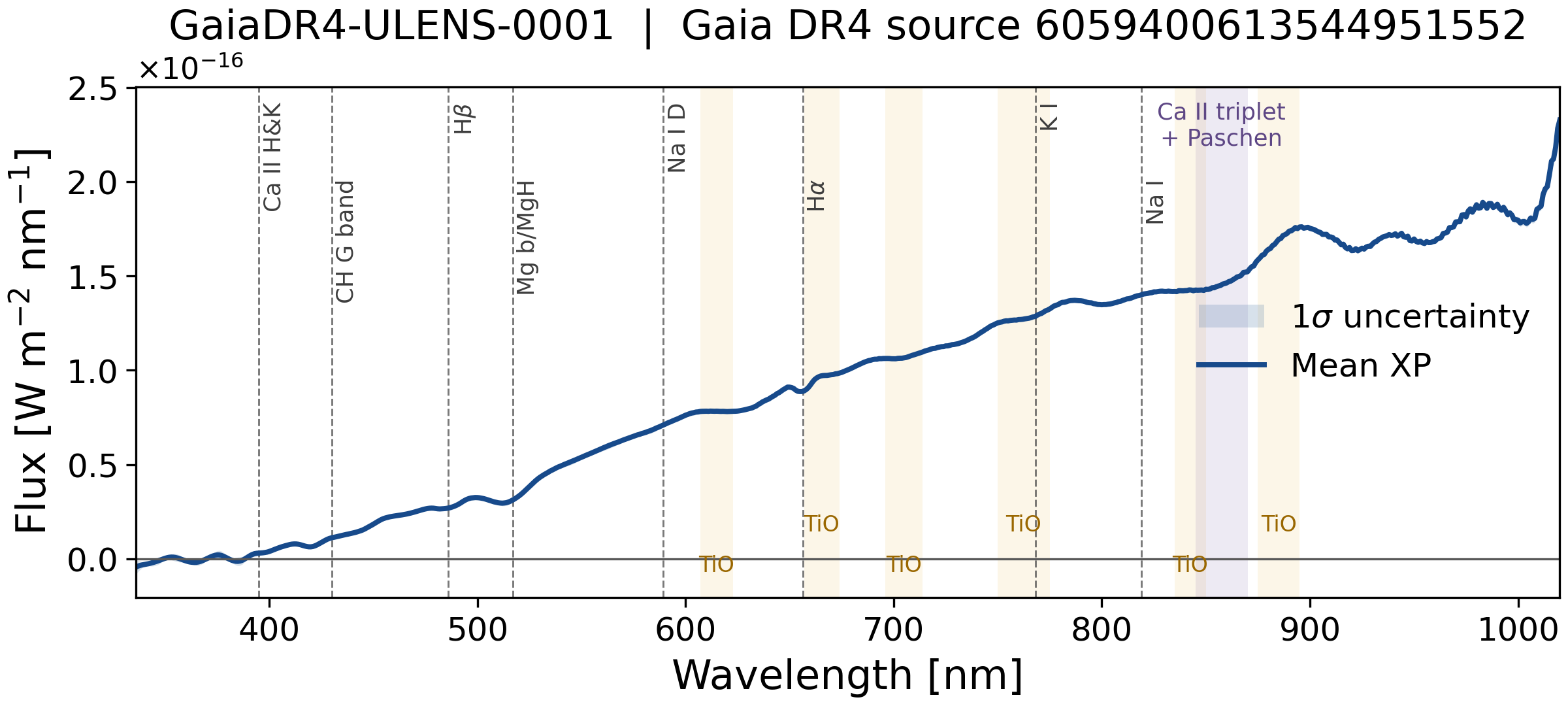}\\[3pt]
    \includegraphics[width=0.8\columnwidth]{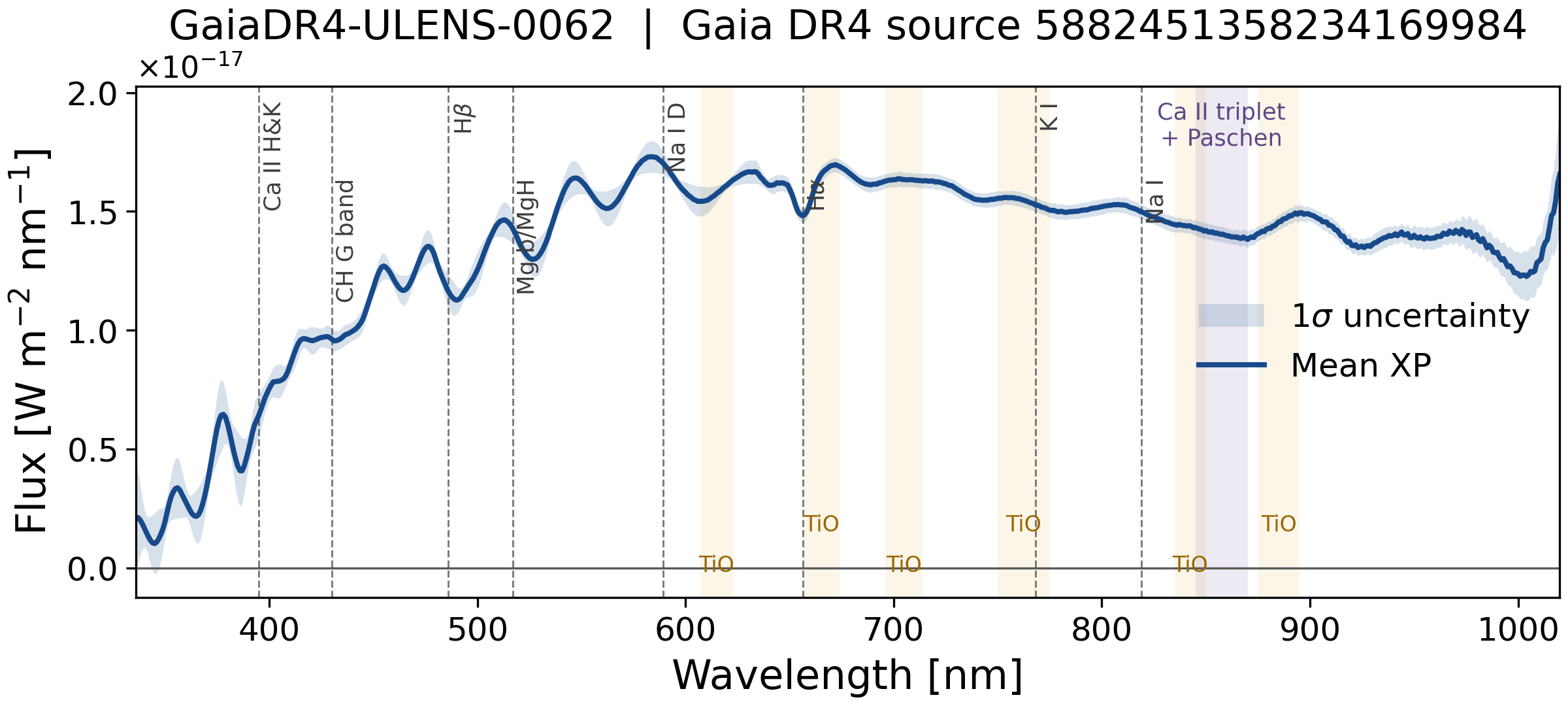}
    \caption[Examples of mean XP spectra]{Mean BP/RP (XP) spectra of
    \#0001 (6059400613544951552) at the top and \#0062 (5882451358234169984) at the bottom. The shaded bands
    show the $1\sigma$ uncertainties; selected atomic and molecular spectral
    features are marked for reference. Generated with the GaiaXPy Python package \citep{DPACP-311}.}
    \label{fig:results-mean-xp-examples}
\end{figure}

Although both mean and epoch BP/RP spectra were available, they were not used
directly by the microlensing candidate-selection pipeline. Mean XP spectra are
nevertheless available for all but two events in the final catalogue and
provide complementary information on the spectral energy distributions of the
sources. In general, the XP spectra become too noisy to be informative for
sources fainter than approximately $G=18$~mag, except for very red targets,
for which a detectable signal can persist at fainter magnitudes. 
Two examples are shown in Fig.~\ref{fig:results-mean-xp-examples}.
The mean XP spectra show no significant H$\alpha$ emission, which would be an indication of a potential cataclysmic variable, Be-type star, or young stellar object---all classical microlensing contaminants. The only exception is \#1183 (5955690141314538624), which shows a significant H$\alpha$ emission line; nevertheless, its light curve still follows the characteristic microlensing shape.

\begin{figure*}[!h]
    \centering
    \includegraphics[width=0.4455\textwidth]{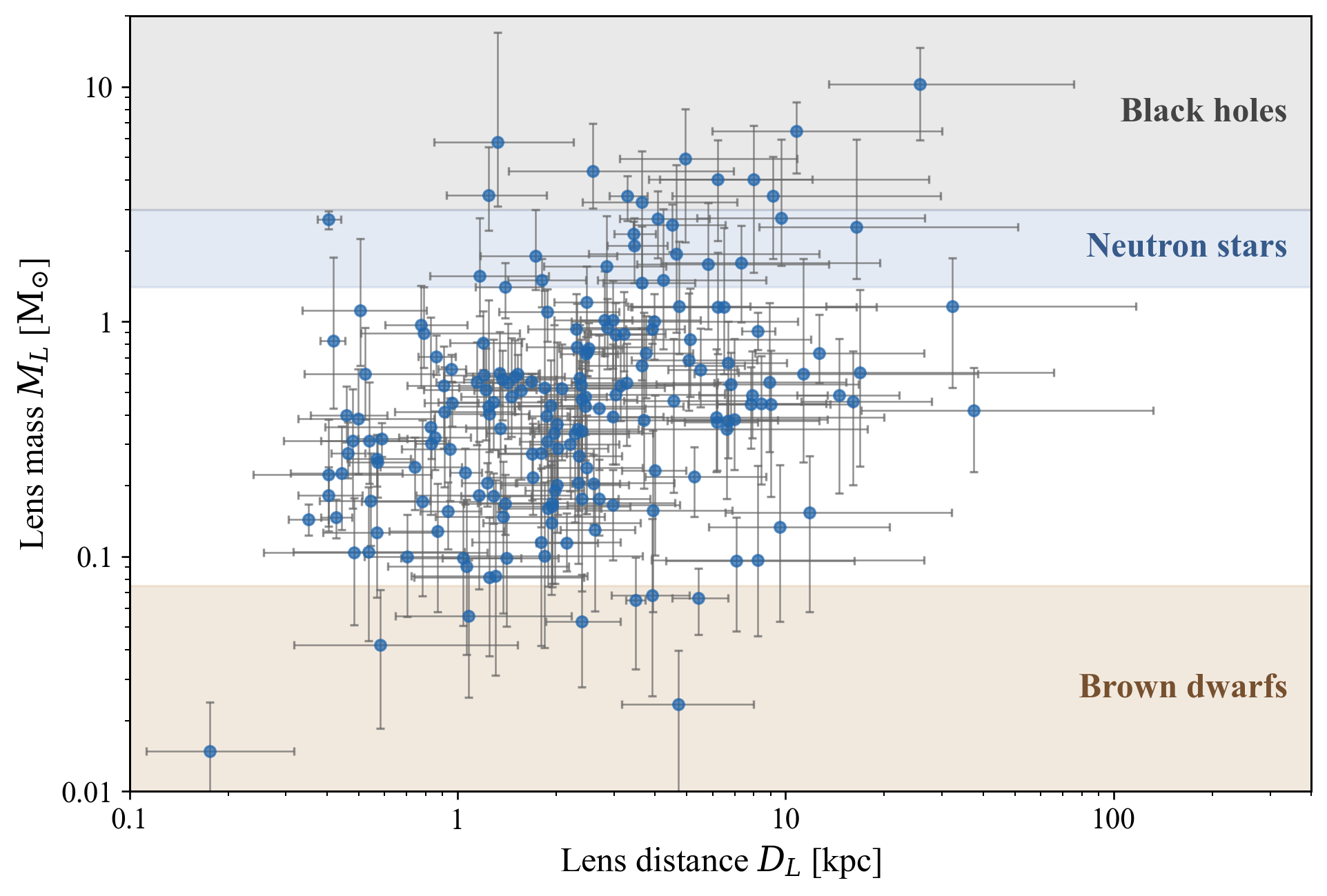}\hspace{0.009\textwidth}
    \includegraphics[width=0.4455\textwidth]{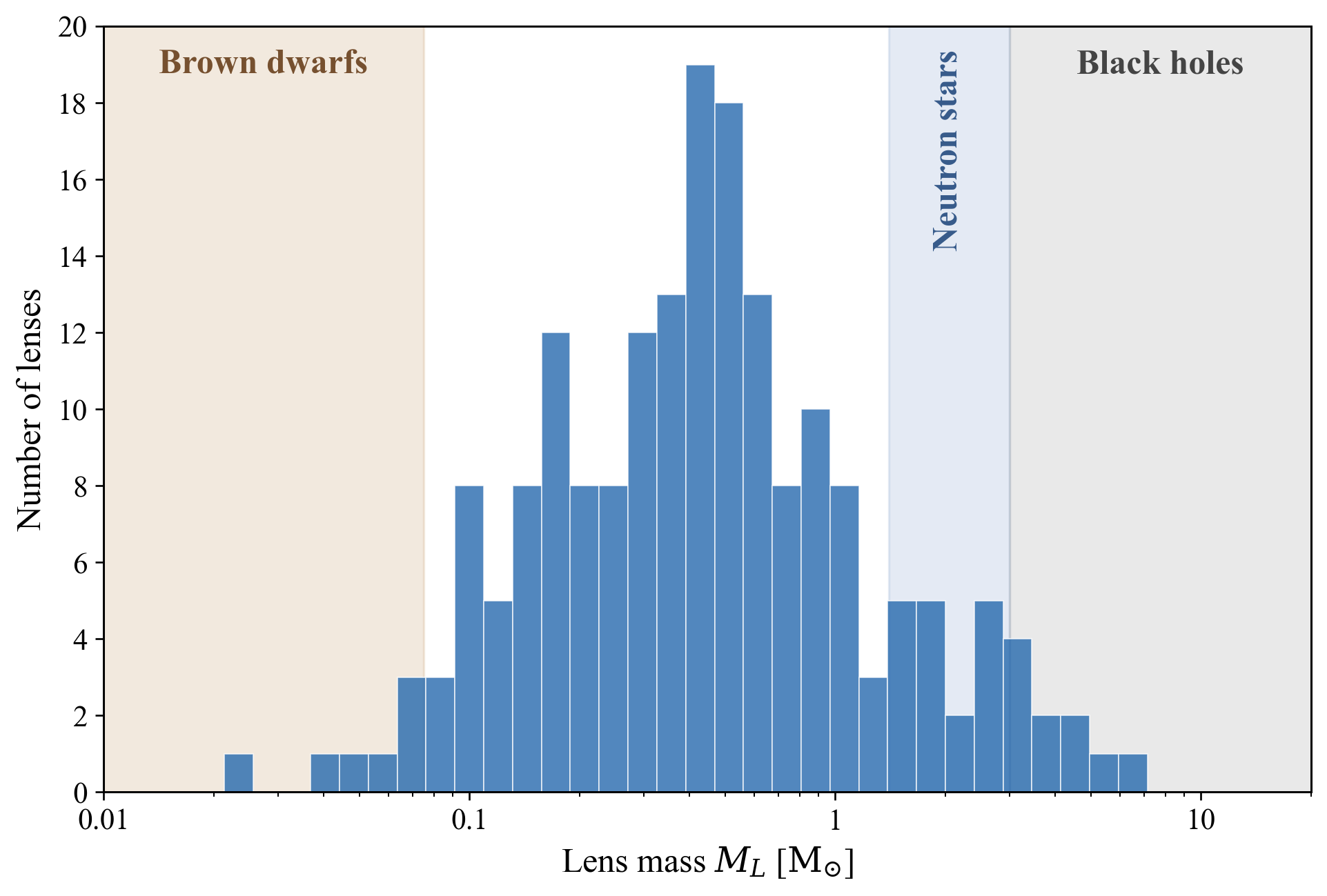}
    \caption[Lens masses and distances]{Lens-mass results for all 192 events
    retained after the astrometric and photometric reliability tests. Left:
    lens mass as a function of lens distance; each point and its error bars
    summarise the marginal posterior distribution for one event. Right:
    distribution of the posterior lens-mass estimates. The shaded regions indicate nominal
    brown-dwarf, neutron-star, and black-hole mass ranges.}
    \label{fig:lens_masses_mass_distance_distribution}
\end{figure*}

\subsection{Problematic and diagnostic cases}
\label{ssec:results-bad-cases}

Visual inspection and examination of processing flags identified a small number of solutions for which the model
parameters should be interpreted with caution. For \#1280 (5241832384471956480), the Level~2 model does not provide a
good fit to the photometric evolution, whereas the simpler Level~0 and Level~1
solutions are acceptable. The Level~2 parameters, and consequently the
associated astrometric interpretation from Level~3, should therefore not be used for this event without additional modelling.

Light curves of several sources contain multiple brightening outliers: \#0683 (5298934524418629120), \#0834 (5259294798082907904) and \#0991 (5300280227888771712). These points were masked out during the processing as potential outliers; however, they might still be genuine outbursts, which would indicate that these events are not due to microlensing but rather contaminants like cataclysmic variables.
Additional high-resolution imaging and spectroscopic and photometric follow-up can establish whether these events are microlensing events or contaminants. Archival ATLAS/ASAS-SN photometry shows no additional outbursts.

\#0006 (4084984459435880064) and \#0021 (5864043300204348416) likely exhibit finite-source effects, which are not
included in the fitted microlensing model. This interpretation is particularly
consistent with the small Einstein radius measured for \#0021.
Event \#0059 (5842035376687579904) was also identified as having a non-single-star solution;
however, microlensing provides a more likely explanation for its astrometric
deviation from the five-parameter model. See \gaia\ \drfour\ documentation for further details. 

Events \#0834 (5259294798082907904) and \#0996 (5281198478449037312) show microlensing-like photometric rises during densely sampled early epochs. However, the astrometric data for these epochs have been flagged as potentially affected by blending from the second field-of-view (so-called parasitic source effect). The astrometric models for these events are therefore unreliable, and their large measured $\thetaE$ values should not be used for lens-mass inference.

\section{Lens masses and other physical parameters}
\label{sec:lens-masses}

For events with a high-signal-to-noise angular Einstein radius and {detected} microlensing parallax,
we derive the lens mass, distance, and other physical lens parameters by
transforming the 1D Gaussian posterior distributions of the microlensing parameters from
the Level~2 and Level~3 models.  The lens mass and distance are
\begin{equation}
    M_{\rm L}=\frac{\thetaE}{\kappa\pi_{\rm E}},
    \qquad
    D_{\rm L}=\frac{{\rm au}}{\thetaE\pi_{\rm E}+\omega_{\rm S}},
    \label{equ:lens_masses_mass_distance}
\end{equation}
where $\pi_{\rm E}=(\pi_{{\rm E},N}^2+\pi_{{\rm E},E}^2)^{1/2}$ is computed
from the Level~2 parameters and $\omega_{\rm S}$ is the source parallax from
the Level~3 model.
We used a crude method based on parameters from separate fits, as required by the \gaia\ processing pipeline. Nevertheless, as discussed by \citet{Pucek2026}, this method yields good estimates of lens parameters.

Using parameters expressed in the same {heliocentric} reference frame, the lens proper motion and transverse velocity are
\begin{equation}
    \boldsymbol{\mu}_{\rm L}
    = \boldsymbol{\mu}_{\rm S}+\boldsymbol{\mu}_{\rm rel}
    = \boldsymbol{\mu}_{\rm S}
    + \frac{\thetaE}{t_{\rm E}}
      \frac{\boldsymbol{\pi}_{\rm E}}{\pi_{\rm E}},
    \qquad
    v_{{\rm L},\perp}=D_{\rm L}\lvert\boldsymbol{\mu}_{\rm L}\rvert,
    \label{equ:lens_masses_motion}
\end{equation}
where $\boldsymbol{\mu}_{\rm S}$ is measured by the Level~3 model and
$\boldsymbol{\pi}_{\rm E}=(\pi_{{\rm E},N},\pi_{{\rm E},E})$ sets the
direction of the relative lens--source motion.
For the lens measurements, we restricted the sample to events with a high-signal-to-noise $\thetaE$
measurement (as discussed above), a Level~2 timescale $t_{\rm E}>40$~d, and a finite
parallax measurement satisfying $\pi_{\rm E}/\sigma_{\pi_{\rm E}}>1$. 
This limited the sample to 192 events, for which the lens mass could be estimated from Level~2 and Level~3 parameters. 
Microlensing parallaxes derived from sparsely sampled \gaia\ data may still be biased. These estimates should therefore be treated with caution until joint photometric and astrometric models, supplemented with additional photometry, are studied.

Figure~\ref{fig:lens_masses_mass_distance_distribution} presents the lens
masses and distances inferred entirely from the \gaia\ \drfour\ data for the
192 events retained after the astrometric and photometric reliability tests.
Each measurement is represented by its marginal posterior distribution{, assuming Gaussian}. 
To compute the lens distance, we derive the source distance by transforming the
{Level~3 Gaussian} distribution of $\omega_{\rm S}$, rather than simply
inverting its point estimate, and propagate this transformed distribution
through the calculation of $D_{\rm L}$. The shaded regions mark tentative
mass ranges for brown dwarfs, neutron stars, and black holes; these boundaries
are intended only as a guide and do not by themselves establish the nature of
an individual lens.
One of the lowest masses with the smallest mass uncertainty is obtained for \#0021 (5864043300204348416, {Kalmysia}), a
brown-dwarf lens candidate with $M_{\rm L}=0.0664^{+0.0227}_{-0.0199}\,M_\odot$ at
$D_{\rm L}=5.418^{+1.261}_{-0.915}\,\mathrm{kpc}$; its photometric and astrometric data
are shown in Fig.~\ref{fig:results-example-0021}.

The main concentration of the mass distribution peaks at approximately
$0.4\,M_\odot$ and is most likely dominated by low-mass main-sequence stars.
Mass alone cannot distinguish these objects from white dwarfs in the
overlapping mass range, while neutron stars below the adopted
$1.4\,M_\odot$ boundary would likewise be indistinguishable from
main-sequence lenses.  The lens distances generally have substantially larger
fractional uncertainties than the masses because they depend on the Level~3
source parallax, $\omega_{\rm S}$, whose astrometric precision deteriorates
towards fainter source magnitudes.

The standout neutron-star candidate is \#0759
(4090441747947769856, {Balorysia}).  Its posterior gives a lens mass of
$M_{\rm L}=2.72^{+0.24}_{-0.24}\,M_\odot$, and a lens distance of
$D_{\rm L}=0.405^{+0.036}_{-0.031}\,\mathrm{kpc}$.  It is the only
neutron-star candidate in this sample with a median lens distance below
1~kpc. As for all mass-based classifications in this work, confirming its
compact-remnant nature requires further constraints on any lens flux and a
more detailed joint analysis of the photometric and astrometric data.

\begin{figure*}
    \centering
    \includegraphics[width=0.285\textwidth]{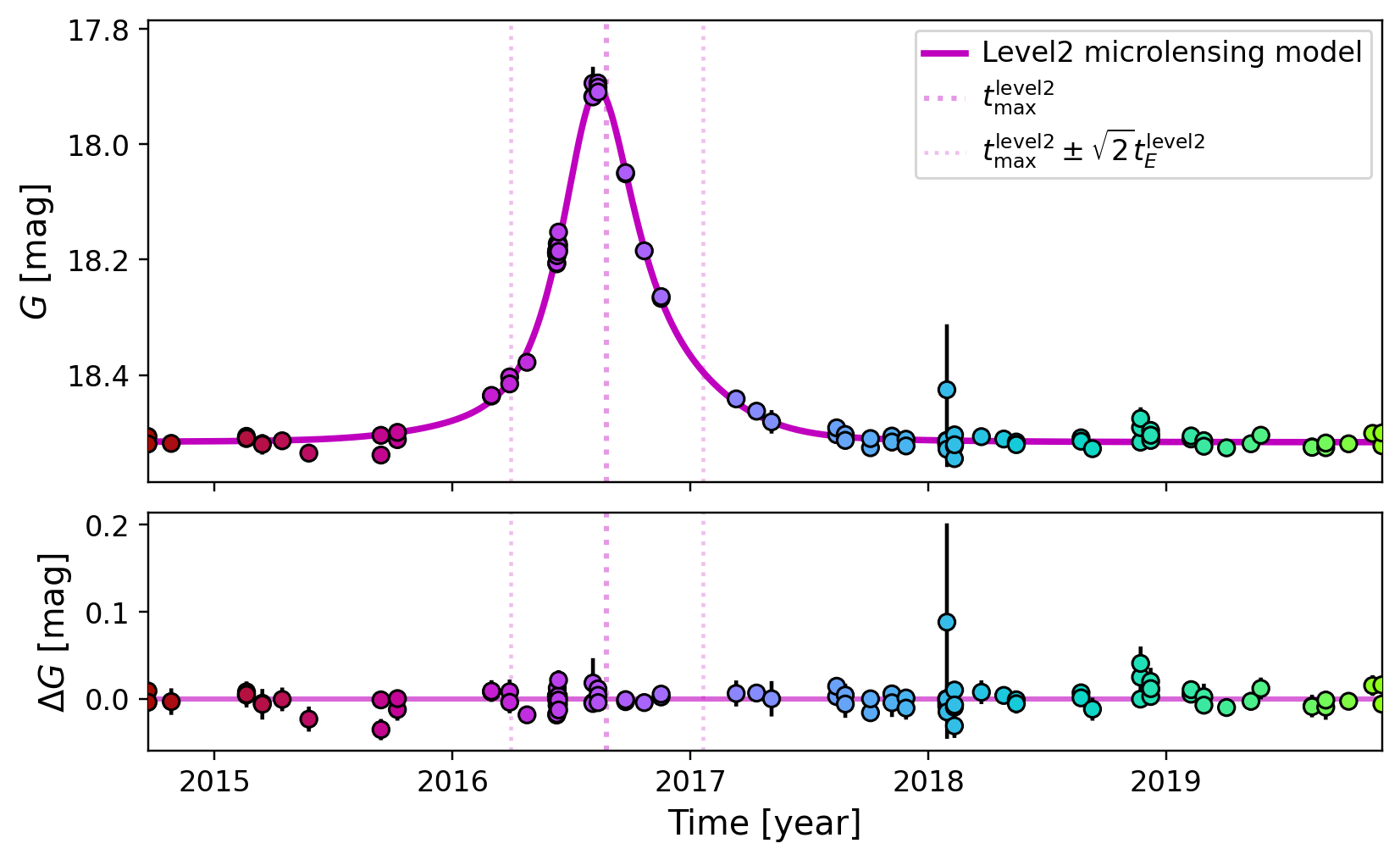}\hfill
    \includegraphics[width=0.285\textwidth]{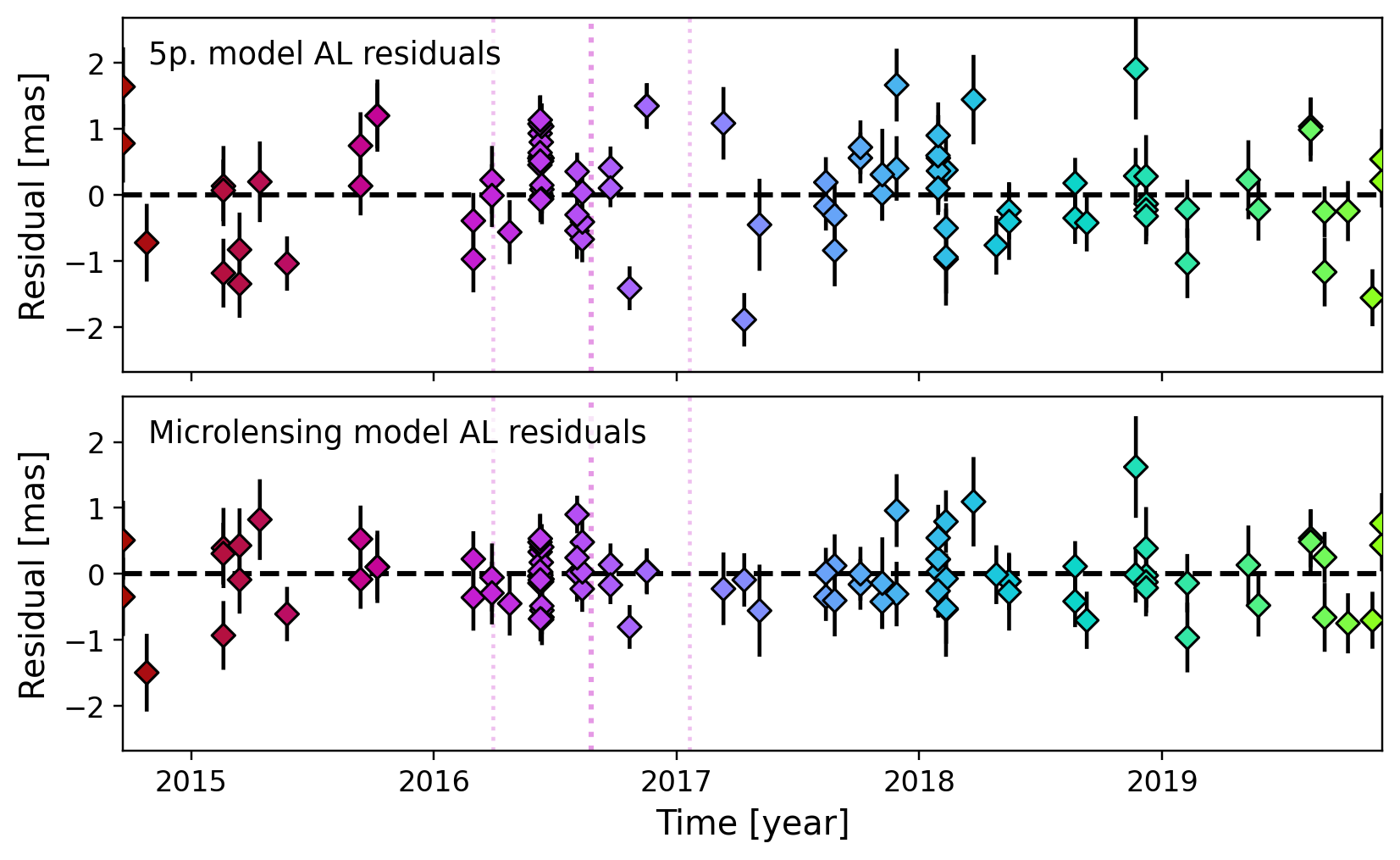}\hfill
    \includegraphics[width=0.415\textwidth]{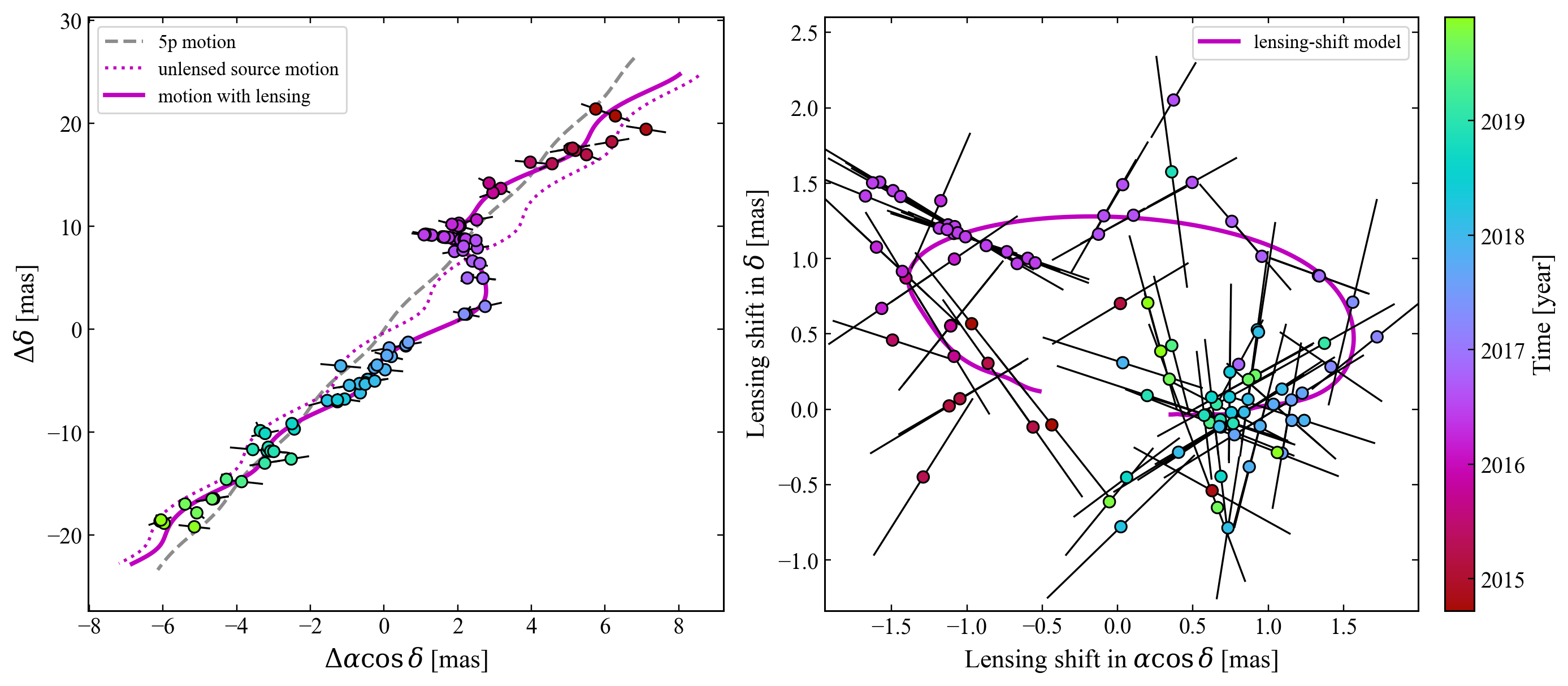}
    \caption[Photometry and astrometry of GaiaDR4-ULENS-0826]{Photometric and
    astrometric data for the best massive dark lens candidate \#0826
    (4511290951726598656, {Izanamisia}), with $\thetaE=4.711\pm0.359\,\mathrm{mas}$,
    $M_{\rm L}=5.81^{+11.18}_{-2.71}\,M_\odot$, and
    $D_{\rm L}=1.33^{+0.93}_{-0.47}\,\mathrm{kpc}$. From left to right: the $G$-band light curve and
    residuals of the Level~2 photometric model; the along-scan residuals of
    the five-parameter and Level~3 astrometric microlensing models; and the
    two-dimensional astrometric trajectory, shown both with the source motion
    and after isolating the lensing displacement. Points are colour-coded by
    observation epoch. The associated movie is available online.}
    \label{fig:lens_masses_0826_data}
\end{figure*}

One of the most massive candidates is \#0826 (4511290951726598656, {Izanamisia}), for
which the \gaia-only solution gives
$M_{\rm L}=5.81^{+11.18}_{-2.71}\,M_\odot$.  Its photometric signal and the
one- and two-dimensional astrometric signatures are shown in
Fig.~\ref{fig:lens_masses_0826_data}.
An accompanying animation illustrates \gaia's scanning observations of a
modelled astrometric microlensing loop for this candidate.
Two further massive-lens candidates are \#0371 (4048864055145726976, {Yamisia}), with
$M_{\rm L}=6.45^{+2.15}_{-2.15}\,M_\odot$, and \#0148
(4117363771228134400, {Tartarysia}), with $M_{\rm L}=10.27^{+4.39}_{-4.34}\,M_\odot$.
For both events, the \gaia\ photometry provides a weak constraint on the
microlensing parallax and its uncertainty.  
These events therefore require a more detailed analysis, which could include incorporating external datasets, multidimensional sampling algorithms, or a joint fit to astrometric and photometric time-series data. 

\begin{figure}[t]
    \centering

    \includegraphics[width=0.765\columnwidth]{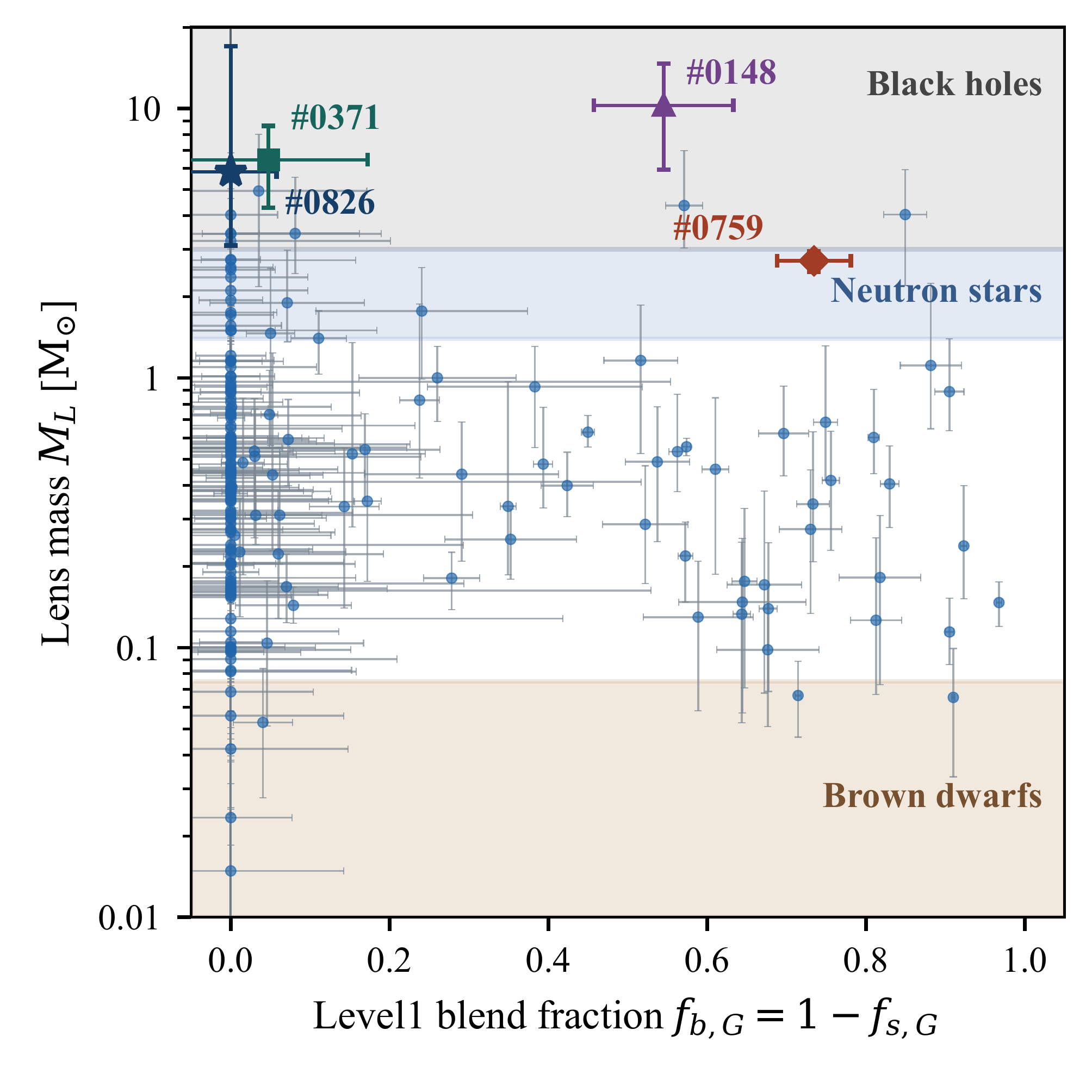}
    \caption[Lens mass versus blend fraction]{Inferred lens mass versus the
    $G$-band blended baseline-light fraction,
    $f_{{\rm B},G}=1-f_{{\rm S},G}$, from Level~1 for the 192 events with
    mass estimates. Points show mass medians; vertical bars span the
    16th--84th percentiles, and horizontal bars show formal
    one-standard-deviation uncertainties in the blend fraction.
    The blend fractions and masses are
    obtained from separate models, and blended light need not come from
    the lens.}
    \label{fig:lens_masses_blend_fraction}
\end{figure}

{
Figure~\ref{fig:lens_masses_blend_fraction} compares the inferred lens masses
with the $G$-band blended-light fractions,
$f_{{\rm B},G}=1-f_{{\rm S},G}$, from the Level~1 photometric fits.
For \#0759, $f_{{\rm B},G}=0.734\pm0.046$, whereas \#0826 has a best-fit
$f_{{\rm B},G}=0$ with a formal uncertainty of 0.058.
The blend fractions and masses come from separate models, and any blended
light need not originate in the lens.}

\begin{figure}
    \centering
    \includegraphics[width=0.765\columnwidth]{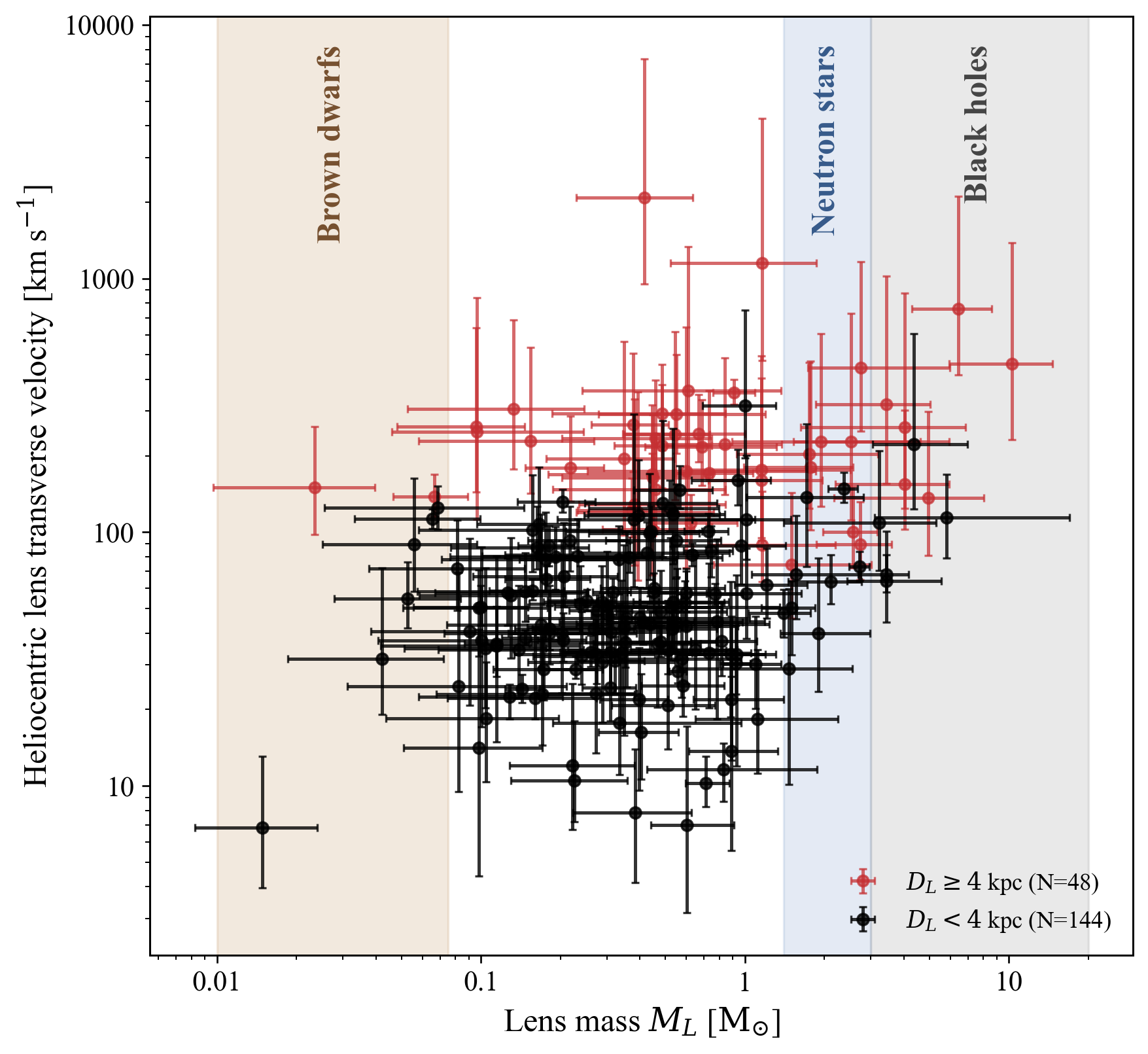}
    \caption[Lens transverse velocities]{Heliocentric lens transverse velocity
    as a function of lens mass. Lenses at different estimated distances are marked with different colours.}
    \label{fig:lens_masses_transverse_velocity}
\end{figure}

Using the inferred lens proper motions and distances, we also calculated the
heliocentric transverse velocities, shown as a function of lens mass in
Fig.~\ref{fig:lens_masses_transverse_velocity}. The distribution spans a broad
range of velocities, although most values ($<100$ km/s) are consistent with
nearby lenses co-rotating with the Sun on their Galactocentric orbits. The
higher velocities are predominantly associated with lenses towards the bulge.
Only a couple of neutron-star and black-hole candidates within 4~kpc have notably
higher velocities, which may reflect their relatively high natal kicks.

\section{Discussion}
\label{sec:discussion}

\subsection{Detection efficiency and contamination rate}
\label{ssec:discussion-detection-rate}

We assessed the recovery of previously known microlensing events by
cross-matching the final \gaia\ \drfour\ Set~A+B catalogue with the literature
reference sample described in \secref{ssec:data-external}.  The analysis was
restricted to events with published peak times within \gaia's observing-time
coverage; all timescale selections and bins use published literature
$t_{\rm E}$ rather than \gaia-fitted values.  Among 6,471 events with
published $t_{\rm E}$, 548 are recovered, corresponding to a
literature-reference recovery fraction of $8.5\%$.

Recovery increases strongly with timescale, from $3.3\%$ for 10--20~d, to $17.2\%$ for 40--80~d and $30.1\%$ for 160--320~d.  For the
$t_{\rm E}>20$~d subsample, the overall recovery is $13.5\%$ (490 of 3,643
events) and remains lowest towards the Galactic centre, at $9.7\%$ for
$0\degr<l<5\degr$ and $11.8\%$ for $-5\degr<l<0\degr$, increasing to 
$21.4\%$ for $-10\degr<l<-5\degr$ and approximately $40$--$57\%$ for
$|l|>10\degr$. At
fixed $t_{\rm E}>20$~d, recovery is similar at $|b|<5\degr$
($12.7$--$13.6\%$) and increases to $19.5\%$ for
$5\degr<|b|<10\degr$.  These values represent recovery relative to the
heterogeneous literature sample, rather than an absolute \gaia\ selection
function. The high incompleteness of the \gaia\ microlensing catalogue is primarily driven by the sparse sampling (typically a set of two observations every $\sim$ 30 days), compared to usually daily (or even intra-daily) cadences of ground-based surveys. \gaia\ sampling is moreover even sparser in the regions of the Galactic bulge, where the microlensing event rate is the highest (typically one set of two observations every 80--100 days). 

The light curves of three events---\#0683, \#0834, and \#0991---contain
multiple bright outliers that were masked during processing. These could be
genuine outbursts, as expected for contaminants such as cataclysmic variables
(\secref{sec:results}). If all three objects are contaminants, they would
represent $3/1360=0.22\%$ of the final catalogue. This remains a provisional
contamination estimate: archival ATLAS and ASAS-SN photometry shows no further
outbursts for these sources, and additional photometric follow-up is needed to
establish their nature. Their red mean \gaia\ BP/RP spectra also do not support
the cataclysmic-variable interpretation. The restriction to red sources
($G_{\rm BP}-G_{\rm RP}>1$) should further reduce the contamination rate.

\begingroup

\subsection{Binary lenses and sources}
\label{ssec:discussion-binarity}

The search and modelling were designed for events whose observed
light curves can be described by a single-source, single-lens
model, including annual parallax. We did not undertake a systematic
search for binary lenses or sources, or fit binary models.
The selection therefore favours single-lens-like light curves.
Nevertheless, the sparse \gaia\ sampling can miss short-lived
binary signatures, including caustic crossings, and some binary
configurations can produce light curves closely resembling
single-lens events \citep{2025ApJ...980..103A}.
Undetected binarity may consequently bias the inferred
$t_{\rm E}$, $\pi_{\rm E}$, and $\thetaE$.
In particular, source orbital motion can mimic a photometric
parallax signal \citep{2003MNRAS.339..925S}.

Gaia16aye provides an instructive example.
This established binary-lens event \citep{Wyrzykowski2020}
is retained in the literature-selected Set~B as
GaiaDR4-ULENS-0060, but its single-lens models provide poor fits:
the photometric and astrometric reduced chi-squared values
are approximately 83 and 65, respectively.
It is excluded from both the high-S/N $\thetaE$ subset and
the lens-mass sample. As expected for a binary lens, its complex astrometric trajectory was not reproduced by our model. Its catalogue parameters should therefore
not be interpreted as a physical single-lens solution.
Despite these poor fits, its position in
Fig.~\ref{fig:results-parameter-spaces} is not an obvious
parameter-space outlier.

Extreme fitted parameters can flag events requiring further
investigation, but are not unique indicators of binarity.
Sparse coverage, blending, and poorly constrained parallax
can also produce such solutions. Conversely, apparently
ordinary parameter values do not exclude binary systems.
We therefore do not infer a binary-contamination fraction from
these distributions. Quantifying this contribution requires
binary-event simulations incorporating the \gaia\ sampling and
selection, together with dedicated modelling using denser
external photometry where available.
\par
\endgroup

\subsection{Microlensing events towards the LMC}
\label{ssec:discussion-lmc-candidates}

Two events lie towards the Large Magellanic Cloud: \#0220
(4658033972597166208) and \#1106 (4651390761991393536).  Both
were discovered in real time by \gaia\ Science Alerts, as Gaia18cta and Gaia19eie, respectively.

\#0220 is also reported by OGLE as OGLE-LMC-15
(OGLE-IV identifier LMC516.29.8037), whereas GaiaDR4-ULENS-1106 has no known
OGLE microlensing counterpart. 
OGLE-LMC-15 is included in the 20-year OGLE LMC analysis, which identified
16 microlensing events in total \citep{2024ApJS..273....4M}.
OGLE finds a 2018 peak and a timescale of
$t_{\rm E}=32.2$~d; its parallax solutions give $t_{\rm E}\simeq31$~d.  The timescale inferred from the \gaia\ data is consistent with these values.

For both events, the \gaia\ measurements do not constrain $\thetaE$ or
$\pi_{\rm E}$ sufficiently for a reliable determination of the lens mass and
distance; both sources are relatively faint at baseline.  If the source lies
in the LMC and the lens is in the Milky Way disc or halo, the angular Einstein
radius could nevertheless be measurable, particularly for a lens mass above
$1\,M_\odot$.  Detailed re-modelling, including the photometric follow-up
available through BHTOM (bhtom.space) \citep{Wyrzykowski2024BHTOM} and the archival
OGLE photometry, is required to obtain stronger constraints.  At present,
their interpretation is most consistent with LMC self-lensing, as for the other LMC microlensing events \citep{1994Sahu,2009Wyrzykowski,2024ApJS..273....4M}.

\subsection{Microlensing event with the source in the Sagittarius dwarf spheroidal galaxy}
\label{ssec:discussion-sgr-0046}

GaiaDR4-ULENS-0046 (4047445345791704576) is a new event without an
external literature microlensing identification.  It lies at
$(l,b)=(4.7256\degr,-10.3340\degr)$, $3.96\degr$ from the centre of the
Sagittarius dwarf spheroidal galaxy (Sgr dSph; \citealt{IbataGilmoreIrwin1994}), and is therefore plausibly
located within the extended Sgr remnant.  

The source proper motion inferred from the astrometric microlensing model,
$(\mu_{\alpha^*},\mu_\delta)=(-2.7518\pm0.0160,-1.3015\pm0.0124)\,{\rm mas\,yr^{-1}}$,
is consistent with the systemic motion of Sgr, approximately
$(\mu_{\alpha^*},\mu_\delta)=(-2.705,-1.365)\,{\rm mas\,yr^{-1}}$
\citep{VasilievBelokurov2020}. The Gaia \drfour\ photometric distance is estimated at 27.3~kpc, while the
microlensing-model source-distance posterior is
$D_{\rm S}=22.5^{+24.6}_{-8.1}$~kpc; both are compatible with the Sgr dSph
distance of approximately 26~kpc. These astrometric and distance indicators
suggest that the source likely belongs to Sgr dSph.

The parallax fit gives $t_{\rm E}=39.31\pm3.76$~d, and while the Einstein radius is well constrained ($\thetaE=1.075\pm0.098$~mas), the parallax constraint is very modest ($\pi_{\rm E}$ S/N$\simeq2.1$), hence physical inferences should be treated cautiously. Posterior draws give
$M_{\rm L}=0.228^{+0.195}_{-0.076}\,M_\odot$ and
$D_{\rm L}=1.52^{+1.16}_{-0.48}$~kpc. Thus the solution is consistent with a
nearby, low-mass Milky Way lens lensing a possible Sgr source.  

\subsection{Dark-lens candidates}
\label{ssec:discussion-dark-lenses}

The mass measurements presented in \secref{sec:lens-masses} identify a
particularly interesting subset of the catalogue for which the lens may be a
compact remnant. The mass-posterior sample includes 17 candidates in the
neutron-star range and 11 candidates with masses above $3\,M_\odot$, which
are therefore potential isolated black holes. These classifications are
provisional: mass alone does not demonstrate that a lens is dark. In particular, an ordinary star can have a mass overlapping the white-dwarf or low-mass
neutron-star ranges, and the inferred mass and distance retain the systematic
uncertainties of the photometric-parallax and astrometric models. 
Nevertheless, the observed mass distribution of potential dark lenses remains consistent with previous microlensing studies suggesting no mass gap between NS and BH \citep{Wyrzykowski2020b}.

The Level~1 blended photometric fit provides a diagnostic of additional
light, in particular for the most massive lenses, which have the smallest
microlensing parallaxes.  For most events with lenses in NS and BH mass ranges, the $G$-band source-flux fraction $f_{{\rm S},G}$ is close to unity.  For potentially blended cases, we compare
the inferred lens/blend flux with that expected for a main-sequence lens at
the inferred mass and distance.  
{Among the events with
well-constrained lens distances, six either have a best-fit blend fraction
of zero or an expected main-sequence lens flux that exceeds the best-fit
blended flux.}  
These comparisons neglect extinction and are not definitive, since blended light
may be unrelated to the lens.  {A zero best-fit blend fraction
lies on a model boundary and does not constitute a calibrated upper limit
on lens light.}  Moreover, unmodelled lens light dilutes the
astrometric microlensing displacement, making the fitted $\thetaE$ a lower
limit, whereas its effect on $\pi_{\rm E}$ is less straightforward.
A more detailed study of
the impact of blending on lens inference is provided in the \gaia\ \drfour\
Microlensing Documentation.

GaiaDR4-ULENS-0826 (4511290951726598656, {Izanamisia}), shown in Figure~\ref{fig:lens_masses_0826_data}, remains the strongest black-hole
candidate in the \gaia\ \drfour\ sample with the best determined mass. Its posterior lens mass and distance
are $M_{\rm L}=5.81^{+11.18}_{-2.71}\,M_\odot$ and
$D_{\rm L}=1.33^{+0.93}_{-0.47}\,\mathrm{kpc}$, respectively. 
These mass and distance estimates are similar to those of Gaia~BH2
($8.9\pm0.3\,M_\odot$ at $1.16\pm0.02\,\mathrm{kpc}$)
\citep{2023MNRAS.521.4323E}.
{
Although its \gaia\ light curve is particularly well sampled, the
microlensing parallax is only weakly constrained,
$\pi_{\rm E}=0.0954\pm0.0896$.
Since $M_{\rm L}\propto\theta_{\rm E}/\pi_{\rm E}$, this uncertainty
dominates the mass inference and produces a long high-mass tail,
accounting for the broad, asymmetric mass interval.
}
The Level~1 blended fit yields
$f_{{\rm S},G}=1$, and the event lies away from the most crowded regions,
making blending with additional sources less likely. 
{The quoted central mass interval does not extend to white-dwarf
masses, but a robust assessment of alternative lens interpretations
requires a joint photometric--astrometric analysis.
A sufficiently close compact binary could also mimic a single lens, but
such configurations were not modelled here and cannot be verified with the present data.}

The two even more massive candidates \#0371 and \#0148 merit priority study and follow-up,
but their present \gaia-only solutions should be regarded as candidate
selection rather than black-hole detections.  Joint fits to the \gaia\ time
series and denser ground-based photometry would improve the parallax and
blending constraints.  Multi-band imaging or epoch BP/RP spectra can search
for a colour excess from a luminous lens, and high-angular-resolution imaging
after sufficient lens--source separation can directly measure or limit lens
flux. The remaining dark lens candidates are presented in detail in the Documentation. 

The lens mass selection also yielded eight objects with masses below the hydrogen-burning limit of 0.075 $M_\odot$, i.e. candidates for brown dwarfs. 
The lowest mass was computed for bulge event \#0252 (4068833935060010240, {Gugurmisia}), also known as OGLE-2017-BLG-1598, BLG632.28.95184, KMT-2017-BLG-1072, with a mass of
\(M_L = 0.0149^{+0.0091}_{-0.0066}\,M_\odot\) (about 15.6 Jupiter masses) and a distance of only \(D_L = 0.176^{+0.141}_{-0.063}\) kpc. These extreme values are driven primarily by a very large value of \(\pi_E = 6.82^{+1.95}_{-1.87}\) and relatively small but well-constrained \(\theta_E = 0.825 \pm 0.355\) mas. Given the sparse photometric sampling of the event, a full fit involving any available external photometry and \gaia\ astrometry is needed to confirm the nature of this and most of the events with large parallax values.

\subsection{Galactic distribution of sources and lenses}
\label{ssec:discussion-galactic-distribution}

Figure~\ref{fig:galactic-lens-source-positions} shows the projected
Galactocentric positions of the lenses for all 192 events with mass estimates. 
The symbol colour denotes the inferred lens-mass class as in
Figure~\ref{fig:lens_masses_mass_distance_distribution}.
Most lenses lie within 1--3~kpc of the Sun towards the Galactic centre,
but there are also clear correlations with the spiral arms (in particular, with the nearby part of the {Carina--Sagittarius Arm}), 
as well as the Galactic centre itself. 
Interestingly, the lenses at very high Galactic longitudes can be associated with the {Orion Arm (Local Arm)} in the opposite direction.

The inferred lens-mass classes are also shown in
Figure~\ref{fig:galactic-lens-source-positions}. In this illustrative
classification, lenses with masses above $1.4\,M_\odot$ are treated as dark,
with no lens-associated blended light, whereas lower-mass lenses are assumed
to be dominated by stars. This classification is highly tentative: owing to
the uncertainties in their mass and distance estimates, some distant
black-hole or neutron-star candidates could still be ordinary stars. Conversely, some lenses
classified as stellar may be white dwarfs, but distinguishing them from stars
is beyond the scope of this work.

Figure~\ref{fig:microlensing-absolute-cmd-dereddened} shows the
extinction-corrected colour--magnitude diagram (CMD) for the 446 sources with
the required source-parallax and extinction measurements.  The crude
red-giant subsample, shown in red, contains 199 sources; the remaining sources
populate the main sequence and other regions of the CMD.

Figure~\ref{fig:galactic-source-positions} shows the positions of these 446
sources inferred using the astrometric microlensing $\omega_{\rm S}$ and
\gaia\ extinction.  The vast majority of the red-giant subsample is in the
bulge, whereas numerous main-sequence stars trace the nearby spiral arm and
most disc-event sources are clearly associated with the main spiral
structures.  The distribution of proper motions from \gaia\ astrometry also
helps to disentangle bulge and disc sources.

\section{Summary}
\label{sec:summary}

We present the \gaia\ \drfour\ all-sky microlensing catalogue, comprising
1,360 event candidates, including 482 candidates not previously reported.
For 336 events, the \gaia\ one-dimensional astrometry yields a robust,
reliable measurement of the angular Einstein radius.  Combining
these measurements with the photometric microlensing parallax fit results and
source-distance constraints from epoch astrometry provides mass and distance estimates for 192
lenses.  This is the first catalogue in which a large sample of lenses
is characterised to estimate their physical parameters through direct, event-by-event astrometric measurements, rather than only statistically, through second-order photometric
effects, or through posterior probabilities dominated by Galactic priors.
The lens mass distribution peaks at $\simeq0.4$--$0.5\,M_\odot$, consistent with
a population dominated by low-mass stars. Its extremes include candidates
for eight brown dwarfs, 17 neutron stars, and 11 black holes.  The strongest
black-hole candidate, GaiaDR4-ULENS-0826 ({Izanamisia}),
has $M_{\rm L}=5.81^{+11.18}_{-2.71}\,M_\odot$ and
$D_{\rm L}=1.33^{+0.93}_{-0.47}\,\mathrm{kpc}$.  These classifications remain tentative: in particular, improved constraints on parallax,
blending, and lens flux are required to establish the nature of individual
dark lenses.

The inferred lens and source distances also place the events in their Galactic
context.  Most lenses, and most of the sources for which reliable distances
are available, trace the nearby spiral structure, especially the {Carina--Sagittarius Arm}, while events at high Galactic longitudes probe the outer-disc structure
associated with the {Orion Arm (Local Arm)}. We identify GaiaDR4-ULENS-0046 as a likely
case of a Milky Way lens magnifying a source in the Sagittarius dwarf
spheroidal galaxy.  Two events towards the Large Magellanic Cloud are
consistent with LMC self-lensing and hence do not require a Galactic-halo
lens.  Together, these results demonstrate the value of an all-sky survey for
connecting individual microlensing events to the stellar populations and
structures that produce them.

\gaia\ has therefore operated as a uniquely capable microlensing survey:
it provides both photometry and astrometry for the events it detects.  Its
sparse cadence leads to a low detection efficiency and often weak
photometric-parallax constraints, but the resulting catalogue nevertheless
enables direct studies of the lens population.  Targeted ground-based
photometric follow-up of selected \gaia\ Science Alerts events can overcome
the sampling limitation by refining the photometric parallax and blending
parameters.  The lessons from \gaia\ are directly relevant to future
space-based photometric--astrometric microlensing surveys, including the
Roman Space Telescope \citep{WFIRST} and ESA's potential GaiaNIR mission
\citep{Hobbs2016GaiaNIR}, which could deliver substantially more complete
microlensing samples.

Several further applications of this catalogue are beyond the scope of the
present work. Modelling of dense external light curves alongside \gaia\ data can improve
the physical parameters and the selection of dark-lens candidates. Multimodal inference simultaneously evaluating photometry and astrometry at each step, while computationally heavy, can provide tighter constraints on microlensing observables and situate lenses in their Galactic populations \citep{Kaczmarek2026INREVIEW}. The
epoch BP/RP spectra may reveal blue or ultraviolet excess from luminous
lenses, including faint white dwarfs, while high-angular-resolution imaging
after lens--source separation has grown can measure or limit lens flux.
The full \gaia\ light-curve catalogue can also be searched for binary-lens
events, while epoch astrometry can be used to identify events with little or no
photometric signature \citep{2025A&A...699A.156J}.  These extensions will
turn the present catalogue into a broader census of ordinary, faint, and dark
lenses across the Galaxy.

\section*{Data availability}

The ESA \gaia\ Archive provides the \drfour\ microlensing catalogue and
model parameters in \texttt{vari\_microlensing}, and epoch photometry,
astrometry and available mean and epoch BP/RP spectra via DataLink
(Appendix~\ref{app:archive-access}). A\&A online material contains the full
1360-event table and lens-mass and distance estimates for 192 events.

\onecolumn
\begin{appendix}
\nolinenumbers
\section{Catalogue of microlensing events}
\label{app:event-catalogue}
\FloatBarrier

Table~\ref{tab:dr4-events} lists the event number, \gaia\ \drfour\ source
identifier, equatorial coordinates at epoch J2017.5, Galactic coordinates,
and baseline $G$ brightness for a sample of the first 30 microlensing events,
sorted by their baseline brightness. 
Table \ref{tab:results-model-parameters} shows a sample of microlensing parameters obtained at different processing levels. The full table and parameter set are available through the \gaia\ Archive. The event number (GaiaDR4-ULENS-NNNN) is not included in the Archive, but can be generated by sorting the table by \texttt{paczynski0\_g0}.

\begin{table}[!ht]
\centering
\caption[Gaia DR4 microlensing candidates]{First 30 microlensing events in the \gaia\ \drfour\ catalogue.}
\label{tab:dr4-events}

\renewcommand{\arraystretch}{1.25}

\begin{tabular}{@{}r r l l r r r@{}}
\hline\hline
\multicolumn{1}{c}{{GaiaDR4-}} &
\multicolumn{1}{c}{{\gaia~\drfour}} &
\multicolumn{1}{c}{{RA}} &
\multicolumn{1}{c}{{Dec}} &
\multicolumn{1}{c}{$\boldsymbol{l}$} &
\multicolumn{1}{c}{$\boldsymbol{b}$} &
\multicolumn{1}{c}{{Baseline $G$}} \\
\multicolumn{1}{c}{{ULENS-}} &
\multicolumn{1}{c}{{source\_id}} &
\multicolumn{1}{c}{{J2017.5}} &
\multicolumn{1}{c}{{J2017.5}} &
\multicolumn{1}{c}{{[deg]}} &
\multicolumn{1}{c}{{[deg]}} &
\multicolumn{1}{c}{{[mag]}} \\
\hline
{0001} & 6059400613544951552 & 12:17:44.704 & -59:01:45.891 & 298.6004802281 & 3.5586877903 & 13.611 \\
{0002} & 4135677580466393216 & 17:12:17.216 & -16:52:03.782 & 6.0098935960 & 12.9894508995 & 13.677 \\
{0003} & 4049835787206146432 & 18:17:37.809 & -29:05:53.082 & 3.3129668803 & -6.1681775243 & 13.979 \\
{0004} & 2054551245900212096 & 20:19:24.073 & +33:00:24.202 & 71.8569432035 & -1.7813458949 & 14.075 \\
{0005} & 4048193769617177216 & 18:33:30.377 & -29:39:07.900 & 4.3874460817 & -9.5052045861 & 14.079 \\
{0006} & 4084984459435880064 & 18:57:44.801 & -20:46:32.726 & 14.9165247810 & -10.6404682612 & 14.178 \\
{0007} & 4288641363257025664 & 19:22:28.129 & +01:42:23.376 & 38.0109867120 & -6.1137288700 & 14.271 \\
{0008} & 5230425299224777088 & 10:27:34.773 & -71:42:03.450 & 292.0686423217 & -11.9322865232 & 14.286 \\
{0009} & 4043236380953360512 & 17:53:37.253 & -33:07:25.816 & 357.2829764248 & -3.6192661075 & 14.405 \\
{0010} & 4046189531753775872 & 18:24:56.334 & -30:58:16.674 & 2.3615118120 & -8.4309483953 & 14.416 \\
{0011} & 4050302358026285312 & 18:05:10.801 & -29:45:45.761 & 1.4326581229 & -4.0986088794 & 14.516 \\
{0012} & 4265847834395446912 & 18:56:57.397 & +00:00:38.476 & 33.5706382869 & -1.2229932544 & 14.521 \\
{0013} & 4052673351820500480 & 18:16:38.928 & -26:05:26.429 & 5.8810628015 & -4.5698019257 & 14.575 \\
{0014} & 4062805106588219904 & 18:00:25.252 & -27:23:57.356 & 2.9815366776 & -2.0285181977 & 14.676 \\
{0015} & 4101936454863286528 & 18:47:39.125 & -14:58:57.624 & 19.1251607812 & -5.9512919739 & 14.743 \\
{0016} & 5369575367669793536 & 11:43:49.068 & -51:46:43.098 & 292.4151673701 & 9.7070058614 & 14.762 \\
{0017} & 4042926314286962944 & 18:01:00.949 & -32:41:22.476 & 358.4346416736 & -4.7498966635 & 14.810 \\
{0018} & 5860179620698137600 & 12:37:32.551 & -66:06:40.927 & 301.5235644158 & -3.2776232943 & 14.829 \\
{0019} & 4077870928506004096 & 18:34:06.069 & -23:13:15.622 & 10.2718699052 & -6.7751698230 & 14.850 \\
{0020} & 4050815726920032896 & 18:08:34.402 & -28:26:36.755 & 2.9496433004 & -4.1099594883 & 14.926 \\
{0021} & 5864043300204348416 & 13:25:32.277 & -65:11:25.733 & 306.5017104617 & -2.5553512858 & 14.979 \\
{0022} & 5960436492524877440 & 17:27:33.720 & -39:19:51.497 & 349.2288452026 & -2.4443068148 & 15.023 \\
{0023} & 6028496189222706432 & 17:03:08.292 & -31:12:40.122 & 352.9458330497 & 6.3248144323 & 15.032 \\
{0024} & 4042375841302532608 & 17:57:03.784 & -33:56:09.929 & 356.9379425419 & -4.6468319194 & 15.072 \\
{0025} & 4116826488046736384 & 17:37:30.831 & -22:22:26.220 & 4.6216378344 & 5.0088409607 & 15.092 \\
{0026} & 4062606649028999936 & 17:55:41.919 & -28:42:34.873 & 1.3250669503 & -1.7801654016 & 15.104 \\
{0027} & 4103350800428736384 & 18:39:14.684 & -15:26:13.151 & 17.8013836336 & -4.3444827336 & 15.112 \\
{0028} & 5835099485607694848 & 16:13:43.084 & -57:56:42.171 & 327.2297229156 & -4.9600605887 & 15.115 \\
{0029} & 2202849491607327360 & 21:59:52.443 & +59:28:06.155 & 102.6638507711 & 3.5265306457 & 15.139 \\
{0030} & 444308220676891904 & 03:52:28.810 & +54:20:06.298 & 147.3977512794 & 0.2986844940 & 15.165 \\
{\ldots} & \ldots & \ldots & \ldots & \ldots & \ldots & \ldots \\
\hline\hline
\end{tabular}
\tablefoot{Equatorial coordinates are given at epoch J2017.5; $l$ and $b$ are Galactic longitude and latitude, respectively. Baseline $G$ is the magnitude measured in Level~0, which is used here for sorting the events.}

\end{table}

\begin{table}[!ht]
    \caption{Microlensing parameters at Levels~0--3 for the first six catalogue events.}
    \label{tab:results-model-parameters}
    \centering
    \scriptsize
    \fontsize{7.0}{8.0}\selectfont
    \setlength{\tabcolsep}{1.5pt}
    \renewcommand{\arraystretch}{1.35}

    {Level~0: unblended photometric model}\\[2pt]
    \begin{tabular*}{\textwidth}{@{\extracolsep{\fill}} r r c c c c c c c @{} }
        \hline\hline
        GaiaDR4- & \texttt{source\_id} & $G_0$ & $G_{{\rm BP},0}$ & $G_{{\rm RP},0}$ & $u_0$ & $t_{\rm E}$ & $t_{\max}$ & $\chi^2/\mathrm{dof}$ \\
        ULENS- & & [mag] & [mag] & [mag] & [--] & [d] & [d] & [--] \\
        \hline
        0001 & 6059400613544951552 & $13.611\pm0.001$ & $14.884\pm0.014$ & $12.470\pm0.005$ & $0.4515\pm0.0061$ & $47.54\pm0.54$ & $2068.99\pm0.33$ & $0.385$ \\
        0002 & 4135677580466393216 & $13.677\pm0.002$ & $14.381\pm0.015$ & $12.826\pm0.008$ & $0.6799\pm0.0112$ & $114.63\pm1.64$ & $1984.25\pm1.33$ & $1.904$ \\
        0003 & 4049835787206146432 & $13.979\pm0.003$ & $14.990\pm0.027$ & $12.903\pm0.011$ & $1.5359\pm0.0441$ & $64.15\pm7.60$ & $2317.54\pm9.37$ & $6.662$ \\
        0004 & 2054551245900212096 & $14.075\pm0.002$ & $14.512\pm0.012$ & $13.441\pm0.008$ & $1.5678\pm0.0551$ & $31.64\pm2.43$ & $3556.06\pm3.26$ & $0.108$ \\
        0005 & 4048193769617177216 & $14.079\pm0.003$ & $15.006\pm0.027$ & $13.100\pm0.012$ & $1.3528\pm0.0528$ & $49.07\pm5.66$ & $1962.28\pm6.29$ & $0.083$ \\
        0006 & 4084984459435880064 & $14.178\pm0.002$ & $14.974\pm0.017$ & $13.278\pm0.009$ & $0.0625\pm0.0006$ & $52.91\pm0.42$ & $2100.31\pm0.19$ & $0.089$ \\
        .... & .... & .... & .... & .... & .... & .... & .... & .... \\
        \hline
    \end{tabular*}

    \medskip
    {Level~1: blended photometric model}\\[2pt]
    \begin{tabular*}{\textwidth}{@{\extracolsep{\fill}} r r c c c c c c c c c c @{} }
        \hline\hline
        GaiaDR4- & \texttt{source\_id} & $G_0$ & $G_{{\rm BP},0}$ & $G_{{\rm RP},0}$ & $u_0$ & $t_{\rm E}$ & $t_{\max}$ & $f_{{\rm S},G}$ & $f_{{\rm S},{\rm BP}}$ & $f_{{\rm S},{\rm RP}}$ & $\chi^2/\mathrm{dof}$ \\
        ULENS- & & [mag] & [mag] & [mag] & [--] & [d] & [d] & [--] & [--] & [--] & [--] \\
        \hline
        0001 & 6059400613544951552 & $13.612\pm0.002$ & $14.883\pm0.015$ & $12.471\pm0.005$ & $0.2765\pm0.0058$ & $62.18\pm0.79$ & $2069.22\pm0.24$ & $0.550\pm0.008$ & $0.530\pm0.055$ & $0.553\pm0.022$ & $0.330$ \\
        0002 & 4135677580466393216 & $13.687\pm0.002$ & $14.387\pm0.017$ & $12.840\pm0.009$ & $0.0001\pm0.0000$ & $388.08\pm5.60$ & $1985.75\pm1.26$ & $0.090\pm0.002$ & $0.085\pm0.011$ & $0.093\pm0.006$ & $0.924$ \\
        0003 & 4049835787206146432 & $13.979\pm0.003$ & $14.990\pm0.030$ & $12.902\pm0.013$ & $1.5329\pm0.0487$ & $64.41\pm8.48$ & $2317.53\pm10.54$ & $1.000\pm0.081$ & $1.000\pm0.760$ & $0.914\pm0.321$ & $6.852$ \\
        0004 & 2054551245900212096 & $14.075\pm0.002$ & $14.512\pm0.013$ & $13.441\pm0.009$ & $1.5678\pm0.0612$ & $31.64\pm2.71$ & $3556.06\pm3.63$ & $1.000\pm0.091$ & $1.000\pm0.000$ & $1.000\pm0.218$ & $0.109$ \\
        0005 & 4048193769617177216 & $14.079\pm0.003$ & $15.006\pm0.030$ & $13.100\pm0.013$ & $1.3526\pm0.0588$ & $49.07\pm6.29$ & $1962.28\pm7.08$ & $1.000\pm0.098$ & $0.998\pm0.823$ & $0.993\pm0.361$ & $0.086$ \\
        0006 & 4084984459435880064 & $14.178\pm0.003$ & $14.974\pm0.019$ & $13.278\pm0.010$ & $0.0625\pm0.0006$ & $52.91\pm0.47$ & $2100.31\pm0.22$ & $1.000\pm0.009$ & $1.000\pm0.054$ & $1.000\pm0.016$ & $0.090$ \\
        .... & .... & .... & .... & .... & .... & .... & .... & .... & .... & .... & .... \\
        \hline
    \end{tabular*}

    \medskip
    {Level~2: photometric-parallax model}\\[2pt]
    \begin{tabular*}{\textwidth}{@{\extracolsep{\fill}} r r c c c c c c c c c @{} }
        \hline\hline
        GaiaDR4- & \texttt{source\_id} & $G_0$ & $G_{{\rm BP},0}$ & $G_{{\rm RP},0}$ & $u_0$ & $t_{\rm E}$ & $t_{\max}$ & $\pi_{{\rm E},N}$ & $\pi_{{\rm E},E}$ & $\chi^2/\mathrm{dof}$ \\
        ULENS- & & [mag] & [mag] & [mag] & [--] & [d] & [d] & [--] & [--] & [--] \\
        \hline
        0001 & 6059400613544951552 & $13.612\pm0.002$ & $14.885\pm0.017$ & $12.470\pm0.006$ & $-0.3297\pm0.0073$ & $49.50\pm0.61$ & $2078.15\pm0.42$ & $0.384\pm0.051$ & $-0.053\pm0.000$ & $0.075$ \\
        0002 & 4135677580466393216 & $13.682\pm0.003$ & $14.386\pm0.019$ & $12.832\pm0.010$ & $-0.5276\pm0.0161$ & $126.78\pm0.91$ & $1990.74\pm0.94$ & $0.094\pm0.021$ & $-0.215\pm0.012$ & $0.985$ \\
        0003 & 4049835787206146432 & $13.999\pm0.003$ & $15.011\pm0.034$ & $12.925\pm0.014$ & $1.6262\pm0.0422$ & $149.67\pm1.28$ & $2451.42\pm6.30$ & $-0.717\pm0.068$ & $-0.089\pm0.016$ & $0.885$ \\
        0004 & 2054551245900212096 & $14.076\pm0.002$ & $14.512\pm0.015$ & $13.442\pm0.010$ & $1.3265\pm0.0682$ & $35.61\pm2.55$ & $3559.23\pm4.12$ & $-0.105\pm0.000$ & $-0.459\pm0.000$ & $0.101$ \\
        0005 & 4048193769617177216 & $14.078\pm0.004$ & $15.006\pm0.033$ & $13.100\pm0.014$ & $1.1580\pm0.0648$ & $41.84\pm6.68$ & $1960.53\pm7.44$ & $0.281\pm0.000$ & $0.261\pm0.000$ & $0.083$ \\
        0006 & 4084984459435880064 & $14.177\pm0.003$ & $14.973\pm0.020$ & $13.278\pm0.011$ & $-0.5599\pm0.0007$ & $54.51\pm0.55$ & $2094.95\pm0.15$ & $-0.487\pm0.229$ & $0.153\pm0.051$ & $0.074$ \\
        .... & .... & .... & .... & .... & .... & .... & .... & .... & .... & .... \\
        \hline
    \end{tabular*}

    \medskip
    {Level~3: astrometric microlensing model}\\[2pt]
    \begin{tabular*}{\textwidth}{@{\extracolsep{\fill}} r r c c c c c c c @{} }
        \hline\hline
        GaiaDR4- & \texttt{source\_id} & $\Delta\alpha_{\rm S}^{*}$ & $\Delta\delta_{\rm S}$ & $\varpi_{\rm S}$ & $\mu_{\alpha^{*},{\rm S}}$ & $\mu_{\delta,{\rm S}}$ & $\theta_{\rm E}$ & $\chi^2/\mathrm{dof}$ \\
        ULENS- & & [mas] & [mas] & [mas] & [$\mathrm{mas}\,\mathrm{yr}^{-1}$] & [$\mathrm{mas}\,\mathrm{yr}^{-1}$] & [mas] & [--] \\
        \hline
        0001 & 6059400613544951552 & $-0.071\pm0.006$ & $0.052\pm0.006$ & $0.271\pm0.008$ & $-6.190\pm0.004$ & $1.317\pm0.004$ & $1.990\pm0.042$ & $3.402$ \\
        0002 & 4135677580466393216 & $-0.015\pm0.015$ & $-0.001\pm0.008$ & $0.258\pm0.013$ & $7.143\pm0.008$ & $-0.773\pm0.006$ & $0.123\pm0.066$ & $1.175$ \\
        0003 & 4049835787206146432 & $-0.386\pm0.022$ & $-0.087\pm0.011$ & $0.107\pm0.015$ & $-4.576\pm0.010$ & $-6.491\pm0.010$ & $1.951\pm0.088$ & $24.120$ \\
        0004 & 2054551245900212096 & $0.034\pm0.007$ & $0.038\pm0.008$ & $1.567\pm0.010$ & $-10.502\pm0.004$ & $8.759\pm0.005$ & $0.706\pm0.066$ & $13.544$ \\
        0005 & 4048193769617177216 & $-0.005\pm0.016$ & $-0.009\pm0.011$ & $0.128\pm0.017$ & $-5.532\pm0.011$ & $-5.693\pm0.008$ & $0.009\pm0.096$ & $1.813$ \\
        0006 & 4084984459435880064 & $0.016\pm0.013$ & $-0.022\pm0.008$ & $0.126\pm0.014$ & $-2.451\pm0.008$ & $-5.856\pm0.006$ & $0.911\pm0.078$ & $3.402$ \\
        .... & .... & .... & .... & .... & .... & .... & .... & .... \\
        \hline
    \end{tabular*}
\tablefoot{The full table is available through the \gaia\ \drfour\
    Archive in the \texttt{vari\_microlensing} table. The column names in the table follow this convention: \texttt{paczynskiNXXXX}, where $N$ is the level number and $XXXX$ are the parameter names.}

\end{table}

\FloatBarrier
\clearpage
\section{Dark-lens candidates table}
\label{app:dark-lens-candidates}
\FloatBarrier
Table \ref{tab:dark_lens_candidates} shows the candidates for dark lenses found among \gaia\ \drfour\ events with measured mass. Details of the events are available in the \gaia\ \drfour\ documentation \citep{GaiaDR4DocumentationVariability}. The \gaia\ \drfour\ online catalogue also provides example Python Jupyter notebooks for deriving the masses and distances of these events.

\begin{table}[!ht]
    \centering
    \caption[Dark-lens candidates]{Mass-selected dark-lens candidates, ordered by decreasing median lens mass.}
    \label{tab:dark_lens_candidates}
    
    \setlength{\tabcolsep}{0pt}
    \renewcommand{\arraystretch}{1.35}
    \begin{tabular}{c@{\quad}r@{\hspace{5pt}}c c c c@{\hspace{6pt}}c}
        \hline\hline
        \multicolumn{1}{c}{{GaiaDR4-ULENS-}} 
 & source\_id & $M_\mathrm{L}$ [$M_\odot$] & $D_\mathrm{L}$ [kpc] & $D_\mathrm{S}$ [kpc] & $\theta_\mathrm{E}$ [mas] & $\pi_\mathrm{E}$ \\
        \hline
        0148 & 4117363771228134400 & $10.26_{-4.32}^{+4.40}$ & $25.69_{-12.15}^{+49.82}$ & $27.01_{-12.98}^{+54.78}$ & $0.51\pm0.22$ & $0.0062\pm0.0000$ \\
        0371 & 4048864055145726976 & $6.45_{-2.16}^{+2.16}$ & $10.78_{-4.82}^{+19.23}$ & $14.99_{-7.46}^{+33.65}$ & $1.57\pm0.53$ & $0.0300\pm0.0000$ \\
        0826 & 4511290951726598656 & $5.81_{-2.71}^{+11.18}$ & $1.33_{-0.47}^{+0.93}$ & $3.48_{-0.98}^{+2.25}$ & $4.71\pm0.36$ & $0.0993_{-0.0653}^{+0.0862}$ \\
        0760 & 4061907492762646912 & $4.94_{-2.76}^{+3.08}$ & $4.95_{-1.84}^{+5.89}$ & $5.29_{-2.04}^{+6.65}$ & $0.73\pm0.51$ & $0.0193\pm0.0000$ \\
        0559 & 5864390372320262144 & $4.36_{-1.33}^{+2.62}$ & $2.58_{-1.15}^{+4.36}$ & --- & $5.20\pm0.69$ & $0.1460_{-0.0536}^{+0.0575}$ \\
        0664 & 5866151549352731648 & $4.04_{-1.84}^{+1.89}$ & $6.22_{-2.09}^{+5.83}$ & $7.08_{-2.55}^{+7.88}$ & $0.84\pm0.40$ & $0.0256\pm0.0000$ \\
        1052 & 5961538886031060480 & $4.03_{-2.41}^{+2.81}$ & $7.98_{-4.16}^{+19.30}$ & $8.28_{-4.37}^{+19.45}$ & $0.51\pm0.44$ & $0.0177\pm0.0000$ \\
        0866 & 4258874624245218304 & $3.44_{-0.99}^{+2.11}$ & $1.25_{-0.32}^{+0.62}$ & $4.94_{-1.90}^{+6.26}$ & $4.15\pm0.40$ & $0.1483_{-0.0557}^{+0.0569}$ \\
        0263 & 1863548552693642496 & $3.43_{-0.74}^{+0.74}$ & $3.29_{-0.38}^{+0.50}$ & $3.58_{-0.45}^{+0.60}$ & $0.82\pm0.18$ & $0.0295\pm0.0000$ \\
        0961 & 6727552728557265536 & $3.43_{-1.58}^{+1.61}$ & $9.15_{-4.63}^{+20.53}$ & $10.35_{-5.44}^{+23.98}$ & $0.88\pm0.43$ & $0.0319\pm0.0000$ \\
        0851 & 4274948109837878528 & $3.23_{-1.82}^{+2.08}$ & $3.64_{-1.24}^{+3.48}$ & $4.56_{-1.73}^{+5.37}$ & $1.15\pm0.83$ & $0.0469\pm0.0000$ \\
        \hline
        0323 & 4055680099471023616 & $2.75_{-1.02}^{+3.23}$ & $9.71_{-4.35}^{+16.85}$ & $27.88_{-15.07}^{+68.46}$ & $1.58\pm0.22$ & $0.0705_{-0.0379}^{+0.0385}$ \\
        0352 & 4102914637914720128 & $2.73_{-0.87}^{+0.86}$ & $4.08_{-0.95}^{+1.79}$ & $5.01_{-1.34}^{+2.95}$ & $1.02\pm0.32$ & $0.0457\pm0.0000$ \\
        0759 & 4090441747947769856 & $2.72_{-0.24}^{+0.24}$ & $0.405_{-0.031}^{+0.036}$ & $1.21_{-0.18}^{+0.25}$ & $6.04\pm0.53$ & $0.2728\pm0.0000$ \\
        0356 & 5958235373313851904 & $2.57_{-0.60}^{+0.59}$ & $4.50_{-1.07}^{+2.05}$ & $5.46_{-1.48}^{+3.36}$ & $0.91\pm0.21$ & $0.0434\pm0.0000$ \\
        0193 & 5963748840026276224 & $2.52_{-1.00}^{+3.43}$ & $16.46_{-8.14}^{+34.56}$ & $48.34_{-27.26}^{+134.50}$ & $1.29\pm0.22$ & $0.0628_{-0.0360}^{+0.0372}$ \\
        0098 & 4041207399653837312 & $2.37_{-0.30}^{+0.30}$ & $3.44_{-0.44}^{+0.58}$ & $6.13_{-1.16}^{+1.93}$ & $1.57\pm0.20$ & $0.0815\pm0.0000$ \\
        0418 & 1827309783335831296 & $2.11_{-0.65}^{+0.65}$ & $3.46_{-0.60}^{+0.91}$ & $3.89_{-0.73}^{+1.18}$ & $0.75\pm0.23$ & $0.0435\pm0.0000$ \\
        0981 & 4060352787652332544 & $1.94_{-1.05}^{+2.69}$ & $4.64_{-2.13}^{+8.00}$ & $8.74_{-4.41}^{+19.37}$ & $1.51\pm0.67$ & $0.0926_{-0.0528}^{+0.0733}$ \\
        0555 & 4056592213195572736 & $1.90_{-0.54}^{+1.08}$ & $1.73_{-0.55}^{+1.33}$ & $22.00_{-12.36}^{+56.42}$ & $3.19\pm0.34$ & $0.2057_{-0.0732}^{+0.0755}$ \\
        0648 & 5968055622725412736 & $1.77_{-0.78}^{+0.80}$ & $7.32_{-3.15}^{+12.08}$ & $10.75_{-5.21}^{+23.26}$ & $0.99\pm0.46$ & $0.0697\pm0.0000$ \\
        0858 & 5877397384329104896 & $1.75_{-0.82}^{+1.44}$ & $5.81_{-2.29}^{+7.76}$ & $8.32_{-3.75}^{+14.76}$ & $0.97\pm0.42$ & $0.0685_{-0.0264}^{+0.0275}$ \\
        0195 & 5960669348421847040 & $1.71_{-0.70}^{+1.10}$ & $2.85_{-1.02}^{+1.47}$ & $13.11_{-5.15}^{+18.07}$ & $1.99\pm0.31$ & $0.1409_{-0.0561}^{+0.0934}$ \\
        0521 & 5254312773454650880 & $1.56_{-0.51}^{+1.19}$ & $1.17_{-0.34}^{+0.73}$ & $8.79_{-2.80}^{+7.48}$ & $3.09\pm0.27$ & $0.2425_{-0.1049}^{+0.1108}$ \\
        0369 & 4089281071809783424 & $1.50_{-0.35}^{+0.34}$ & $1.81_{-0.38}^{+0.66}$ & $22.35_{-11.81}^{+54.65}$ & $2.63\pm0.61$ & $0.2144\pm0.0000$ \\
        0804 & 449125318559730176 & $1.50_{-0.74}^{+1.51}$ & $4.24_{-1.56}^{+4.47}$ & $7.81_{-3.39}^{+13.08}$ & $1.23\pm0.57$ & $0.1016_{-0.0460}^{+0.0468}$ \\
        0546 & 5980637059406474624 & $1.46_{-0.90}^{+1.09}$ & $3.64_{-0.87}^{+1.67}$ & $4.08_{-1.04}^{+2.11}$ & $0.48\pm0.46$ & $0.0478\pm0.0000$ \\
        0665 & 6733269879761239168 & $1.40_{-0.37}^{+0.37}$ & $1.40_{-0.27}^{+0.42}$ & $4.29_{-1.35}^{+3.41}$ & $2.35\pm0.62$ & $0.2056\pm0.0000$ \\
        \hline
        0087 & 5884161584218009472 & $0.069_{-0.043}^{+0.077}$ & $3.92_{-0.98}^{+1.18}$ & $5.67_{-0.83}^{+1.18}$ & $0.19\pm0.17$ & $0.3919_{-0.1649}^{+0.1742}$ \\
        0021 & 5864043300204348416 & $0.066_{-0.020}^{+0.023}$ & $5.42_{-0.91}^{+1.26}$ & $12.45_{-1.81}^{+2.61}$ & $0.24\pm0.07$ & $0.4423_{-0.0651}^{+0.0652}$ \\
        0002 & 4135677580466393216 & $0.065_{-0.032}^{+0.034}$ & $3.48_{-0.23}^{+0.25}$ & $3.88_{-0.19}^{+0.21}$ & $0.12\pm0.07$ & $0.2351_{-0.0136}^{+0.0138}$ \\
        0437 & 4068194672050353664 & $0.056_{-0.031}^{+0.041}$ & $1.08_{-0.43}^{+1.14}$ & $10.08_{-4.48}^{+17.51}$ & $0.61\pm0.39$ & $1.3854_{-0.3640}^{+0.4034}$ \\
        0038 & 4257792468608166656 & $0.053_{-0.025}^{+0.031}$ & $2.39_{-0.53}^{+0.75}$ & $4.58_{-0.46}^{+0.57}$ & $0.29\pm0.15$ & $0.6970_{-0.1494}^{+0.1487}$ \\
        0607 & 4110560298167203584 & $0.042_{-0.024}^{+0.030}$ & $0.582_{-0.26}^{+0.94}$ & --- & $0.80\pm0.56$ & $2.4947_{-0.5401}^{+0.5391}$ \\
        0039 & 4320932576682811136 & $0.023_{-0.014}^{+0.016}$ & $4.71_{-1.55}^{+3.27}$ & $14.94_{-3.60}^{+6.97}$ & $0.15\pm0.12$ & $0.8767_{-0.0931}^{+0.0973}$ \\
        0252 & 4068833935060010240 & $0.015_{-0.007}^{+0.009}$ & $0.176_{-0.063}^{+0.14}$ & $3.35_{-0.52}^{+0.75}$ & $0.83\pm0.35$ & $6.8171_{-1.8689}^{+1.9473}$ \\
        \hline
    \end{tabular}
\tablefoot{The sample contains black-hole candidates ($M_\mathrm{L}\geq3\,M_\odot$), neutron-star candidates ($1.4\leq M_\mathrm{L}<3\,M_\odot$), and brown-dwarf candidates ($M_\mathrm{L}<0.075\,M_\odot$).  A dash in the source distance column indicates that no positive source-parallax samples were obtained and hence no physical source-distance estimate could be reported.}

\end{table}

\FloatBarrier
\clearpage
\section{Maps of the lenses and sources in \gaia\ \drfour\ events}
\label{app:galactic-maps}
\begin{figure}[!ht]
    \centering 
    \includegraphics[width=\columnwidth]{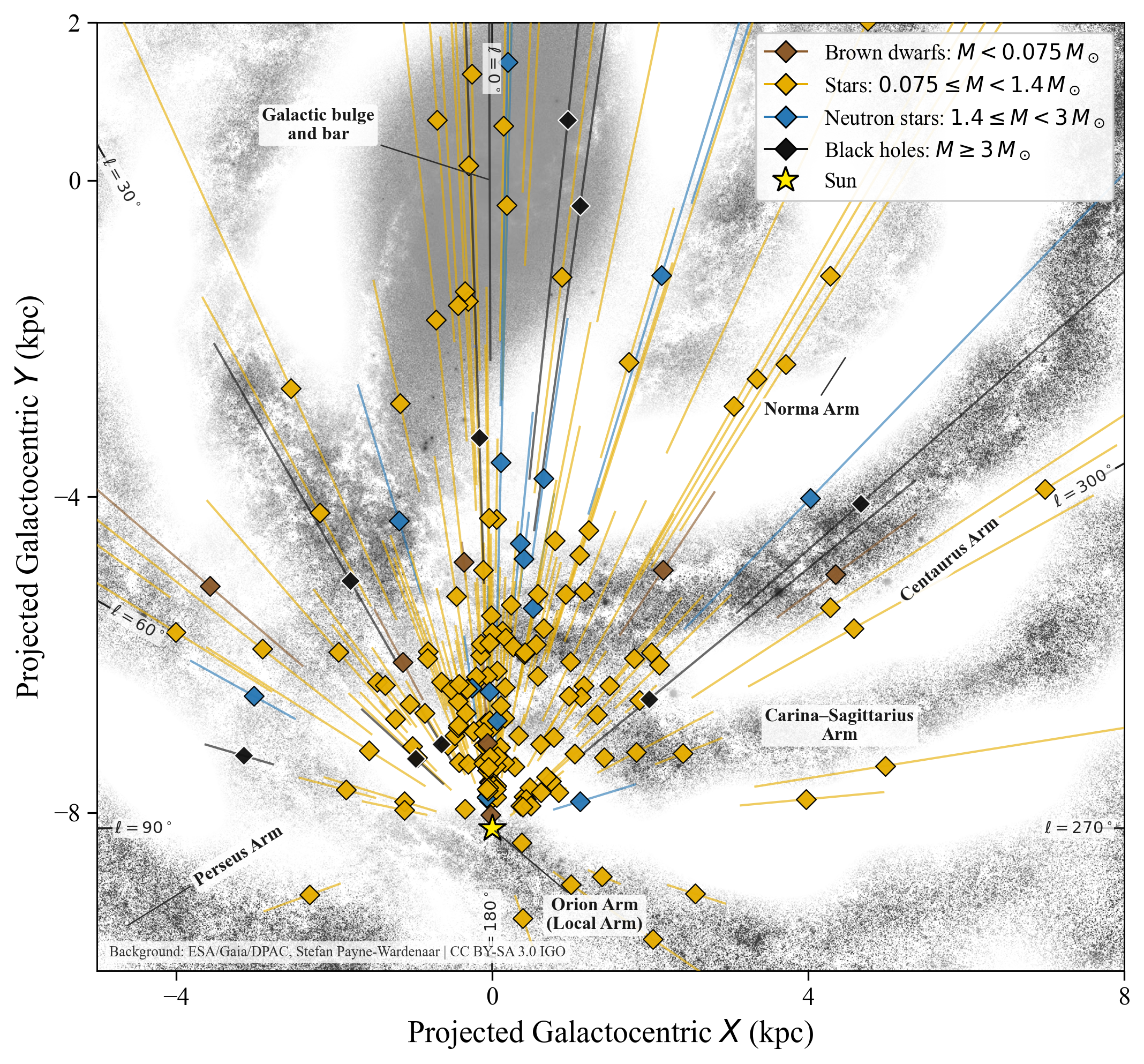}
    \caption[Projected Galactic lens and source positions]{Projected
    Galactocentric positions of lenses for the 192 events with mass and distance
    estimates. Colours identify the inferred lens-mass class, and the major
    Galactic structures are labelled. The Milky Way background image is credited to \href{https://www.esa.int/media/the-best-milky-way-map-by-gaia}{{ESA/Gaia/DPAC, Stefan Payne-Wardenaar --- CC BY-SA 3.0 IGO}}}
    \label{fig:galactic-lens-source-positions}
\end{figure}

\begin{figure}[!ht]
    \centering
    \includegraphics[width=0.70\columnwidth]{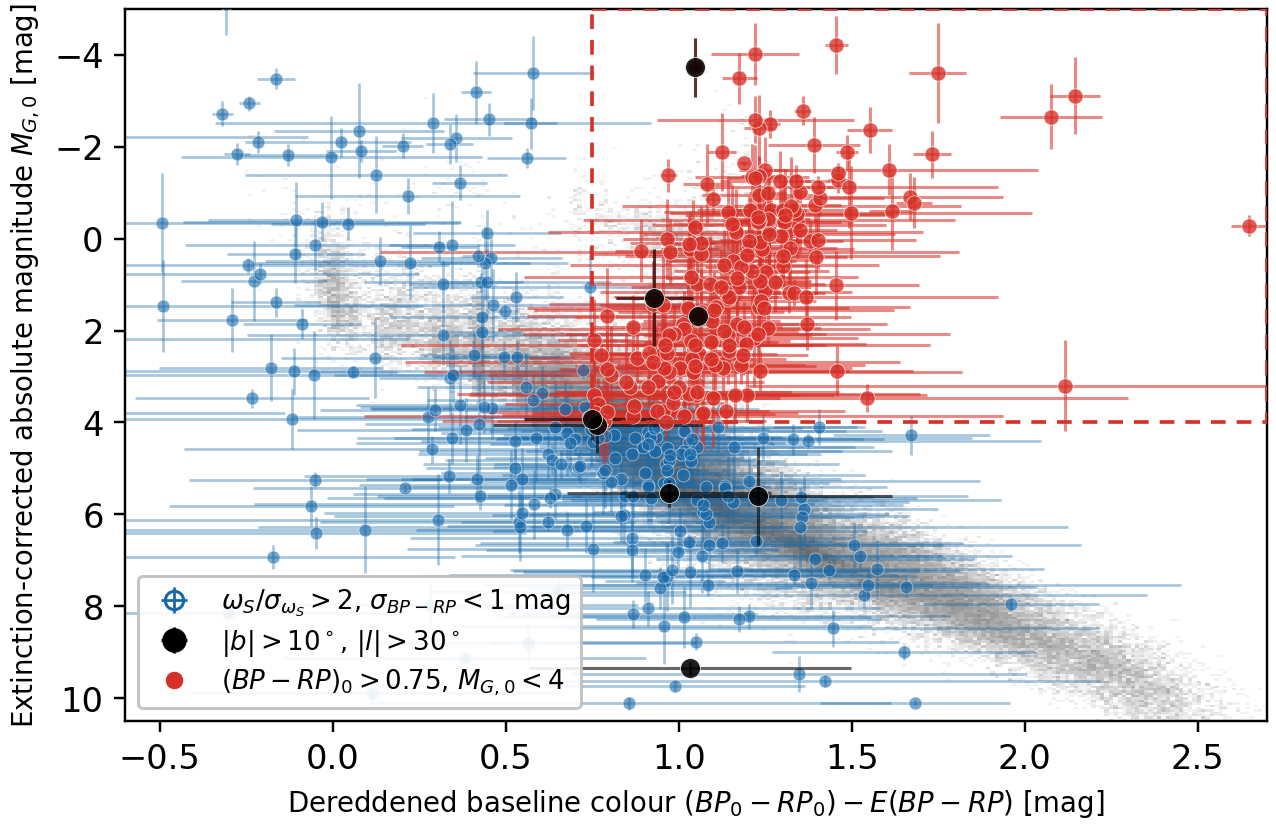}
    \caption[Extinction-corrected source CMD]{Extinction-corrected absolute
    colour--magnitude diagram for the 446 sources. The crude red-giant
    selection, shown in red, contains 199 sources; black markers denote
    sources far from the Galactic bulge.}
    \label{fig:microlensing-absolute-cmd-dereddened}
\end{figure}

\begin{figure}[!ht]
    \centering
    \includegraphics[width=0.90\columnwidth]{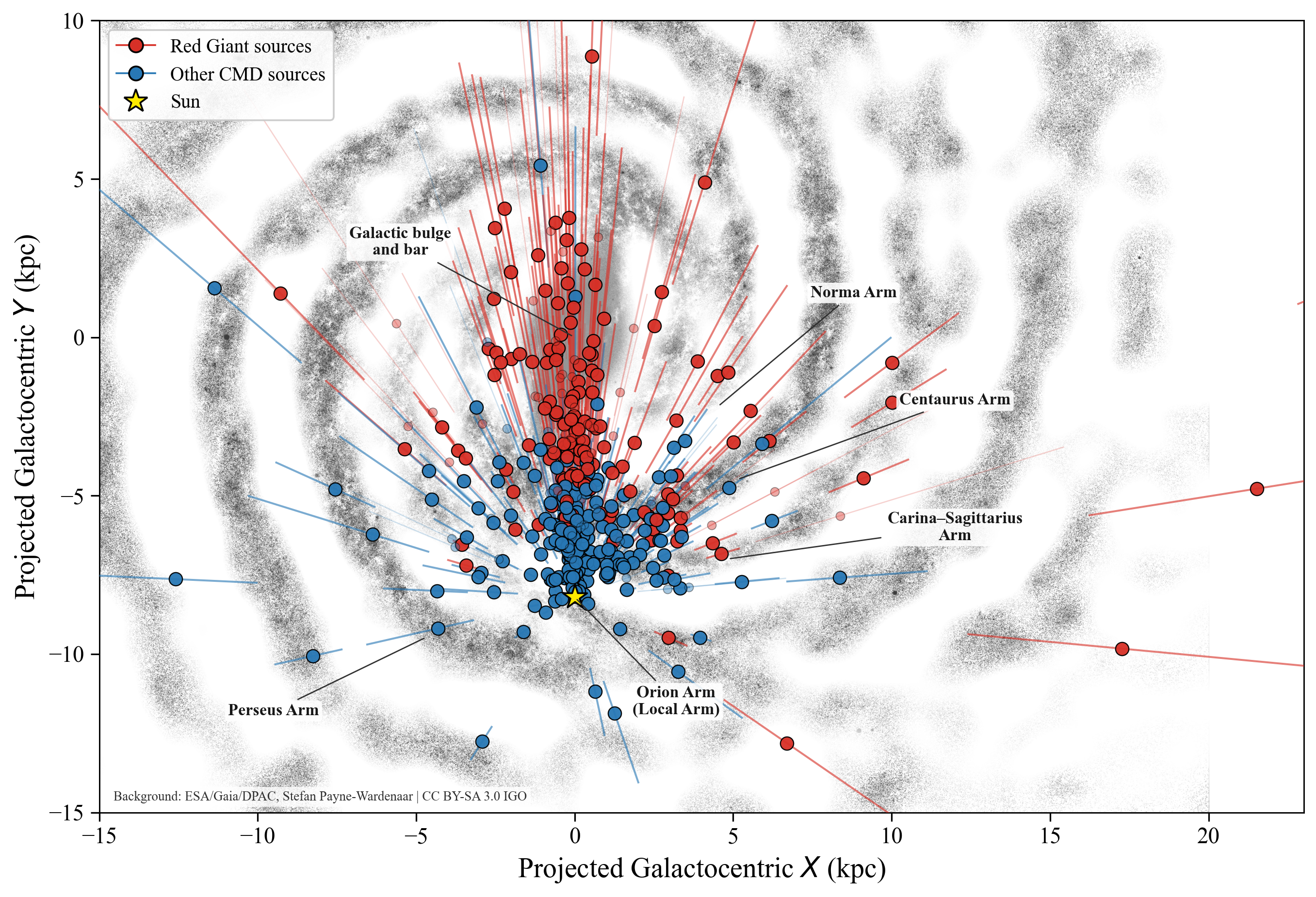}
    \caption[Projected Galactic source positions]{Projected Galactocentric
    positions of 446 sources inferred from the astrometric microlensing source
    parallax and \gaia\ DR4 extinction. The 199 sources selected as red giants
    are shown in red; the rest of the sources are shown in blue. The Milky Way background image is credited to \href{https://www.esa.int/media/the-best-milky-way-map-by-gaia}{{ESA/Gaia/DPAC, Stefan Payne-Wardenaar --- CC BY-SA 3.0 IGO}}}
    \label{fig:galactic-source-positions}
\end{figure}

\FloatBarrier
Figure \ref{fig:galactic-lens-source-positions} shows the Galactocentric positions of lenses with mass and distance estimates. 
Figures \ref{fig:microlensing-absolute-cmd-dereddened}
and
\ref{fig:galactic-source-positions} show microlensing sources divided into the red population and the remaining sources based on their CMD positions. 

\FloatBarrier
\clearpage
\section{Accessing the \gaia\ \drfour\ microlensing table}
\label{app:archive-access}
\FloatBarrier
The Gaia DR4 microlensing catalogue can be accessed through the
ADQL interface of the ESA Gaia Archive. We joined the
\texttt{gaiadr4.vari\_microlensing} and
\texttt{gaiadr4.all\_source} tables using the
\texttt{source\_id} column. The events were ordered by increasing
baseline $G$-band magnitude from the Level~0 Paczy\'nski model. The
event number is the one-based row number in the resulting table. The
following ADQL query was used:

\begin{verbatim}
SELECT
    vm.source_id,
    src.ra,
    src.dec,
    src.l,
    src.b,
    vm.paczynski0_g0
FROM gaiadr4.vari_microlensing AS vm
INNER JOIN gaiadr4.all_source AS src
    ON vm.source_id = src.source_id
ORDER BY
    vm.paczynski0_g0 ASC,
    vm.source_id ASC
\end{verbatim}

After downloading the result, a column named
\texttt{event\_number} was added and filled with consecutive integers
starting from 1. The \texttt{source\_id} secondary ordering criterion
ensures reproducible numbering if two events have the same baseline
magnitude. The time-series products (photometry, astrometry, BP/RP spectra, RVS spectra) are available for download via DataLink.

\FloatBarrier
\section{Acknowledgements}
\label{app:acknowledgements}
\begin{acknowledgements}
This work has made use of data from the European Space Agency (ESA) mission \gaia\ (\url{https://www.cosmos.esa.int/gaia}), processed by the \gaia\ Data Processing and Analysis Consortium (DPAC, \url{https://www.cosmos.esa.int/web/gaia/dpac/consortium}). 
Funding for the DPAC has been provided by national institutions, some of which participate in the \gaia\ Multilateral Agreement.

{\L}.W. and M.W. acknowledge support from the Polish National Science Centre DAINA grant No 2024/52/L/ST9/00210.
{\L}.W. acknowledges support from the EU's Horizon Europe Research and Innovation programme ACME No 101131928 and MNiSW grant DIR/WK/2018/12.
This research was funded in part by the National Science Centre, Poland, grant SONATA 2023/51/D/ST9/00187.

We thank Profs. Vasily Belokurov, Nadejda Blagorodnova, Francesca De Angeli, Joachim Wambsganss, Ulrich Bastian, Peter Jonker, and Nicholas Rattenbury, and the Gaia Science Alerts and Gaia teams at the Institute of Astronomy, University of Cambridge, UK; the Astronomical Observatory, University of Warsaw, Poland; SRON (Netherlands Institute for Space Research), Utrecht, the Netherlands; the Department of Physics and Astronomy of Heidelberg University, Germany; and the University of Geneva, Switzerland, for their continuous support for this project throughout the \gaia\ mission and beyond.
We would also like to thank the OGLE team for making some of their data available to the public.

Based on observations obtained with the Samuel Oschin Telescope 48-inch and the 60-inch Telescope at the Palomar Observatory as part of the Zwicky Transient Facility project.
We thank the OGLE team for making their Early Warning System (EWS) data publicly available.
This study uses data obtained by the MOA collaboration with the 1.8-m MOA-II telescope at the University of Canterbury Mount John Observatory, Lake Tekapo, New Zealand. The MOA collaboration is supported by JSPS KAKENHI grants and the Royal Society of New Zealand Marsden Fund.
This research has made use of the KMTNet system operated by the Korea Astronomy and Space Science Institute (KASI) at three host sites of CTIO in Chile, SAAO in South Africa, and SSO in Australia.
Data transfer from the host site to KASI was supported by the Korea Research Environment Open NETwork (KREONET).

This work made use of software from Postgres-XL (\url{https://www.postgres-xl.org}), Java (\url{https://www.oracle.com/java/}) and TOPCAT/STILTS \citep{2020arXiv201210560T,2019ASPC..523...43T,2017arXiv170702160T,2005ASPC..347...29T}. We acknowledge the use of the BHTOM (\url{bhtom.space}) system \citep{Wyrzykowski2024BHTOM}, funded by the European Union's Horizon Europe Research and Innovation programme ACME under grant agreement No 101131928.

\end{acknowledgements}
\FloatBarrier
\end{appendix}


\begin{thebibliography}{107}
\expandafter\ifx\csname natexlab\endcsname\relax\def\natexlab#1{#1}\fi

\bibitem[{{Abac} {et~al.}(2024)}]{2024ApJ...970L..34A}
{Abac}, A.~G. {et~al.} 2024, ApJL, 970, L34

\bibitem[{{Abbott} {et~al.}(2023)}]{2023PhRvX..13a1048A}
{Abbott}, R. {et~al.} 2023, Phys. Rev. X, 13, 011048

\bibitem[{{Abe} {et~al.}(1997){Abe}, {Allen}, {Banks}, {Bond}, {Carter},
  {Dodd}, {Fujimoto}, {Yayashida}, {Hearnshaw}, {Honda}, {Jugaku}, {Kabe},
  {Kobayashi}, {Kilmartin}, {Kitamura}, {Love}, {Matsubara}, {Mityamoto},
  {Muraki}, {Nakamura}, {Pennycook}, {Pipe}, {Reid}, {Sato}, {Sato}, {Saito},
  {Sekiguchi}, {Sullivan}, {Watase}, {Yock}, {Yanagisawa}, \&
  {Yoshizawa}}]{MOA}
{Abe}, F., {Allen}, W., {Banks}, T., {et~al.} 1997, in Variables Stars and the
  Astrophysical Returns of the Microlensing Surveys, ed. R.~{Ferlet}, J.-P.
  {Maillard}, \& B.~{Raban}, 75

\bibitem[{{Abrams} {et~al.}(2025){Abrams}, {Lu}, {Lam}, {Medford}, {Hosek}, \&
  {Rose}}]{2025ApJ...980..103A}
{Abrams}, N.~S., {Lu}, J.~R., {Lam}, C.~Y., {et~al.} 2025, \apj, 980, 103

\bibitem[{{Alcock} {et~al.}(2000){Alcock}, {Allsman}, {Alves}, {Axelrod},
  {Becker}, {Bennett}, {Cook}, {Dalal}, {Drake}, {Freeman}, {Geha}, {Griest},
  {Lehner}, {Marshall}, {Minniti}, {Nelson}, {Peterson}, {Popowski}, {Pratt},
  {Quinn}, {Stubbs}, {Sutherland}, {Tomaney}, {Vandehei}, \&
  {Welch}}]{Alcock2000}
{Alcock}, C., {Allsman}, R.~A., {Alves}, D.~R., {et~al.} 2000, \apj, 542, 281

\bibitem[{An {et~al.}(2002)}]{An2002}
An, J.~H. {et~al.} 2002, \apj, 572, 521

\bibitem[{{Aubourg} {et~al.}(1993){Aubourg}, {Bareyre}, {Brehin}, {Gros},
  {Lachieze-Rey}, {Laurent}, {Lesquoy}, {Magneville}, {Milsztajn}, {Moscoso},
  {Queinnec}, {Rich}, {Spiro}, {Vigroux}, {Zylberajch}, {Ansari}, {Cavalier},
  {Moniez}, {Beaulieu}, {Ferlet}, {Grison}, {Vidal-Madjar}, {Guibert},
  {Moreau}, {Tajahmady}, {Maurice}, {Prevot}, \& {Gry}}]{1993Msngr..72...20A}
{Aubourg}, E., {Bareyre}, P., {Brehin}, S., {et~al.} 1993, Messenger, 72, 20

\bibitem[{{Audard} {et~al.}(2026){Audard}, {Eyer},
  {et~al.}}]{GaiaDR4DocumentationVariability}
{Audard}, M., {Eyer}, L., {et~al.} 2026, {Gaia DR4 documentation Chapter 15:
  Variability}, Gaia DR4 documentation, European Space Agency; Gaia Data
  Processing and Analysis Consortium. Online at
  \url{https://gea.esac.esa.int/archive/documentation/GDR4/index.html}, id. 15

\bibitem[{{Barr} {et~al.}(2024)}]{2024Sci...383..275B}
{Barr}, E.~D. {et~al.} 2024, Science, 383, 275

\bibitem[{{Baym} {et~al.}(2018){Baym}, {Hatsuda}, {Kojo}, {Powell}, {Song}, \&
  {Takatsuka}}]{2018RPPh...81e6902B}
{Baym}, G., {Hatsuda}, T., {Kojo}, T., {et~al.} 2018, Rep. Prog. Phys., 81,
  056902

\bibitem[{{Bellm} {et~al.}(2019){Bellm}, {Kulkarni}, {Graham}, {Dekany},
  {Smith}, {Riddle}, {Masci}, {Helou}, {Prince}, {Adams}, {Barbarino},
  {Barlow}, {Bauer}, {Beck}, {Belicki}, {Biswas}, {Blagorodnova}, {Bodewits},
  {Bolin}, {Brinnel}, {Brooke}, {Bue}, {Bulla}, {Burruss}, {Cenko}, {Chang},
  {Connolly}, {Coughlin}, {Cromer}, {Cunningham}, {De}, {Delacroix}, {Desai},
  {Duev}, {Eadie}, {Farnham}, {Feeney}, {Feindt}, {Flynn}, {Franckowiak},
  {Frederick}, {Fremling}, {Gal-Yam}, {Gezari}, {Giomi}, {Goldstein},
  {Golkhou}, {Goobar}, {Groom}, {Hacopians}, {Hale}, {Henning}, {Ho}, {Hover},
  {Howell}, {Hung}, {Huppenkothen}, {Imel}, {Ip}, {Ivezi{\'c}}, {Jackson},
  {Jones}, {Juric}, {Kasliwal}, {Kaspi}, {Kaye}, {Kelley}, {Kowalski},
  {Kramer}, {Kupfer}, {Landry}, {Laher}, {Lee}, {Lin}, {Lin}, {Lunnan},
  {Giomi}, {Mahabal}, {Mao}, {Miller}, {Monkewitz}, {Murphy}, {Ngeow},
  {Nordin}, {Nugent}, {Ofek}, {Patterson}, {Penprase}, {Porter}, {Rauch},
  {Rebbapragada}, {Reiley}, {Rigault}, {Rodriguez}, {van Roestel}, {Rusholme},
  {van Santen}, {Schulze}, {Shupe}, {Singer}, {Soumagnac}, {Stein}, {Surace},
  {Sollerman}, {Szkody}, {Taddia}, {Terek}, {Van Sistine}, {van Velzen},
  {Vestrand}, {Walters}, {Ward}, {Ye}, {Yu}, {Yan}, \& {Zolkower}}]{ZTF}
{Bellm}, E.~C., {Kulkarni}, S.~R., {Graham}, M.~J., {et~al.} 2019, \pasp, 131,
  018002

\bibitem[{{Belokurov} \& {Evans}(2002)}]{2002Belokurov}
{Belokurov}, V.~A. \& {Evans}, N.~W. 2002, \mnras, 331, 649

\bibitem[{{Bennett} {et~al.}(1993){Bennett}, {Akerlof}, {Alcock}, {Allsman},
  {Axelrod}, {Cook}, {Freeman}, {Griest}, {Marshall}, {Park}, {Perlmutter},
  {Peterson}, {Quinn}, {Rodgers}, {Stubbs}, \&
  {Sutherland}}]{1993NYASA.688..612B}
{Bennett}, D.~P., {Akerlof}, C., {Alcock}, C., {et~al.} 1993, in Texas/PASCOS
  '92: Relativistic Astrophysics and Particle Cosmology, ed. C.~W. {Akerlof} \&
  M.~A. {Srednicki}, Vol. 688, 612

\bibitem[{{Bergeron} {et~al.}(2019){Bergeron}, {Dufour}, {Fontaine}, {Coutu},
  {Blouin}, {Genest-Beaulieu}, {B{\'e}dard}, \&
  {Rolland}}]{2019ApJ...876...67B}
{Bergeron}, P., {Dufour}, P., {Fontaine}, G., {et~al.} 2019, \apj, 876, 67

\bibitem[{{Bond} {et~al.}(2001){Bond}, {Abe}, {Dodd}, {Hearnshaw}, {Honda},
  {Jugaku}, {Kilmartin}, {Marles}, {Masuda}, {Matsubara}, {Muraki}, {Nakamura},
  {Nankivell}, {Noda}, {Noguchi}, {Ohnishi}, {Rattenbury}, {Reid}, {Saito},
  {Sato}, {Sekiguchi}, {Skuljan}, {Sullivan}, {Sumi}, {Takeuti}, {Watase},
  {Wilkinson}, {Yamada}, {Yanagisawa}, \& {Yock}}]{2001Bond}
{Bond}, I.~A., {Abe}, F., {Dodd}, R.~J., {et~al.} 2001, \mnras, 327, 868

\bibitem[{Cassan {et~al.}(2022)}]{Cassan2022}
Cassan, A. {et~al.} 2022, Nat. Astron., 6, 121

\bibitem[{{Chornay} {et~al.}(2026)}]{DR4-DPACP-258}
{Chornay}, N. {et~al.} 2026, \aap, submitted (Gaia DR4 SI)

\bibitem[{{De Angeli} {et~al.}(2026{\natexlab{a}})}]{DR4-DPACP-282}
{De Angeli}, F. {et~al.} 2026{\natexlab{a}}, \aap, in prep. (Gaia DR4 SI)

\bibitem[{{De Angeli} {et~al.}(2026{\natexlab{b}})}]{DR4-DPACP-285}
{De Angeli}, F. {et~al.} 2026{\natexlab{b}}, \aap, in prep. (Gaia DR4 SI)

\bibitem[{{Disberg} \& {Mandel}(2025)}]{DisbergMandel2025}
{Disberg}, P. \& {Mandel}, I. 2025, ApJL, 989, L8

\bibitem[{{Dominik} \& {Sahu}(2000)}]{Dominik2000}
{Dominik}, M. \& {Sahu}, K.~C. 2000, \apj, 534, 213

\bibitem[{Dong {et~al.}(2019)}]{Dong2019}
Dong, S. {et~al.} 2019, \apj, 871, 70

\bibitem[{{El-Badry} \& {Rix}(2018)}]{2018MNRAS.480.4884E}
{El-Badry}, K. \& {Rix}, H.-W. 2018, \mnras, 480, 4884

\bibitem[{{El-Badry} {et~al.}(2022)}]{2022MNRAS.518.1057E}
{El-Badry}, K. {et~al.} 2022, \mnras, 518, 1057

\bibitem[{{El-Badry} {et~al.}(2023)}]{2023MNRAS.521.4323E}
{El-Badry}, K. {et~al.} 2023, \mnras, 521, 4323

\bibitem[{{Evans} {et~al.}(2026)}]{DR4-DPACP-281}
{Evans}, D.~W. {et~al.} 2026, \aap, in prep. (Gaia DR4 SI)

\bibitem[{{Eyer} {et~al.}(2026)}]{DR4-DPACP-255}
{Eyer}, L. {et~al.} 2026, \aap, in prep. (Gaia DR4 SI)

\bibitem[{{Gaia Collaboration} {et~al.}(2026){Gaia Collaboration}, {Brown},
  {et~al.}}]{DR4-DPACP-297}
{Gaia Collaboration}, {Brown}, A.~G.~A., {et~al.} 2026, \aap, submitted (Gaia
  DR4 SI)

\bibitem[{{Gaia Collaboration} {et~al.}(2024){Gaia Collaboration}, {Panuzzo},
  {Mazeh}, {Arenou}, {Holl}, {Caffau}, {Jorissen}, {Babusiaux}, {Gavras},
  {Sahlmann}, {Bastian}, {Wyrzykowski}, {Eyer}, {Leclerc}, \& {et
  al.}}]{2024A&A...686L...2G}
{Gaia Collaboration}, {Panuzzo}, P., {Mazeh}, T., {et~al.} 2024, \aap, 686, L2

\bibitem[{{Gaia Collaboration} {et~al.}(2016){Gaia Collaboration}, {Prusti},
  {de Bruijne}, {Brown}, {Vallenari}, {Babusiaux}, {Bailer-Jones}, {Bastian},
  {Biermann}, {Evans}, {Eyer}, {Jansen}, {Jordi}, {Klioner}, {Lammers},
  {Lindegren}, {Luri}, {Mignard}, {Milligan}, {Panem}, {Poinsignon},
  {Pourbaix}, {Randich}, {Sarri}, {Sartoretti}, {Siddiqui}, {Soubiran},
  {Valette}, {van Leeuwen}, {Walton}, {Aerts}, {Arenou}, {Cropper}, {Drimmel},
  {H{\o}g}, {Katz}, {Lattanzi}, {O'Mullane}, {Grebel}, {Holland}, {Huc},
  {Passot}, {Bramante}, {Cacciari}, {Casta{\~n}eda}, {Chaoul}, {Cheek}, {De
  Angeli}, {Fabricius}, {Guerra}, {Hern{\'a}ndez}, {Jean-Antoine-Piccolo},
  {Masana}, {Messineo}, {Mowlavi}, {Nienartowicz}, {Ord{\'o}{\~n}ez-Blanco},
  {Panuzzo}, {Portell}, {Richards}, {Riello}, {Seabroke}, {Tanga},
  {Th{\'e}venin}, {Torra}, {Els}, {Gracia-Abril}, {Comoretto},
  {Garcia-Reinaldos}, {Lock}, {Mercier}, {Altmann}, {Andrae}, {Astraatmadja},
  {Bellas-Velidis}, {Benson}, {Berthier}, {Blomme}, {Busso}, {Carry},
  {Cellino}, {Clementini}, {Cowell}, {Creevey}, {Cuypers}, {Davidson}, {De
  Ridder}, {de Torres}, {Delchambre}, {Dell'Oro}, {Ducourant}, {Fr{\'e}mat},
  {Garc{\'\i}a-Torres}, {Gosset}, {Halbwachs}, {Hambly}, {Harrison}, {Hauser},
  {Hestroffer}, {Hodgkin}, {Huckle}, {Hutton}, {Jasniewicz}, {Jordan},
  {Kontizas}, {Korn}, {Lanzafame}, {Manteiga}, {Moitinho}, {Muinonen},
  {Osinde}, {Pancino}, {Pauwels}, {Petit}, {Recio-Blanco}, {Robin}, {Sarro},
  {Siopis}, {Smith}, {Smith}, {Sozzetti}, {Thuillot}, {van Reeven}, {Viala},
  {Abbas}, {Abreu Aramburu}, {Accart}, {Aguado}, {Allan}, {Allasia},
  {Altavilla}, {{\'A}lvarez}, {Alves}, {Anderson}, {Andrei}, {Anglada Varela},
  {Antiche}, {Antoja}, {Ant{\'o}n}, {Arcay}, {Atzei}, {Ayache}, {Bach},
  {Baker}, {Balaguer-N{\'u}{\~n}ez}, {Barache}, {Barata}, {Barbier}, {Barblan},
  {Baroni}, {Barrado y Navascu{\'e}s}, {Barros}, {Barstow}, {Becciani},
  {Bellazzini}, {Bellei}, {Bello Garc{\'\i}a}, {Belokurov}, {Bendjoya},
  {Berihuete}, {Bianchi}, {Bienaym{\'e}}, {Billebaud}, {Blagorodnova},
  {Blanco-Cuaresma}, {Boch}, {Bombrun}, {Borrachero}, {Bouquillon}, {Bourda},
  {Bouy}, {Bragaglia}, {Breddels}, {Brouillet}, {Br{\"u}semeister},
  {Bucciarelli}, {Budnik}, {Burgess}, {Burgon}, {Burlacu}, {Busonero}, {Buzzi},
  {Caffau}, {Cambras}, {Campbell}, {Cancelliere}, {Cantat-Gaudin}, {Carlucci},
  {Carrasco}, {Castellani}, {Charlot}, {Charnas}, {Charvet}, {Chassat},
  {Chiavassa}, {Clotet}, {Cocozza}, {Collins}, {Collins}, {Costigan}, {Crifo},
  {Cross}, {Crosta}, {Crowley}, {Dafonte}, {Damerdji}, {Dapergolas}, {David},
  {David}, {De Cat}, {de Felice}, {de Laverny}, {De Luise}, {De March}, {de
  Martino}, {de Souza}, {Debosscher}, {del Pozo}, {Delbo}, {Delgado},
  {Delgado}, {di Marco}, {Di Matteo}, {Diakite}, {Distefano}, {Dolding}, {Dos
  Anjos}, {Drazinos}, {Dur{\'a}n}, {Dzigan}, {Ecale}, {Edvardsson}, {Enke},
  {Erdmann}, {Escolar}, {Espina}, {Evans}, {Eynard Bontemps}, {Fabre},
  {Fabrizio}, {Faigler}, {Falc{\~a}o}, {Farr{\`a}s Casas}, {Faye}, {Federici},
  {Fedorets}, {Fern{\'a}ndez-Hern{\'a}ndez}, {Fernique}, {Fienga}, {Figueras},
  {Filippi}, {Findeisen}, {Fonti}, {Fouesneau}, {Fraile}, {Fraser}, {Fuchs},
  {Furnell}, {Gai}, {Galleti}, {Galluccio}, {Garabato}, {Garc{\'\i}a-Sedano},
  {Gar{\'e}}, {Garofalo}, {Garralda}, {Gavras}, {Gerssen}, {Geyer}, {Gilmore},
  {Girona}, {Giuffrida}, {Gomes}, {Gonz{\'a}lez-Marcos},
  {Gonz{\'a}lez-N{\'u}{\~n}ez}, {Gonz{\'a}lez-Vidal}, {Granvik}, {Guerrier},
  {Guillout}, {Guiraud}, {G{\'u}rpide}, {Guti{\'e}rrez-S{\'a}nchez}, {Guy},
  {Haigron}, {Hatzidimitriou}, {Haywood}, {Heiter}, {Helmi}, {Hobbs},
  {Hofmann}, {Holl}, {Holland}, {Hunt}, {Hypki}, {Icardi}, {Irwin}, {Jevardat
  de Fombelle}, {Jofr{\'e}}, {Jonker}, {Jorissen}, {Julbe}, {Karampelas},
  {Kochoska}, {Kohley}, {Kolenberg}, {Kontizas}, {Koposov}, {Kordopatis},
  {Koubsky}, {Kowalczyk}, {Krone-Martins}, {Kudryashova}, {Kull}, {Bachchan},
  {Lacoste-Seris}, {Lanza}, {Lavigne}, {Le Poncin-Lafitte}, {Lebreton},
  {Lebzelter}, {Leccia}, {Leclerc}, {Lecoeur-Taibi}, {Lemaitre}, {Lenhardt},
  {Leroux}, {Liao}, {Licata}, {Lindstr{\o}m}, {Lister}, {Livanou}, {Lobel},
  {L{\"o}ffler}, {L{\'o}pez}, {Lopez-Lozano}, {Lorenz}, {Loureiro},
  {MacDonald}, {Magalh{\~a}es Fernandes}, {Managau}, {Mann}, {Mantelet},
  {Marchal}, {Marchant}, {Marconi}, {Marie}, {Marinoni}, {Marrese},
  {Marschalk{\'o}}, {Marshall}, {Mart{\'\i}n-Fleitas}, {Martino}, {Mary},
  {Matijevi{\v{c}}}, {Mazeh}, {McMillan}, {Messina}, {Mestre}, {Michalik},
  {Millar}, {Miranda}, {Molina}, {Molinaro}, {Molinaro}, {Moln{\'a}r},
  {Moniez}, {Montegriffo}, {Monteiro}, {Mor}, {Mora}, {Morbidelli}, {Morel},
  {Morgenthaler}, {Morley}, {Morris}, {Mulone}, {Muraveva}, {Musella},
  {Narbonne}, {Nelemans}, {Nicastro}, {Noval}, {Ord{\'e}novic},
  {Ordieres-Mer{\'e}}, {Osborne}, {Pagani}, {Pagano}, {Pailler}, {Palacin},
  {Palaversa}, {Parsons}, {Paulsen}, {Pecoraro}, {Pedrosa}, {Pentik{\"a}inen},
  {Pereira}, {Pichon}, {Piersimoni}, {Pineau}, {Plachy}, {Plum}, {Poujoulet},
  {Pr{\v{s}}a}, {Pulone}, {Ragaini}, {Rago}, {Rambaux}, {Ramos-Lerate},
  {Ranalli}, {Rauw}, {Read}, {Regibo}, {Renk}, {Reyl{\'e}}, {Ribeiro},
  {Rimoldini}, {Ripepi}, {Riva}, {Rixon}, {Roelens}, {Romero-G{\'o}mez},
  {Rowell}, {Royer}, {Rudolph}, {Ruiz-Dern}, {Sadowski}, {Sagrist{\`a}
  Sell{\'e}s}, {Sahlmann}, {Salgado}, {Salguero}, {Sarasso}, {Savietto},
  {Schnorhk}, {Schultheis}, {Sciacca}, {Segol}, {Segovia}, {Segransan},
  {Serpell}, {Shih}, {Smareglia}, {Smart}, {Smith}, {Solano}, {Solitro},
  {Sordo}, {Soria Nieto}, {Souchay}, {Spagna}, {Spoto}, {Stampa}, {Steele},
  {Steidelm{\"u}ller}, {Stephenson}, {Stoev}, {Suess}, {S{\"u}veges}, {Surdej},
  {Szabados}, {Szegedi-Elek}, {Tapiador}, {Taris}, {Tauran}, {Taylor},
  {Teixeira}, {Terrett}, {Tingley}, {Trager}, {Turon}, {Ulla}, {Utrilla},
  {Valentini}, {van Elteren}, {Van Hemelryck}, {van Leeuwen}, {Varadi},
  {Vecchiato}, {Veljanoski}, {Via}, {Vicente}, {Vogt}, {Voss}, {Votruba},
  {Voutsinas}, {Walmsley}, {Weiler}, {Weingrill}, {Werner}, {Wevers},
  {Whitehead}, {Wyrzykowski}, {Yoldas}, {{\v{Z}}erjal}, {Zucker}, {Zurbach},
  {Zwitter}, {Alecu}, {Allen}, {Allende Prieto}, {Amorim},
  {Anglada-Escud{\'e}}, {Arsenijevic}, {Azaz}, {Balm}, {Beck}, {Bernstein},
  {Bigot}, {Bijaoui}, {Blasco}, {Bonfigli}, {Bono}, {Boudreault}, {Bressan},
  {Brown}, {Brunet}, {Bunclark}, {Buonanno}, {Butkevich}, {Carret}, {Carrion},
  {Chemin}, {Ch{\'e}reau}, {Corcione}, {Darmigny}, {de Boer}, {de Teodoro}, {de
  Zeeuw}, {Delle Luche}, {Domingues}, {Dubath}, {Fodor}, {Fr{\'e}zouls},
  {Fries}, {Fustes}, {Fyfe}, {Gallardo}, {Gallegos}, {Gardiol}, {Gebran},
  {Gomboc}, {G{\'o}mez}, {Grux}, {Gueguen}, {Heyrovsky}, {Hoar}, {Iannicola},
  {Isasi Parache}, {Janotto}, {Joliet}, {Jonckheere}, {Keil}, {Kim},
  {Klagyivik}, {Klar}, {Knude}, {Kochukhov}, {Kolka}, {Kos}, {Kutka}, {Lainey},
  {LeBouquin}, {Liu}, {Loreggia}, {Makarov}, {Marseille}, {Martayan},
  {Martinez-Rubi}, {Massart}, {Meynadier}, {Mignot}, {Munari}, {Nguyen},
  {Nordlander}, {Ocvirk}, {O'Flaherty}, {Olias Sanz}, {Ortiz}, {Osorio},
  {Oszkiewicz}, {Ouzounis}, {Palmer}, {Park}, {Pasquato}, {Peltzer}, {Peralta},
  {P{\'e}turaud}, {Pieniluoma}, {Pigozzi}, {Poels}, {Prat}, {Prod'homme},
  {Raison}, {Rebordao}, {Risquez}, {Rocca-Volmerange}, {Rosen}, {Ruiz-Fuertes},
  {Russo}, {Sembay}, {Serraller Vizcaino}, {Short}, {Siebert}, {Silva},
  {Sinachopoulos}, {Slezak}, {Soffel}, {Sosnowska}, {Strai{\v{z}}ys}, {ter
  Linden}, {Terrell}, {Theil}, {Tiede}, {Troisi}, {Tsalmantza}, {Tur},
  {Vaccari}, {Vachier}, {Valles}, {Van Hamme}, {Veltz}, {Virtanen}, {Wallut},
  {Wichmann}, {Wilkinson}, {Ziaeepour}, \& {Zschocke}}]{2016GaiaMission}
{Gaia Collaboration}, {Prusti}, T., {de Bruijne}, J.~H.~J., {et~al.} 2016,
  \aap, 595, A1

\bibitem[{{Gaia Collaboration} {et~al.}(2023){Gaia Collaboration}, {Vallenari},
  {Brown}, {Prusti}, {de Bruijne}, {Arenou}, {Babusiaux}, {Biermann},
  {Creevey}, {Ducourant}, {Evans}, {Eyer}, {Guerra}, {Hutton}, {Jordi},
  {Klioner}, {Lammers}, {Lindegren}, {Luri}, {Mignard}, {Panem}, {Pourbaix},
  {Randich}, {Sartoretti}, {Soubiran}, {Tanga}, {Walton}, {Bailer-Jones},
  {Bastian}, {Drimmel}, {Jansen}, {Katz}, {Lattanzi}, {van Leeuwen}, {Bakker},
  {Cacciari}, {Casta{\~n}eda}, {De Angeli}, {Fabricius}, {Fouesneau},
  {Fr{\'e}mat}, {Galluccio}, {Guerrier}, {Heiter}, {Masana}, {Messineo},
  {Mowlavi}, {Nicolas}, {Nienartowicz}, {Pailler}, {Panuzzo}, {Riclet}, {Roux},
  {Seabroke}, {Sordo}, {Th{\'e}venin}, {Gracia-Abril}, {Portell}, {Teyssier},
  {Altmann}, {Andrae}, {Audard}, {Bellas-Velidis}, {Benson}, {Berthier},
  {Blomme}, {Burgess}, {Busonero}, {Busso}, {C{\'a}novas}, {Carry}, {Cellino},
  {Cheek}, {Clementini}, {Damerdji}, {Davidson}, {de Teodoro}, {Nu{\~n}ez
  Campos}, {Delchambre}, {Dell'Oro}, {Esquej}, {Fern{\'a}ndez-Hern{\'a}ndez},
  {Fraile}, {Garabato}, {Garc{\'\i}a-Lario}, {Gosset}, {Haigron}, {Halbwachs},
  {Hambly}, {Harrison}, {Hern{\'a}ndez}, {Hestroffer}, {Hodgkin}, {Holl},
  {Jan{\ss}en}, {Jevardat de Fombelle}, {Jordan}, {Krone-Martins}, {Lanzafame},
  {L{\"o}ffler}, {Marchal}, {Marrese}, {Moitinho}, {Muinonen}, {Osborne},
  {Pancino}, {Pauwels}, {Recio-Blanco}, {Reyl{\'e}}, {Riello}, {Rimoldini},
  {Roegiers}, {Rybizki}, {Sarro}, {Siopis}, {Smith}, {Sozzetti}, {Utrilla},
  {van Leeuwen}, {Abbas}, {{\'A}brah{\'a}m}, {Abreu Aramburu}, {Aerts},
  {Aguado}, {Ajaj}, {Aldea-Montero}, {Altavilla}, {{\'A}lvarez}, {Alves},
  {Anders}, {Anderson}, {Anglada Varela}, {Antoja}, {Baines}, {Baker},
  {Balaguer-N{\'u}{\~n}ez}, {Balbinot}, {Balog}, {Barache}, {Barbato},
  {Barros}, {Barstow}, {Bartolom{\'e}}, {Bassilana}, {Bauchet}, {Becciani},
  {Bellazzini}, {Berihuete}, {Bernet}, {Bertone}, {Bianchi}, {Binnenfeld},
  {Blanco-Cuaresma}, {Blazere}, {Boch}, {Bombrun}, {Bossini}, {Bouquillon},
  {Bragaglia}, {Bramante}, {Breedt}, {Bressan}, {Brouillet}, {Brugaletta},
  {Bucciarelli}, {Burlacu}, {Butkevich}, {Buzzi}, {Caffau}, {Cancelliere},
  {Cantat-Gaudin}, {Carballo}, {Carlucci}, {Carnerero}, {Carrasco},
  {Casamiquela}, {Castellani}, {Castro-Ginard}, {Chaoul}, {Charlot}, {Chemin},
  {Chiaramida}, {Chiavassa}, {Chornay}, {Comoretto}, {Contursi}, {Cooper},
  {Cornez}, {Cowell}, {Crifo}, {Cropper}, {Crosta}, {Crowley}, {Dafonte},
  {Dapergolas}, {David}, {David}, {de Laverny}, {De Luise}, \& {De
  March}}]{2023A&A...674A...1G}
{Gaia Collaboration}, {Vallenari}, A., {Brown}, A.~G.~A., {et~al.} 2023, \aap,
  674, A1

\bibitem[{{Gavras} {et~al.}(2026)}]{DR4-DPACP-244}
{Gavras}, P. {et~al.} 2026, \aap, in press (Gaia DR4 SI)

\bibitem[{{Gentile Fusillo} {et~al.}(2021){Gentile Fusillo}, {Tremblay},
  {Cukanovaite}, {Vorontseva}, {Lallement}, {Hollands}, {G{\"a}nsicke},
  {Burdge}, {McCleery}, \& {Jordan}}]{2021MNRAS.508.3877G}
{Gentile Fusillo}, N.~P., {Tremblay}, P.~E., {Cukanovaite}, E., {et~al.} 2021,
  \mnras, 508, 3877

\bibitem[{{Gilmore}(2018)}]{Gilmore2018}
{Gilmore}, G. 2018, Contemp. Phys., 59, 155

\bibitem[{{Gould}(1994)}]{1994ApJ...421L..75G}
{Gould}, A. 1994, ApJL, 421, L75

\bibitem[{{Gould}(2000)}]{Gould2000}
{Gould}, A. 2000, \apj, 542, 785

\bibitem[{{Gould}(2004)}]{2004Gould}
{Gould}, A. 2004, \apj, 606, 319

\bibitem[{{Gunn} \& {Ostriker}(1970)}]{Gunn1970}
{Gunn}, J.~E. \& {Ostriker}, J.~P. 1970, \apj, 160, 979

\bibitem[{{Hern{\'a}ndez} {et~al.}(2026)}]{DR4-DPACP-208}
{Hern{\'a}ndez}, J. {et~al.} 2026, \aap, submitted (Gaia DR4 SI)

\bibitem[{{Hobbs} {et~al.}(2016){Hobbs}, {H{\o}g}, {Mora}, {Crowley},
  {McMillan}, {Ranalli}, {Heiter}, {Jordi}, {Hambly}, {Church}, {Anthony},
  {Tanga}, {Chemin}, {Portell}, {Jim{\'e}nez-Esteban}, {Klioner}, {Mignard},
  {Fynbo}, {Wyrzykowski}, {Rybicki}, {Anderson}, {Cellino}, {Fabricius},
  {Davidson}, \& {Lindegren}}]{Hobbs2016GaiaNIR}
{Hobbs}, D., {H{\o}g}, E., {Mora}, A., {et~al.} 2016, arXiv e-prints,
  arXiv:1609.07325

\bibitem[{{Hobbs} {et~al.}(2005){Hobbs}, {Lorimer}, {Lyne}, \&
  {Kramer}}]{Hobbs2005}
{Hobbs}, G., {Lorimer}, D.~R., {Lyne}, A.~G., \& {Kramer}, M. 2005, \mnras,
  360, 974

\bibitem[{{Hodgkin} {et~al.}(2021){Hodgkin}, {Harrison}, {Breedt}, {Wevers},
  {Rixon}, {Delgado}, {Yoldas}, {Kostrzewa-Rutkowska}, {Wyrzykowski}, {van
  Leeuwen}, {Blagorodnova}, {Campbell}, {Eappachen}, {Fraser}, {Ihanec},
  {Koposov}, {Kruszy{\'n}ska}, {Marton}, {Rybicki}, {Brown}, {Burgess},
  {Busso}, {Cowell}, {De Angeli}, {Diener}, {Evans}, {Gilmore}, {Holland},
  {Jonker}, {van Leeuwen}, {Mignard}, {Osborne}, {Portell}, {Prusti},
  {Richards}, {Riello}, {Seabroke}, {Walton}, {{\'A}brah{\'a}m}, {Altavilla},
  {Baker}, {Bastian}, {O'Brien}, {de Bruijne}, {Butterley}, {Carrasco},
  {Casta{\~n}eda}, {Clark}, {Clementini}, {Copperwheat}, {Cropper},
  {Damljanovic}, {Davidson}, {Davis}, {Dennefeld}, {Dhillon}, {Dolding},
  {Dominik}, {Esquej}, {Eyer}, {Fabricius}, {Fridman}, {Froebrich}, {Garralda},
  {Gomboc}, {Gonz{\'a}lez-Vidal}, {Guerra}, {Hambly}, {Hardy}, {Holl},
  {Hourihane}, {Japelj}, {Kann}, {Kiss}, {Knigge}, {Kolb}, {Komossa},
  {K{\'o}sp{\'a}l}, {Kov{\'a}cs}, {Kun}, {Leto}, {Lewis}, {Littlefair},
  {Mahabal}, {Mundell}, {Nagy}, {Padeletti}, {Palaversa}, {Pigulski},
  {Pretorius}, {van Reeven}, {Ribeiro}, {Roelens}, {Rowell}, {Schartel},
  {Scholz}, {Schwope}, {Sip{\H{o}}cz}, {Smartt}, {Smith}, {Serraller},
  {Steeghs}, {Sullivan}, {Szabados}, {Szegedi-Elek}, {Tisserand}, {Tomasella},
  {van Velzen}, {Whitelock}, {Wilson}, \& {Young}}]{Hodgkin2021}
{Hodgkin}, S.~T., {Harrison}, D.~L., {Breedt}, E., {et~al.} 2021, \aap, 652,
  A76

\bibitem[{{Hog} {et~al.}(1995){Hog}, {Novikov}, \& {Polnarev}}]{Hog1995}
{Hog}, E., {Novikov}, I.~D., \& {Polnarev}, A.~G. 1995, \aap, 294, 287

\bibitem[{{Howil} {et~al.}(2025){Howil}, {Wyrzykowski}, {Kruszy{\'n}ska},
  {Zieli{\'n}ski}, {Bachelet}, {Gromadzki}, {Miko{\l}ajczyk}, {Kotysz},
  {Jab{\l}o{\'n}ska}, {Kaczmarek}, {Mr{\'o}z}, {Ihanec}, {Ratajczak},
  {Pylypenko}, {Rybicki}, {Sweeney}, {Hodgkin}, {Larma}, {Carrasco}, {Burgaz},
  {Godunova}, {Simon}, {Cusano}, {Jelinek}, {{\v{S}}trobl}, {Hudec}, {Merc},
  {Ku{\v{c}}{\'a}kov{\'a}}, {Erece}, {Kilic}, {Olivares}, {Morrell}, \&
  {Wicker}}]{2025A&A...694A..94H}
{Howil}, K., {Wyrzykowski}, {\L}., {Kruszy{\'n}ska}, K., {et~al.} 2025, \aap,
  694, A94

\bibitem[{{Ibata} {et~al.}(1994){Ibata}, {Gilmore}, \&
  {Irwin}}]{IbataGilmoreIrwin1994}
{Ibata}, R.~A., {Gilmore}, G., \& {Irwin}, M.~J. 1994, Nature, 370, 194

\bibitem[{{Jab{\l}o{\'n}ska} {et~al.}(2022){Jab{\l}o{\'n}ska}, {Wyrzykowski},
  {Rybicki}, {Kruszy{\'n}ska}, {Kaczmarek}, \& {Penoyre}}]{Jablonska2022}
{Jab{\l}o{\'n}ska}, M., {Wyrzykowski}, {\L}., {Rybicki}, K.~A., {et~al.} 2022,
  \aap, 666, L16

\bibitem[{{Janka}(2013)}]{2013MNRAS.434.1355J}
{Janka}, H.-T. 2013, \mnras, 434, 1355

\bibitem[{{Jankovi{\v{c}}} {et~al.}(2025){Jankovi{\v{c}}}, {Gomboc},
  {Wyrzykowski}, {Kosti{\'c}}, {Karlica}, {Larma}, {Petrushevska},
  {Bronikowski}, {Jab{\l}o{\'n}ska}, \& {Kaczmarek}}]{2025A&A...699A.156J}
{Jankovi{\v{c}}}, T., {Gomboc}, A., {Wyrzykowski}, {\L}., {et~al.} 2025, \aap,
  699, A156

\bibitem[{{Kaczmarek} {et~al.}(2026{\natexlab{a}}){Kaczmarek}, {Halasi-Kun},
  {McGill}, {Perkins}, \& {Dawson}}]{Kaczmarek2026}
{Kaczmarek}, Z., {Halasi-Kun}, A., {McGill}, P., {Perkins}, S.~E., \& {Dawson},
  W.~A. 2026{\natexlab{a}}, \aap, 707, A264

\bibitem[{{Kaczmarek} {et~al.}(2025){Kaczmarek}, {McGill}, {Perkins}, {Dawson},
  {Huston}, {Ho}, {Abrams}, \& {Lu}}]{2025ApJ...981..183K}
{Kaczmarek}, Z., {McGill}, P., {Perkins}, S.~E., {et~al.} 2025, \apj, 981, 183

\bibitem[{{Kaczmarek} {et~al.}(2026{\natexlab{b}}){Kaczmarek}, {Sweeney},
  {Wyrzykowski}, \& {Bastian}}]{Kaczmarek2026INREVIEW}
{Kaczmarek}, Z., {Sweeney}, D., {Wyrzykowski}, {\L}., \& {Bastian}, U.
  2026{\natexlab{b}}, \aap, 714, A374

\bibitem[{{Kim} {et~al.}(2016){Kim}, {Lee}, {Park}, {Kim}, {Cha}, {Lee}, {Han},
  {Chun}, \& {Yuk}}]{KMTNet}
{Kim}, S.-L., {Lee}, C.-U., {Park}, B.-G., {et~al.} 2016, J. Korean Astron.
  Soc., 49, 37

\bibitem[{{Koshimoto} {et~al.}(2024){Koshimoto}, {Kawanaka}, \&
  {Tsuna}}]{Koshimoto2024}
{Koshimoto}, N., {Kawanaka}, N., \& {Tsuna}, D. 2024, \apj, 973, 5

\bibitem[{{Kubas} {et~al.}(2008){Kubas}, {Cassan}, {Dominik}, {Bennett},
  {Wambsganss}, {Brillant}, {Beaulieu}, {et~al.}}]{2008A&A...483..317K}
{Kubas}, D., {Cassan}, A., {Dominik}, M., {et~al.} 2008, \aap, 483, 317

\bibitem[{{Lam} {et~al.}(2022){Lam}, {Lu}, {Udalski}, {Bond}, {Bennett},
  {Skowron}, {Mroz}, {Poleski}, {Sumi}, {Szymanski}, {Kozlowski},
  {Pietrukowicz}, {Soszynski}, {Ulaczyk}, {Wyrzykowski}, {Miyazaki}, {Suzuki},
  {Koshimoto}, {Rattenbury}, {Hosek Jr.}, {Abe}, {Barry}, {Bhattacharya},
  {Fukui}, {Fujii}, {Hirao}, {Itow}, {Kirikawa}, {Kondo}, {Matsubara},
  {Matsumoto}, {Muraki}, {Olmschenk}, {Ranc}, {Okamura}, {Satoh}, {Ishitani
  Silva}, {Toda}, {Tristram}, {Vandorou}, {Yama}, {Abrams}, {Agarwal}, {Rose},
  \& {Terry}}]{Lam2022}
{Lam}, C.~Y., {Lu}, J.~R., {Udalski}, A., {et~al.} 2022, ApJL, 933, L23

\bibitem[{{Lattimer}(2021)}]{2021ARNPS..71..433L}
{Lattimer}, J.~M. 2021, Annu. Rev. Nucl. Part. Sci., 71, 433

\bibitem[{{Lattimer} \& {Prakash}(2004)}]{Lattimer2004}
{Lattimer}, J.~M. \& {Prakash}, M. 2004, Science, 304, 536

\bibitem[{{LIGO Scientific Collaboration} {et~al.}(2026){LIGO Scientific
  Collaboration}, {Virgo Collaboration}, \& {KAGRA
  Collaboration}}]{2025arXiv250818083T}
{LIGO Scientific Collaboration}, {Virgo Collaboration}, \& {KAGRA
  Collaboration}. 2026, ApJL, 1005, L51

\bibitem[{{Lu} {et~al.}(2016){Lu}, {Sinukoff}, {Ofek}, {Udalski}, \&
  {Kozlowski}}]{Lu2016}
{Lu}, J.~R., {Sinukoff}, E., {Ofek}, E.~O., {Udalski}, A., \& {Kozlowski}, S.
  2016, \apj, 830, 41

\bibitem[{{McGill} {et~al.}(2023){McGill}, {Anderson}, {Casertano}, {Sahu},
  {Bergeron}, {Blouin}, {Dufour}, {Smith}, {Evans}, {Belokurov}, {Smart},
  {Bellini}, {Calamida}, {Dominik}, {Kains}, {Kl{"u}ter}, {Nielsen}, \&
  {Wambsganss}}]{2023MNRAS.520..259M}
{McGill}, P., {Anderson}, J., {Casertano}, S., {et~al.} 2023, \mnras, 520, 259

\bibitem[{{Medford} {et~al.}(2023){Medford}, {Abrams}, {Lu}, {Nugent}, \&
  {Lam}}]{2023ApJ...947...24M}
{Medford}, M.~S., {Abrams}, N.~S., {Lu}, J.~R., {Nugent}, P., \& {Lam}, C.~Y.
  2023, \apj, 947, 24

\bibitem[{{Miyamoto} \& {Yoshii}(1995)}]{Miyamoto1995}
{Miyamoto}, M. \& {Yoshii}, Y. 1995, \aj, 110, 1427

\bibitem[{{Montegriffo} {et~al.}(2026)}]{DR4-DPACP-287}
{Montegriffo}, P. {et~al.} 2026, \aap, submitted (Gaia DR4 SI)

\bibitem[{{Mr{\'o}z} {et~al.}(2022){Mr{\'o}z}, {Udalski}, \&
  {Gould}}]{2022MrozBH}
{Mr{\'o}z}, P., {Udalski}, A., \& {Gould}, A. 2022, ApJL, 937, L24

\bibitem[{{Mr{\'o}z} {et~al.}(2017){Mr{\'o}z}, {Udalski}, {Skowron}, {Poleski},
  {Koz{\l}owski}, {Szyma{\'n}ski}, {Soszy{\'n}ski}, {Wyrzykowski},
  {Pietrukowicz}, {Ulaczyk}, {Skowron}, \& {Pawlak}}]{2017Mroz}
{Mr{\'o}z}, P., {Udalski}, A., {Skowron}, J., {et~al.} 2017, \nat, 548, 183

\bibitem[{{Mr{\'o}z} {et~al.}(2019){Mr{\'o}z}, {Udalski}, {Skowron},
  {Szyma{\'n}ski}, {Soszy{\'n}ski}, {Wyrzykowski}, {Pietrukowicz},
  {Koz{\l}owski}, {Poleski}, {Ulaczyk}, {Rybicki}, \& {Iwanek}}]{Mroz1}
{Mr{\'o}z}, P., {Udalski}, A., {Skowron}, J., {et~al.} 2019, \apjs, 244, 29

\bibitem[{{Mr{\'o}z} {et~al.}(2020){Mr{\'o}z}, {Udalski}, {Szyma{\'n}ski},
  {Soszy{\'n}ski}, {Pietrukowicz}, {Koz{\l}owski}, {Skowron}, {Poleski},
  {Ulaczyk}, {Gromadzki}, {Rybicki}, {Iwanek}, \& {Wrona}}]{Mroz2}
{Mr{\'o}z}, P., {Udalski}, A., {Szyma{\'n}ski}, M.~K., {et~al.} 2020, \apjs,
  249, 16

\bibitem[{{Mr{\'o}z} {et~al.}(2024{\natexlab{a}})}]{2024ApJ...976L..19M}
{Mr{\'o}z}, P. {et~al.} 2024{\natexlab{a}}, ApJL, 976, L19

\bibitem[{{Mr{\'o}z} {et~al.}(2024{\natexlab{b}})}]{2024ApJS..273....4M}
{Mr{\'o}z}, P. {et~al.} 2024{\natexlab{b}}, \apjs, 273, 4

\bibitem[{{Mr{\'o}z} {et~al.}(2024{\natexlab{c}})}]{2024Natur.632..749M}
{Mr{\'o}z}, P. {et~al.} 2024{\natexlab{c}}, Nature, 632, 749

\bibitem[{{Mr{\'o}z} {et~al.}(2025)}]{2025ApJS..280...49M}
{Mr{\'o}z}, P. {et~al.} 2025, \apjs, 280, 49

\bibitem[{{Olejak} {et~al.}(2020){Olejak}, {Belczynski}, {Bulik}, \&
  {Sobolewska}}]{2020A&A...638A..94O}
{Olejak}, A., {Belczynski}, K., {Bulik}, T., \& {Sobolewska}, M. 2020, \aap,
  638, A94

\bibitem[{{\"Ozel} \& {Freire}(2016)}]{2016ARA&A..54..401O}
{\"Ozel}, F. \& {Freire}, P. 2016, \araa, 54, 401

\bibitem[{{Paczynski}(1986)}]{paczynski1986}
{Paczynski}, B. 1986, ApJ, 304, 1

\bibitem[{{Paczynski}(1996)}]{Paczynski1996}
{Paczynski}, B. 1996, \araa, 34, 419

\bibitem[{{Pucek} {et~al.}(2026){Pucek}, {Kaczmarek}, {Wyrzykowski}, {Wicker},
  {Kruszy{\'n}ska}, \& {Rybicki}}]{Pucek2026}
{Pucek}, A.~J., {Kaczmarek}, Z., {Wyrzykowski}, {\L}., {et~al.} 2026, arXiv
  e-prints, arXiv:2611.40017

\bibitem[{{Rodriguez} {et~al.}(2016){Rodriguez}, {Chatterjee}, \&
  {Rasio}}]{2016PhRvD..93h4029R}
{Rodriguez}, C.~L., {Chatterjee}, S., \& {Rasio}, F.~A. 2016, Phys. Rev. D, 93,
  084029

\bibitem[{{Rose} {et~al.}(2022){Rose}, {Lam}, {Lu}, {Medford}, {Hosek},
  {Abrams}, {Ramey}, \& {Vasylyev}}]{Rose2022}
{Rose}, S., {Lam}, C.~Y., {Lu}, J.~R., {et~al.} 2022, \apj, 941, 116

\bibitem[{{Ruz-Mieres} {et~al.}(2026){Ruz-Mieres}, {De Angeli}, {Montegriffo},
  {Palaversa}, \& {Evans}}]{DPACP-311}
{Ruz-Mieres}, D., {De Angeli}, F., {Montegriffo}, P., {Palaversa}, L., \&
  {Evans}, D.~W. 2026, RASTI

\bibitem[{{Rybicki} {et~al.}(2018){Rybicki}, {Wyrzykowski}, {Klencki}, {de
  Bruijne}, {Belczy{\'n}ski}, \& {Chru{\'s}li{\'n}ska}}]{2018Rybicki}
{Rybicki}, K.~A., {Wyrzykowski}, {\L}., {Klencki}, J., {et~al.} 2018, \mnras,
  476, 2013

\bibitem[{{Sahu}(1994)}]{1994Sahu}
{Sahu}, K.~C. 1994, \nat, 370, 275

\bibitem[{{Sahu} {et~al.}(2017){Sahu}, {Anderson}, {Casertano}, {Bond},
  {Bergeron}, {Nelan}, {Pueyo}, {Brown}, {Bellini}, {Levay}, {Sokol}, {aff1},
  {Dominik}, {Calamida}, {Kains}, \& {Livio}}]{2017Sahu}
{Sahu}, K.~C., {Anderson}, J., {Casertano}, S., {et~al.} 2017, Science, 356,
  1046

\bibitem[{{Sahu} {et~al.}(2022){Sahu}, {Anderson}, {Casertano}, {Bond},
  {Udalski}, {Dominik}, {Calamida}, {Bellini}, {Brown}, {Rejkuba}, {Bajaj},
  {Kains}, {Ferguson}, {Fryer}, {Yock}, {Mroz}, {Kozlowski}, {Pietrukowicz},
  {Poleski}, {Skowron}, {Soszynski}, {Szymanski}, {Ulaczyk}, {Wyrzykowski},
  {Beaulieu}, {Marquette}, {Cole}, {Hill}, {Dieters}, {Coutures},
  {Dominis-Prester}, {Bachelet}, {Menzies}, {Albrow}, {Pollard}, {Gould},
  {Yee}, {Allen}, {de Almeida}, {Christie}, {Drummond}, {Gal-Yam}, {Gorbikov},
  {Jablonski}, {Lee}, {Maoz}, {Manulis}, {McCormick}, {Natusch}, {Pogge},
  {Shvartzvald}, {Jorgensen}, {Alsubai}, {Andersen}, {Bozza}, {Calchi Novati},
  {Hinse}, {Hundertmark}, {Husser}, {Kerins}, {Longa-Pena}, {Mancini}, {Penny},
  {Rahvar}, {Ricci}, {Sajadian}, {Skottfelt}, {Snodgrass}, {Southworth},
  {Tregloan-Reed}, {Wambsganss}, {Wertz}, {Tsapras}, {Street}, {Bramich},
  {Horne}, \& {Steele}}]{Sahu2022}
{Sahu}, K.~C., {Anderson}, J., {Casertano}, S., {et~al.} 2022, \apj, 933, 83

\bibitem[{{Sahu} {et~al.}(2014){Sahu}, {Bond}, {Anderson}, \&
  {Dominik}}]{2014Sahu}
{Sahu}, K.~C., {Bond}, H.~E., {Anderson}, J., \& {Dominik}, M. 2014, \apj, 782,
  89

\bibitem[{{Shappee} {et~al.}(2014){Shappee}, {Prieto}, {Grupe}, {Kochanek},
  {Stanek}, {De Rosa}, {Mathur}, {Zu}, {Peterson}, {Pogge}, {Komossa}, {Im},
  {Jencson}, {Holoien}, {Basu}, {Beacom}, {Szczygie{\l}}, {Brimacombe},
  {Adams}, {Campillay}, {Choi}, {Contreras}, {Dietrich}, {Dubberley},
  {Elphick}, {Foale}, {Giustini}, {Gonzalez}, {Hawkins}, {Howell}, {Hsiao},
  {Koss}, {Leighly}, {Morrell}, {Mudd}, {Mullins}, {Nugent}, {Parrent},
  {Phillips}, {Pojmanski}, {Rosing}, {Ross}, {Sand}, {Terndrup}, {Valenti},
  {Walker}, \& {Yoon}}]{ASASSN}
{Shappee}, B.~J., {Prieto}, J.~L., {Grupe}, D., {et~al.} 2014, \apj, 788, 48

\bibitem[{{Smith} {et~al.}(2003){Smith}, {Mao}, \&
  {Paczy{\'n}ski}}]{2003MNRAS.339..925S}
{Smith}, M.~C., {Mao}, S., \& {Paczy{\'n}ski}, B. 2003, \mnras, 339, 925

\bibitem[{{Spergel} {et~al.}(2015){Spergel}, {Gehrels}, {Baltay}, {Bennett},
  {Breckinridge}, {Donahue}, {Dressler}, {Gaudi}, {Greene}, {Guyon}, {Hirata},
  {Kalirai}, {Kasdin}, {Macintosh}, {Moos}, {Perlmutter}, {Postman},
  {Rauscher}, {Rhodes}, {Wang}, {Weinberg}, {Benford}, {Hudson}, {Jeong},
  {Mellier}, {Traub}, {Yamada}, {Capak}, {Colbert}, {Masters}, {Penny},
  {Savransky}, {Stern}, {Zimmerman}, {Barry}, {Bartusek}, {Carpenter}, {Cheng},
  {Content}, {Dekens}, {Demers}, {Grady}, {Jackson}, {Kuan}, {Kruk}, {Melton},
  {Nemati}, {Parvin}, {Poberezhskiy}, {Peddie}, {Ruffa}, {Wallace}, {Whipple},
  {Wollack}, \& {Zhao}}]{WFIRST}
{Spergel}, D., {Gehrels}, N., {Baltay}, C., {et~al.} 2015, arXiv e-prints,
  arXiv:1503.03757

\bibitem[{{Sumi} {et~al.}(2025){Sumi}, {Buckley}, {Kutyrev}, {Tamura},
  {Bennett}, {Bond}, {Cataldo}, {Durbak}, {Cenko}, {Fixsen}, {Guiffreda},
  {Hamada}, {Hirao}, {Idei}, {Kelly}, {Loose}, {Lotkin}, {Lyness}, {Maher},
  {Makida}, {Matsunaga}, {Miyazaki}, {Mosby}, {Moseley}, {Nagai}, {Nagano},
  {Nakayama}, {Nishio}, {Nunota}, {Ogawa}, {Oishi}, {Okumoto}, {Rattenbury},
  {Satoh}, {Sharp}, {Suzuki}, {Tamaoki}, {Troja}, {White}, {Yama}, \& {Prime
  Collaboration}}]{Sumi2025}
{Sumi}, T., {Buckley}, D. A.~H., {Kutyrev}, A.~S., {et~al.} 2025, \aj, 170, 338

\bibitem[{{Sumi} {et~al.}(2023){Sumi}, {Koshimoto}, {Bennett}, {Rattenbury},
  {Abe}, {Barry}, {Bhattacharya}, {Bond}, {Fujii}, {Fukui}, {Hamada}, {Hirao},
  {Ishitani Silva}, {Itow}, {Kirikawa}, {Kondo}, {Matsubara}, {Miyazaki},
  {Muraki}, {Olmschenk}, {Ranc}, {Satoh}, {Suzuki}, {Tomoyoshi}, {Tristram},
  {Vandorou}, {Yama}, \& {Yamashita}}]{2023AJ....166..108S}
{Sumi}, T., {Koshimoto}, N., {Bennett}, D.~P., {et~al.} 2023, \aj, 166, 108

\bibitem[{{Taylor}(2017)}]{2017arXiv170702160T}
{Taylor}, M. 2017, Informatics, 4, 18

\bibitem[{{Taylor}(2022)}]{2020arXiv201210560T}
{Taylor}, M. 2022, in ASP Conf. Ser., Vol. 532, Astronomical Data Analysis
  Software and Systems XXX, ed. J.~E. {Ruiz}, F.~{Pierfederici}, \&
  P.~{Teuben}, 3

\bibitem[{{Taylor}(2005)}]{2005ASPC..347...29T}
{Taylor}, M.~B. 2005, in ASP Conf. Ser., Vol. 347, Astronomical Data Analysis
  Software and Systems XIV, ed. P.~{Shopbell}, M.~{Britton}, \& R.~{Ebert}, 29

\bibitem[{{Taylor}(2019)}]{2019ASPC..523...43T}
{Taylor}, M.~B. 2019, in ASP Conf. Ser., Vol. 523, Astronomical Data Analysis
  Software and Systems XXVII, ed. P.~J. {Teuben}, M.~W. {Pound}, B.~A.
  {Thomas}, \& E.~M. {Warner}, 43

\bibitem[{{Udalski} {et~al.}(1993){Udalski}, {Szymanski}, {Kaluzny}, {Kubiak},
  {Krzeminski}, {Mateo}, {Preston}, \& {Paczynski}}]{Udalski1993BinaryOGLE}
{Udalski}, A., {Szymanski}, M., {Kaluzny}, J., {et~al.} 1993, \actaa, 43, 289

\bibitem[{{Udalski} {et~al.}(2015){Udalski}, {Szyma{\'n}ski}, \&
  {Szyma{\'n}ski}}]{2015Udalski}
{Udalski}, A., {Szyma{\'n}ski}, M.~K., \& {Szyma{\'n}ski}, G. 2015, \actaa, 65,
  1

\bibitem[{{Vasiliev} \& {Belokurov}(2020)}]{VasilievBelokurov2020}
{Vasiliev}, E. \& {Belokurov}, V. 2020, \mnras, 497, 4162

\bibitem[{{Vigna-G{\'o}mez} {et~al.}(2024){Vigna-G{\'o}mez}, {Willcox},
  {Tamborra}, {Mandel}, {Renzo}, {Wagg}, {Janka}, {Kresse}, {Bodensteiner},
  {Shenar}, \& {Tauris}}]{2024PhRvL.132s1403V}
{Vigna-G{\'o}mez}, A., {Willcox}, R., {Tamborra}, I., {et~al.} 2024, Phys. Rev.
  Lett., 132, 191403

\bibitem[{{Walker}(1995)}]{Walker1995}
{Walker}, M.~A. 1995, \apj, 453, 37

\bibitem[{{Wyrzykowski}(2024)}]{Wyrzykowski2024BHTOM}
{Wyrzykowski}, {\L}. 2024, in What Was That? -- Planning ESO Follow up for
  Transients, Variables, and Solar System Objects in the Era of LSST, 4

\bibitem[{{Wyrzykowski} {et~al.}(2016){Wyrzykowski}, {Kostrzewa-Rutkowska},
  {Skowron}, {Rybicki}, {Mr{\'o}z}, {Koz{\l}owski}, {Udalski}, {Szyma{\'n}ski},
  {Pietrzy{\'n}ski}, {Soszy{\'n}ski}, {Ulaczyk}, {Pietrukowicz}, {Poleski},
  {Pawlak}, {I{\l}kiewicz}, \& {Rattenbury}}]{2016Wyrzykowski}
{Wyrzykowski}, {\L}., {Kostrzewa-Rutkowska}, Z., {Skowron}, J., {et~al.} 2016,
  \mnras, 458, 3012

\bibitem[{{Wyrzykowski} {et~al.}(2010){Wyrzykowski}, {Koz{\l}owski}, {Skowron},
  {Belokurov}, {Smith}, {Udalski}, {Szyma{\'n}ski}, {Kubiak},
  {Pietrzy{\'n}ski}, {Soszy{\'n}ski}, \& {Szewczyk}}]{2010Wyrzykowski}
{Wyrzykowski}, {\L}., {Koz{\l}owski}, S., {Skowron}, J., {et~al.} 2010, \mnras,
  407, 189

\bibitem[{{Wyrzykowski} {et~al.}(2009){Wyrzykowski}, {Koz{\l}owski}, {Skowron},
  {Belokurov}, {Smith}, {Udalski}, {Szyma{\'n}ski}, {Kubiak},
  {Pietrzy{\'n}ski}, {Soszy{\'n}ski}, {Szewczyk}, \&
  {{\.Z}ebru{\'n}}}]{2009Wyrzykowski}
{Wyrzykowski}, {\L}., {Koz{\l}owski}, S., {Skowron}, J., {et~al.} 2009, \mnras,
  397, 1228

\bibitem[{{Wyrzykowski} {et~al.}(2011{\natexlab{a}}){Wyrzykowski},
  {Koz{\l}owski}, {Skowron}, {Udalski}, {Szyma{\'n}ski}, {Kubiak},
  {Pietrzy{\'n}ski}, {Soszy{\'n}ski}, {Szewczyk}, {Ulaczyk}, \&
  {Poleski}}]{2011aWyrzykowski}
{Wyrzykowski}, {\L}., {Koz{\l}owski}, S., {Skowron}, J., {et~al.}
  2011{\natexlab{a}}, \mnras, 413, 493

\bibitem[{{Wyrzykowski} {et~al.}(2023){Wyrzykowski}, {Kruszy{\'n}ska},
  {Rybicki}, {Holl}, {Lec{\oe}ur-Ta{\"\i}bi}, {Mowlavi}, {Nienartowicz},
  {Jevardat de Fombelle}, {Rimoldini}, {Audard}, {Garcia-Lario}, {Gavras},
  {Evans}, {Hodgkin}, \& {Eyer}}]{Wyrzykowski2023}
{Wyrzykowski}, {\L}., {Kruszy{\'n}ska}, K., {Rybicki}, K.~A., {et~al.} 2023,
  \aap, 674, A23

\bibitem[{{Wyrzykowski} \& {Mandel}(2020)}]{Wyrzykowski2020b}
{Wyrzykowski}, {\L}. \& {Mandel}, I. 2020, \aap, 636, A20

\bibitem[{{Wyrzykowski} {et~al.}(2020){Wyrzykowski}, {Mr{\'o}z}, {Rybicki},
  {Gromadzki}, {Ko{\l}aczkowski}, {Zieli{\'n}ski}, {Zieli{\'n}ski},
  {Britavskiy}, {Gomboc}, {Sokolovsky}, {Hodgkin}, {Abe}, {Aldi}, {AlMannaei},
  {Altavilla}, {Al Qasim}, {Anupama}, {Awiphan}, {Bachelet}, {Bak{\i}{\c{s}}},
  {Baker}, {Bartlett}, {Bendjoya}, {Benson}, {Bikmaev}, {Birenbaum},
  {Blagorodnova}, {Blanco-Cuaresma}, {Boeva}, {Bonanos}, {Bozza}, {Bramich},
  {Bruni}, {Burenin}, {Burgaz}, {Butterley}, {Caines}, {Caton}, {Calchi
  Novati}, {Carrasco}, {Cassan}, {{\v{C}}epas}, {Cropper},
  {Chru{\'s}li{\'n}ska}, {Clementini}, {Clerici}, {Conti}, {Conti}, {Cross},
  {Cusano}, {Damljanovic}, {Dapergolas}, {D'Ago}, {de Bruijne}, {Dennefeld},
  {Dhillon}, {Dominik}, {Dziedzic}, {Erece}, {Eselevich}, {Esenoglu}, {Eyer},
  {Figuera Jaimes}, {Fossey}, {Galeev}, {Grebenev}, {Gupta}, {Gutaev},
  {Hallakoun}, {Hamanowicz}, {Han}, {Handzlik}, {Haislip}, {Hanlon}, {Hardy},
  {Harrison}, {van Heerden}, {Hoette}, {Horne}, {Hudec}, {Hundertmark},
  {Ihanec}, {Irtuganov}, {Itoh}, {Iwanek}, {Jovanovic}, {Janulis},
  {Jel{\'\i}nek}, {Jensen}, {Kaczmarek}, {Katz}, {Khamitov}, {Kilic},
  {Klencki}, {Kolb}, {Kopacki}, {Kouprianov}, {Kruszy{\'n}ska}, {Kurowski},
  {Latev}, {Lee}, {Leonini}, {Leto}, {Lewis}, {Li}, {Liakos}, {Littlefair},
  {Lu}, {Manser}, {Mao}, {Maoz}, {Martin-Carrillo}, {Marais},
  {Maskoli{\={u}}nas}, {Maund}, {Meintjes}, {Melnikov}, {Ment},
  {Miko{\l}ajczyk}, {Morrell}, {Mowlavi}, {Mo{\'z}dzierski}, {Murphy},
  {Nazarov}, {Netzel}, {Nesci}, {Ngeow}, {Norton}, {Ofek},
  {Pak{\v{s}}tien{\.{e}}}, {Palaversa}, {Pandey}, {Paraskeva}, {Pawlak},
  {Penny}, {Penprase}, {Piascik}, {Prieto}, {Qvam}, {Ranc},
  {Rebassa-Mansergas}, {Reichart}, {Reig}, {Rhodes}, {Rivet}, {Rixon},
  {Roberts}, {Rosi}, {Russell}, {Zanmar Sanchez}, {Scarpetta}, {Seabroke},
  {Shappee}, {Schmidt}, {Shvartzvald}, {Sitek}, {Skowron}, {{\'S}niegowska},
  {Snodgrass}, {Soares}, {van Soelen}, {Spetsieri},
  {Stankevi{\v{c}}i{\={u}}t{\.{e}}}, {Steele}, {Street}, {Strobl}, {Strubble},
  {Szegedi}, {Tinjaca Ramirez}, {Tomasella}, {Tsapras}, {Vernet}, {Villanueva},
  {Vince}, {Wambsganss}, {van der Westhuizen}, {Wiersema}, {Wium}, {Wilson},
  {Yoldas}, {Zhuchkov}, {Zhukov}, {Zdanavi{\v{c}}ius}, {Zo{\l}a}, \&
  {Zubareva}}]{Wyrzykowski2020}
{Wyrzykowski}, {\L}., {Mr{\'o}z}, P., {Rybicki}, K.~A., {et~al.} 2020, \aap,
  633, A98

\bibitem[{{Wyrzykowski} {et~al.}(2011{\natexlab{b}}){Wyrzykowski}, {Skowron},
  {Koz{\l}owski}, {Udalski}, {Szyma{\'n}ski}, {Kubiak}, {Pietrzy{\'n}ski},
  {Soszy{\'n}ski}, {Szewczyk}, {Ulaczyk}, {Poleski}, \&
  {Tisserand}}]{2011bWyrzykowski}
{Wyrzykowski}, {\L}., {Skowron}, J., {Koz{\l}owski}, S., {et~al.}
  2011{\natexlab{b}}, \mnras, 416, 2949

\end{thebibliography}
\end{document}